\documentclass[a4paper,12pt]{article}
\usepackage[onehalfspacing]{setspace}
\usepackage[top=2.5cm,bottom=2.5cm,left=2.5cm,right=2.5cm]{geometry}
\usepackage{soul}
\usepackage[english]{babel}
\usepackage[utf8]{inputenc}
\usepackage{amsmath,amsthm,amssymb}
\usepackage{yfonts,eufrak,dsfont}
\usepackage{color,verbatim}
\usepackage{graphicx,txfonts}
\usepackage{tikz,pgfplots}
\usetikzlibrary{arrows}
\usepackage{caption,subcaption,wrapfig,multirow}
\usepackage[makeroom]{cancel}
\usepackage{thmtools,thm-restate}
\usepackage{sgamevar}
\usepackage{bm,bbm,float,enumitem}
\usepackage{mathtools}
\usepackage{url}
\RequirePackage[colorlinks,citecolor=blue,linkcolor=blue,urlcolor=blue,pagebackref]{hyperref}
\usepackage{epigraph}
\newtheorem{proposition}{Proposition}

\newtheorem{theorem}{Theorem}

\newtheorem{corollary}{Corollary}
\newtheorem{example}{Example}
\newtheorem{assumption}{Assumption}

\newtheorem{lemma}{Lemma}

\newenvironment{excont}[1]{%
  \renewcommand{\theexample}{\ref{#1} (continued)}%
  \addtocounter{example}{-1}%
  \begin{example}%
}{%
  \end{example}%
}

\usepackage{xcolor}
\hypersetup{
  colorlinks=true,
  citecolor=olive,
  linkcolor=black,
  menucolor=black,
  urlcolor=blue,
}
\usepackage{natbib}

\newcommand{\baseQ}{\underline{Q}}

\begin{document}

\title{Imperfect Competition in Markets\\ with Adverse Selection\footnote{We thank seminar audiences at EBE25, Southeast Theory Festival 2026, Madrid, Carnegie Mellon-Pittsburgh, SAET 2026, and EETC 2026.}}
\author{Daniel Gottlieb and Christopher Sandmann\thanks{University of Southern California and London School of Economics. Gottlieb gratefully acknowledges the
financial support of the Engineering and Physical Sciences Research
Council Grant EP/X021912/1.}}
\date{December 2026}
\maketitle

\begin{abstract}
We study imperfect competition in markets with adverse selection, such as insurance. We show that a symmetric pure-strategy Nash equilibrium exists if firms are sufficiently differentiated, characterize the equilibrium, and contrast it with monopoly. Competition amplifies distortions at the top, as firms engage in ``lemon dropping,'' but reduces distortions at the bottom. Imperfectly competitive firms sell comprehensive coverage at a loss, cross-subsidized by contracts with intermediate coverage. Using data from California's health insurance exchange, we estimate profits across coverage tiers and find that persistent losses on the most comprehensive plans are offset by positive profits on less comprehensive plans, as predicted by our model. We also show that public coverage can crowd out private insurance by more than one for one, reducing total coverage for some buyers, and pass-through rates may exceed one.
\\[5pt]
\end{abstract}

\section{Introduction}

Many insurance markets are oligopolistic: buyers choose among a small number of horizontally differentiated insurers, each offering plans with different levels of coverage. In health insurance, for example, differences in provider networks, geographic reach, and brand make insurers imperfect substitutes. A large empirical literature documents substantial market power in these markets and studies how competition affects premia, insurance take-up, and the effectiveness of public policy \citep{Dafny2010,DafnyEtAl2012,Starc2014,HoLee2017,Tebaldi2025}. These markets also exhibit adverse selection, as buyers with higher expected costs tend to demand more comprehensive coverage. Understanding these markets therefore requires studying how insurers with market power design and price insurance policies under adverse selection.

Yet much of the theoretical literature on endogenous insurance contracts studies either perfect competition or monopoly. Models of imperfect competition often restrict each insurer to a single contract, precluding second-degree price discrimination. This paper studies endogenous insurance contracts in a differentiated oligopoly setting used in most of the empirical literature. 

Insurers compete in prices and offer menus of contracts to buyers, who differ in their expected costs and their preferences across insurers. Higher-risk buyers demand more comprehensive coverage but are also more costly to insure. Insurers are horizontally differentiated, so a reduction in an insurer's premia attracts buyers gradually. We compare two regimes. Under monopoly, a single firm controls the pricing decisions of all differentiated insurers and maximizes their joint profit. Under oligopoly, each insurer takes its competitors' prices as given. This comparison holds differentiation fixed and isolates the effect of competition between insurers.

A key prediction of our model is that insurers optimally cross-subsidize between contracts: profit on comprehensive coverage is negative, financed by profit on intermediate contracts. Although firms could offer menus that ensure each contract is profitable, doing so is not optimal as it would repel profitable low-risk buyers. Cross-subsidization emerges because the low-demand/low-risk buyers at the extensive margin are particularly profitable, making it optimal to sacrifice some profit from high-demand/high-risk buyers at the top. 

Cross-subsidization fundamentally alters the effect of competition relative to markets with private values (no adverse selection). In standard models of horizontal differentiation with private values, increasing competition is welfare-enhancing as sellers undercut to attract demand \citep{RochetStole2002,YangYe2008}. Adverse selection reverses this logic. When high-coverage buyers are loss-making, attracting additional demand at the top \emph{reduces} profit. Competition then provides incentives to overcut rival firms: by raising premia, an insurer sheds high-risk buyers. Some of these buyers switch to a competitor, imposing a negative externality on rivals (\emph{lemon-dropping}). Under monopoly, the firm internalizes this externality. Oligopolistic firms do not.

Our first main result identifies two opposing effects of competition. Because of lemon-dropping, competition results in greater coverage distortions for high-risk buyers, reducing the number of buyers with comprehensive coverage. At the bottom, by contrast, competition leads to greater inclusion of buyers at low coverage levels, mirroring the comparison between perfect competition and monopoly in \cite{GottliebMoreiraWP}. But unlike perfectly competitive markets, oligopoly always features cross-subsidization and exclusion of the lowest-valuation buyers when there is enough consumer heterogeneity.

Our second main result shows that the extensive margin exacerbates rather than alleviates coverage distortions relative to the benchmark case of a monopolist with deterministic participation \citep{Stiglitz1977,ChadeSchlee2012,ChadeSchlee2020}. This also contrasts with results from markets without selection. \cite{RochetStole2002} show that with private values, the extensive margin gives sellers an additional incentive to raise consumer utility so as to increase demand, thereby alleviating monopoly distortions. We show that adverse selection reverses their insight: the extensive margin amplifies distortions because negative profit at the top makes demand expansion harmful.

We also study public coverage that buyers can supplement with private insurance, an arrangement found in many countries such as Australia, France, or Germany, and in the Medigap market in the United States. 
An expansion of public coverage induces lower-risk buyers to leave the private market, worsening the risk composition of the remaining buyers and changing insurers' optimal menus. We show that private coverage can fall by more than the public expansion for some buyers who continue to purchase private insurance, reducing their total coverage. Buyers near the top can instead receive more total coverage, while those who purchase no private insurance benefit directly from the expansion. These results illustrate why the effects of public insurance depend on insurers' pricing and screening responses.

To test the key mechanism driving the model's results, we collected plan-level data from California's individual health insurance market for 2016--2024. We find that Platinum plans, the highest standard coverage tier, have negative average profits in every year, whereas Bronze, Silver, and Gold plans each have positive average profits. These findings are  consistent with the model's key prediction that profits on less comprehensive contracts finance losses on the most comprehensive coverage.

Relative to the prior literature, our paper is the first to address price discrimination, adverse selection, and imperfect competition within a single model featuring a continuum of buyer types. Introducing these three ingredients is key to studying the effect of market power on the equilibrium distortion of different contracts. 
Several papers study market power and adverse selection but restrict attention to a single contract, precluding price discrimination \citep{MahoneyWeyl2017,Parlasca2021,KongLaytonShepard2025}. With a single contract, it is impossible to study effects on customers buying different coverage levels. 
Price discrimination and adverse selection have been extensively studied, but only under perfect competition \citep{Riley1979,AzevedoGottlieb2017,LuzGottardiMoreira2023}, monopoly \citep{Stiglitz1977,ChadeSchlee2012,ChadeSchlee2020}, 
or when contrasting the two \citep{GottliebMoreiraWP}.\footnote{\cite{LesterShouridehVenkateswaranZetlinJones2019} embed the traditional \cite{RotschildStiglitz1976} binary-type competitive screening problem into a search-theoretic model of imperfect competition. Market power derives from stochastic observability of seller prices. As in our paper, increasing competition can exacerbate the distortions from adverse selection. Our continuum-type model identifies where these effects occur: competition expands inclusion at the bottom while worsening coverage distortions in the upper tail through lemon-dropping. \cite{BenabouTirole2016} also study screening under imperfect competition with binary types and a common-value element, but in a labor-market setting where moral hazard and multitasking are the primary concerns.} 

Methodologically, we build on \cite{RochetStole2002} and \cite{YangYe2008}, who study price discrimination by horizontally differentiated firms in the private-values case. Common values shift the firms' incentives to compete over consumers with different willingness to pay, which are now positively correlated with costs. 
We show that introducing adverse selection into their framework reverses several key insights from private-values settings.

Our analysis overcomes two technical hurdles. First, we establish existence and uniqueness of a symmetric pure-strategy Nash equilibrium under sufficient horizontal differentiation. Since our model has a continuum of risk types, no pure-strategy Nash equilibrium exists if firms are undifferentiated \citep{Riley1979}. Second, we show that the equilibrium is separating if higher-risk types are sufficiently rare. Separation allows us to characterize the equilibrium via a differential equation that accounts for insurers' extensive margin. This differential equation makes the participation and business-stealing incentives explicit.

\section{The Model}

We consider insurers that offer menus of insurance contracts to buyers with privately known risk types and heterogeneous preferences across insurers. We first describe contracts, buyer utility, and insurer costs, then introduce horizontal differentiation and define the competitive regimes.

\subsection{Vertical Differentiation: Contracts, Profit and Utility}

\noindent\textbf{Contracts.} Let $\baseQ\in[0,1)$ denote government-provided basic coverage. An insurance contract specifies a premium $p\in\mathbb R_+$ and a private coverage rate $q\in[0,L]$ where $L=1-\baseQ$. Total coverage equals
\[
Q\equiv\baseQ+q\in[\baseQ,1].
\]
Setting $\baseQ=0$ gives a market with no public coverage. When $\baseQ>0$, private insurance supplements public coverage.

\medskip

\noindent\textbf{Vertical types and buyer utility.} Buyers differ in their expected losses $\theta\in\Theta=[\underline\theta,\overline\theta]\subset \mathbb{R}_+$. Expected losses are distributed according to the CDF $F(\theta)$ with density $f(\theta)$ and are referred to as vertical types. Utility is quadratic in total coverage and linear in vertical type and premium:
\[
U(Q;\theta)-p=\theta Q-\frac\gamma2(1-Q)^2-p,
\]
where $\gamma>0$ parametrizes the benefit of smoothing consumption across loss states.\footnote{The specification is the interim certainty equivalent under mean-variance preferences when losses have a type-independent variance. CARA utility with normally distributed losses is a special case, in which $\gamma$ is the product of the coefficient of absolute risk aversion and the variance of the loss---see Example 3 in \cite{AzevedoGottlieb2017} and \cite{LuzGottardiMoreira2023}.}

\begin{assumption}\label{assmpt:1}
The density $f$ is positive and continuously differentiable on
$[\underline\theta,\overline\theta]$, and $f'(\theta)/f(\theta)\in(-1/(\gamma L),0]$.
\end{assumption}
The upper bound $f'\le0$ makes lower risks
weakly more common; it is what generates losses on comprehensive
coverage. The lower bound implies the monotone hazard rate condition on
participating types, so pure-monopoly coverage is increasing wherever
it is positive, and it ensures that the lowest-risk types are excluded
rather than pooled at positive coverage.
\medskip

\noindent\textbf{Mechanism.} Each insurer chooses a lower-semicontinuous tariff specifying a premium for each private coverage rate. Without loss of generality, such a tariff can be represented via a direct mechanism, specifying total coverage $Q(\theta)$ and premium $p(\theta)$ to each type $\theta$. Participation is voluntary, so zero private coverage is free: $Q(\theta)=\baseQ  \implies p(\theta)=0$.

A direct mechanism is incentive compatible if
\[
\theta\in\arg\max_{\vartheta\in[\underline{\theta},\bar{\theta}]}
\bigl\{U(Q(\vartheta);\theta)-p(\vartheta)\bigr\}
\qquad\text{for every }\theta.
\]
Given a direct mechanism, let
\(v(\theta)\equiv U(Q(\theta);\theta)-p(\theta)\)
denote its indirect utility. By standard arguments,
the mechanism is incentive compatible if and only if
\(Q(\cdot)\) is nondecreasing and \(v(\cdot)\) is absolutely
continuous, with \(\dot v(\theta)=Q(\theta)\) almost everywhere.
Equivalently, writing \(w(\theta)=v(\theta)-U(\baseQ;\theta)\)
for utility from private coverage, these conditions require
\(q(\cdot)\) to be nondecreasing and \(w(\cdot)\) to be
absolutely continuous, with \(\dot w(\theta)=q(\theta)\)
almost everywhere.

\noindent\textbf{Insurer cost and profit.} Insurers are risk-neutral. Private coverage $q$ reimburses a fraction $q$ of the buyer's expenditure, so the expected cost of insuring type $\theta$ is $\theta q$. Expected profit from selling coverage $q(\theta)$ at premium $p(\theta)$ is therefore
\begin{equation}\label{eq:profit}
\pi(\theta)=p(\theta)-\theta q(\theta).
\end{equation}
There is adverse selection because, at each fixed contract, the insurer's profit is decreasing in the buyer's type $\theta$. 
Substituting $p(\theta)=U\bigl(Q(\theta);\,\theta\bigr)-v(\theta)$ into the insurer's profit gives
\begin{align}\label{eq:pi-reduced}
\pi(\theta)
=U(\baseQ+q(\theta);\theta)-v(\theta)-\theta q(\theta)
=\gamma\left(Lq(\theta)-\frac{q(\theta)^2}{2}\right)-w(\theta).
\end{align}

The surplus $S(q;\theta)$ from private coverage $q$ is
\[
S(q;\theta)=U(\baseQ+q;\theta)-U(\baseQ;\theta)-\theta q=\gamma\left(Lq-\frac{q^2}{2}\right).
\]
Since insurers are risk-neutral and buyers are risk-averse, the first-best allocation provides full total coverage to all types: $Q\equiv1$.

When all buyers with the same vertical type have the same outside option, participation is determined by a single threshold. In any incentive-compatible mechanism, all types with risk above that threshold purchase positive private coverage and those below the threshold do not. We refer to the case in which a monopolist faces consumers with only vertically differentiated preferences as ``pure monopoly.''

\begin{example}[Pure monopoly] \label{exa:pure_monopoly}
All buyers with a sufficiently strong vertical preference purchase private coverage. The pure-monopoly objective is virtual surplus:
\[
\int_{\underline\theta}^{\overline\theta}
\left\{
S(q(\theta);\theta)
-q(\theta)\frac{1-F(\theta)}{f(\theta)}
\right\}f(\theta)d\theta.
\]
Ignoring monotonicity, pointwise maximization gives optimal private coverage
\[
L-q_{PM}(\theta)=\frac1\gamma\frac{1-F(\theta)}{f(\theta)} \therefore q_{PM}(\theta)=\max\left\{0,L-\frac{1-F(\theta)}{\gamma f(\theta)}\right\}.
\]
Differentiating gives
\begin{equation}\label{eq:monopoly}
\dot q_{PM}(\theta)
=(L-q_{PM}(\theta))\frac{f'(\theta)}{f(\theta)}+\frac1\gamma.
\end{equation}
This will be the pure-monopoly component of the coverage slope with an extensive margin. Assumption~\ref{assmpt:1} ensures that its slope is non-negative. Public coverage then crowds out private coverage one-for-one, leaving total coverage unchanged.

\end{example}

\begin{example}[Perfect competition]\label{example:competition} 
The competitive equilibrium of \cite{AzevedoGottlieb2017} gives the least-costly separating allocation. Private coverage is the unique $q(\theta)\in(0,L]$ satisfying\footnote{To obtain this expression, note that zero profits imply
$w(\theta)=\gamma[Lq(\theta)-q(\theta)^2/2]$.
The envelope condition $\dot w=q$ then gives
$\gamma(L-q)\dot q=q$, which can be integrated using
$q(\bar\theta)=L$ from no distortion at the top.}
\[
q(\theta)-L\log q(\theta)
=\frac{\bar\theta-\theta}{\gamma}+L-L\log L.
\]
For $\theta<\bar\theta$, differentiation gives
\[
\frac{\partial q(\theta)}{\partial\baseQ}
=-\frac{q(\theta)\log[L/q(\theta)]}{L-q(\theta)}
\in(-1,0).
\]
Public coverage therefore crowds out private coverage less than
one-for-one and increases total coverage for every type below
$\bar\theta$. The highest type remains fully insured.
\end{example}

Perfect competition and pure monopoly are polar cases in terms of the demand an insurer faces at each risk level. Under perfect competition, demand is perfectly elastic: an insurer that raises all premiums by an arbitrarily small amount loses all its customers. Under pure monopoly, it is perfectly inelastic away from the participation threshold: the same increase leaves every type’s coverage choice unchanged, and only types close to the threshold exit the market. In this paper, we study the intermediate case where horizontal differentiation between insurers makes demand at each risk level imperfectly elastic, as in the models widely used in empirical work on health insurance.

\subsection{Horizontal Differentiation: Extensive Margin}

Horizontal differentiation adds a non-trivial extensive margin in that a reduction in premiums attracts additional buyers gradually.

Let $M\bigl(w(\theta),\overline w(\theta)\bigr)$ denote an insurer's market share among type-$\theta$ buyers when the insurer offers the utility \(w(\theta)\) and each of its rivals offers \(\overline w(\theta)\). The insurer's profit is
\begin{equation}\label{cont22}
\int_{\underline\theta}^{\overline\theta}
\pi(\theta)f(\theta) M(w(\theta),\overline{w}(\theta))d\theta.
\end{equation}
We consider two microfoundations for $M(w,\overline w)$: Hotelling duopoly and a broad class of random utility models.

\begin{example}[Uniform Hotelling]\label{example:Hotelling}
Two insurers are located at the endpoints \(k\in\{-1,1\}\) of the interval \([-1,1]\). Buyers differ in their horizontal type (location) \(x\in[-1,1]\) and vertical risk type \(\theta\in[\underline\theta,\overline\theta]\). The two type coordinates are independently and uniformly distributed. Purchasing insurance from insurer \(k\) entails a transportation cost \(\tau|x-k|\), where \(\tau>0\).

If insurer \(k\) offers utility from private coverage \(w(\theta)\) and its rival offers \(\overline w(\theta)\), a buyer of type \((x,\theta)\) chooses insurer \(k\) whenever buying from $k$ is better than buying from the rival and not buying private coverage:
\[
w(\theta)-\tau|x-k|
\geq
\max \{
\overline w(\theta)-\tau|x+k|;\ 0
\}.
\]
\end{example} 

\begin{example}[Random utility]\label{example:MNL}
There are $N\ge2$ insurers. Each buyer has idiosyncratic
tastes $\boldsymbol{\xi}=(\xi_0,\xi_1,\ldots,\xi_N)$.
A buyer of type $(\boldsymbol{\xi},\theta)$ obtains utility
$w(\theta)+\delta\xi_k$ from insurer $k$ and $\delta\xi_0$
from purchasing no private insurance, where $\delta>0$
parametrizes taste dispersion.

For each buyer, $\xi_k$ is common to all contracts offered
by insurer $k$, so the ranking of contracts within its menu
is driven by the vertical type $\theta$. 
The taste vector $\boldsymbol{\xi}$ is independent of $\theta$, 
and its distribution is invariant under permutations of insurer 
labels. It has a strictly positive, twice continuously differentiable 
density on $\mathbb R^{N+1}$ whose first and second partial derivatives
are absolutely integrable. 

When insurer $k$ offers utility
$w$ and all rivals offer $\overline w$, its market share is
\[
M(w,\overline w)
=\Pr\left\{
w+\delta\xi_k\ge
\max\left\{\delta\xi_0,\,
\max_{\ell\ne k}(\overline w+\delta\xi_\ell)\right\}
\right\}.
\]
This formulation includes many symmetric random utility models. 
For example, if $\xi_0,\ldots,\xi_N$ are independent standard Gumbel
random variables, demand is multinomial logit:
\[
M(w,\overline w)
=
\frac{e^{w/\delta}}
{1+e^{w/\delta}+(N-1)e^{\overline w/\delta}}.
\]
Other distributions yield symmetric versions
of nested logit and multinomial probit
\citep{McFadden1981}, as well as mixed logit with random
insurer intercepts \citep{McFaddenTrain2000}.
\end{example}

\subsection{Competitive Regimes and Equilibrium}

We compare two competitive regimes. In the monopoly regime, all insurers offer a common tariff that maximizes the sum of their profits. This regime describes collusion or a merger of all insurers that leaves differentiation intact. In the oligopoly regime, individual insurers simultaneously choose tariffs to maximize their own profit. The monopolist therefore internalizes the effect of buyers switching between insurers, whereas oligopolistic firms do not.

In both regimes, a given tariff is represented by an incentive-compatible mechanism $(Q,p)$ in $[\baseQ,1]\times \mathbb{R}_+$ with participation constraint $w\geq 0$. Within this class, we denote by $(Q_M,p_M)$ the monopoly optimum that maximizes \eqref{cont22} when all insurers choose the same mechanism. And we denote $(Q_O,p_O)$ the symmetric pure-strategy Nash equilibrium of the oligopolistic game. This maximizes \eqref{cont22} against the symmetric competitor mechanism $(Q_O,p_O)$.

\section{A Special Case: Uniform Hotelling Competition}

Most of our results can be derived in the uniform Hotelling model from Example~\ref{example:Hotelling}. This model offers two advantages. First, uniform types make the analysis analytically tractable. Second, Hotelling's spatial model (capturing, e.g., geographical differences in hospital networks) establishes a visually intuitive link between insurance premia and demand: as premia rise, participation of each vertical type shifts in the location of the indifferent buyer.


\subsection{Extensive Margin}

The Hotelling model partitions the vertical type space $[\underline{\theta},\overline{\theta}]$ into three regions: exclusion, local monopoly and competition. These differ in the marginal buyer's  best outside option: no versus competitor-provided private insurance.

\begin{figure}[h!]
    \centering
    \includegraphics[width=0.5\linewidth]{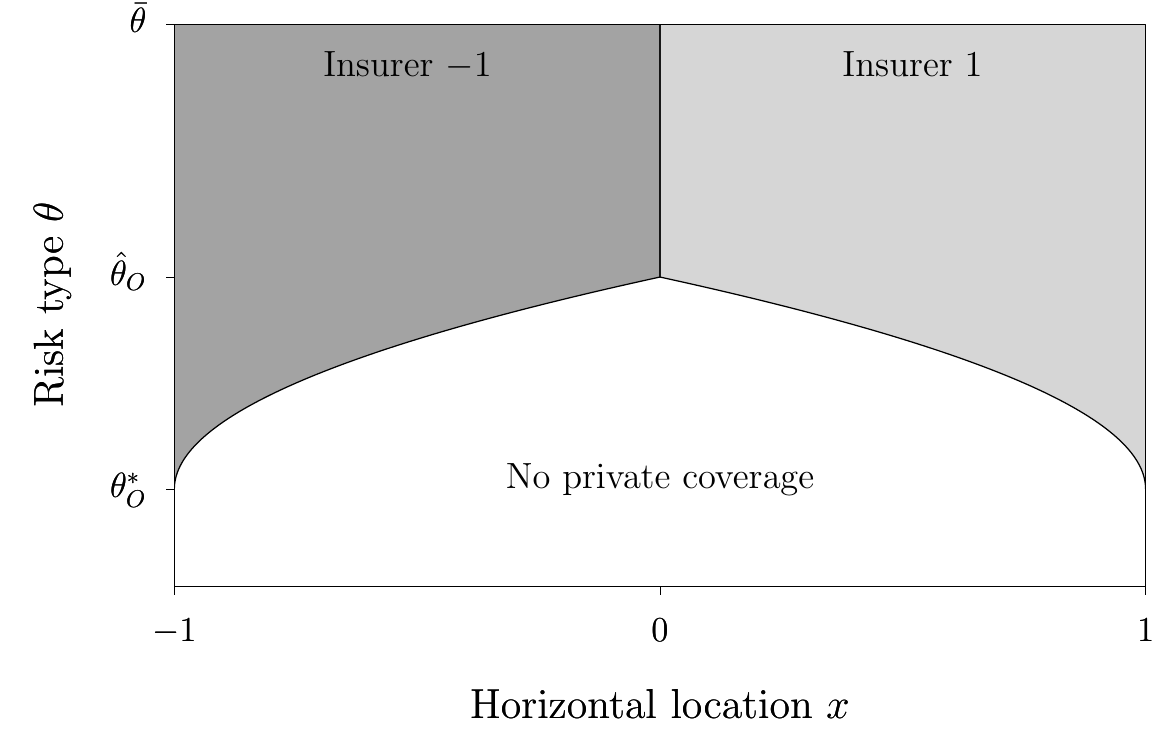}
    \caption{Participation in the Hotelling model. The regions identify buyers who purchase from insurer $-1$, $1$, or remain uninsured.}
    \label{fig:participation-regions}
\end{figure}

\noindent\textbf{Exclusion region $[\underline\theta,\theta^*]$.} Low vertical types do not purchase private insurance. The participation threshold satisfies $w(\theta^*)=v(\theta^*)-U(\baseQ;\theta^*)=0$ and $Q(\theta^*)=\baseQ$.

\smallskip
\noindent\textbf{Local monopoly region $[\theta^*,\widehat\theta]$.} The marginal buyer is indifferent between purchasing insurance and remaining uninsured. Insurers do not compete. Since $x$ has density $1/2$ on $[-1,1]$, the firm's demand is
\(
M=\frac{w(\theta)}{2\tau}.
\)

\smallskip
\noindent\textbf{Competition region $[\widehat\theta,\overline\theta]$.} 
All horizontal types purchase private insurance, so insurers
compete by attracting buyers from one another. 
In a symmetric equilibrium, the buyer at $x=0$ is indifferent
between the two insurers. At $\theta=\widehat\theta$, this
buyer is also indifferent between purchasing private insurance
and the outside option. Since the indifferent buyer is at distance one
from each insurer,
\(
w(\widehat\theta)
=v(\widehat\theta)-U(\baseQ;\widehat\theta)
=\tau.
\) 
The insurer's market share is
\(
M=\frac12+\frac{w(\theta)-\overline w(\theta)}{4\tau}.
\)
\smallskip

\paragraph{Insurer objectives.} A monopolist sets the prices of both insurers to maximize joint profits, whereas a duopolist insurer maximizes its own profits holding the other insurer's menu constant. Where an insurer can gain demand at the other insurer's expense, these two regimes give rise to distinct objectives and incentives: The monopolist internalizes the negative externality imposed on the other insurer by business stealing. The duopolist does not. It is only in the local-monopoly region that objectives coincide because demand exclusively comprises buyers who would otherwise remain uninsured.

Figure~\ref{fig:participation-regions} shows which types buy from each insurer and which ones prefer to remain uninsured.

\smallskip

\noindent \textbf{Monopoly regime.} The monopolist chooses indirect utility $w$ and private coverage $q$ with $\dot w = q$, to maximize joint profit,\footnote{Restricting the monopolist to a common tariff is without loss of generality: Allowing different tariffs at the two locations cannot increase joint profit.} which is proportional to
\begin{align*}
    \int_{\theta^*}^{\hat{\theta}} \left[\gamma\left(Lq(\theta)-\frac{q(\theta)^2}{2}\right)-w(\theta)\right] \frac{w(\theta)}{2\tau} \, d\theta + \int_{\hat{\theta}}^{\overline{\theta}} \left[\gamma\left(Lq(\theta)-\frac{q(\theta)^2}{2}\right)-w(\theta)\right] \frac{1}{2} d\theta.
\end{align*}
Let $q_M(\theta)$ denote the optimal private coverage under monopoly. 
\smallskip

\noindent \textbf{Duopoly regime.} Holding the rival's indirect utility $\overline w$ fixed, each firm chooses $w$ and $q$, with $\dot w = q$ to maximize its own profit, which is proportional to
\begin{align*}
     &\int_{\theta^*}^{\hat{\theta}} \left[\gamma\left(Lq(\theta)-\frac{q(\theta)^2}{2}\right)-w(\theta)\right] \frac{w(\theta)}{2\tau} \, d\theta + \int_{\hat{\theta}}^{\overline{\theta}} \left[\gamma\left(Lq(\theta)-\frac{q(\theta)^2}{2}\right)-w(\theta)\right] \left( \frac{1}{2} + \frac{w(\theta) - \overline{w}(\theta)}{4\tau} \right) d\theta.
\end{align*}
A symmetric duopoly equilibrium is a solution to this problem with $w=\overline w$. Let $q_O(\theta)$  denote private coverage in a symmetric duopoly equilibrium.

\subsection{Equilibrium existence and characterization}

\paragraph{Existence.} In the limit case of zero transportation cost, the duopoly game does not have a pure-strategy Nash equilibrium \citep{Riley1979}. When transportation costs are high enough that the two local monopolies do not overlap, each insurer can offer its local-monopoly tariff in equilibrium. This raises the question: Can an equilibrium still exist when insurers compete over the same buyers? We now verify that this is the case when insurers are sufficiently differentiated and vertical type intervals are sufficiently wide: 
\begin{equation}\label{eq:ExistenceAssumption}
\tau\geq\frac38\gamma L^2,
\qquad
\overline\theta-\underline\theta\geq\frac65\gamma L.
\end{equation}

\begin{proposition}[Existence]
\label{prop:hotelling-competitive-existence}
Suppose \eqref{eq:ExistenceAssumption} holds. Then a symmetric duopoly equilibrium exists. Its competitive region has positive length if and only if
$\tau<\frac{1}{2}\gamma L^2$.
\end{proposition}

The proof is in Online Appendix~\ref{app:hotelling-existence}.
In what follows we maintain Condition \eqref{eq:ExistenceAssumption}, so that a game-theoretic equilibrium exists. However, even when \eqref{eq:ExistenceAssumption} fails, any symmetric equilibrium must satisfy the characterization below. The subsequent comparison of coverage distortions across competitive regimes only requires exclusion of lowest-risk types which follows if $\overline\theta-\underline\theta$ is sufficiently wide. In the limit $\tau\to 0$, the candidate allocation converges to the Riley allocation which describes an equilibrium in the sense of \cite{AzevedoGottlieb2017}.

\paragraph{Characterization.} We derive necessary conditions on the slope of coverage that any symmetric equilibrium allocation must satisfy. The Euler-Lagrange conditions supply these:
\begin{equation}\label{eq:Hotelling-ODE}
\begin{array}{l@{\quad}|c@{\qquad}c}
 & \text{Monopoly} & \text{Duopoly}\\[3pt]\hline  \\[-10pt]
\text{Local monopoly region}
 & \displaystyle\dot q_M=\frac1\gamma
 & \displaystyle\dot q_O=\frac1\gamma\\[14pt]
\text{Competition region}
 & \displaystyle\dot q_M=\frac1\gamma
 & \displaystyle\dot q_O=\frac1\gamma
   -\frac{\pi_O}{2\gamma\tau}
\end{array}
\end{equation}
Notice that the coverage slope under both monopoly and the local-monopoly region of duopoly, \(1/\gamma\), is the same as under pure monopoly. As we shall see, this is purely an artifact of uniform risk types.

The more interesting comparison occurs in the competitive region where raising premia induces buyers to switch to the rival insurer. The monopolist internalizes this business-stealing externality, whereas a duopolist does not. When per-type profit $\pi_O(\theta)$ is positive, losing buyers to the rival is costly, and business stealing flattens the coverage schedule. When profit is negative, insurers instead benefit from shedding buyers onto rivals (\emph{lemon-dropping}), steepening the schedule. The comparison between monopoly and duopoly then depends on the sign of per-type profit or, equivalently, whether any buyer type is cross-subsidized.

\begin{center}
\begin{figure}[h]
    \includegraphics[scale=0.6]{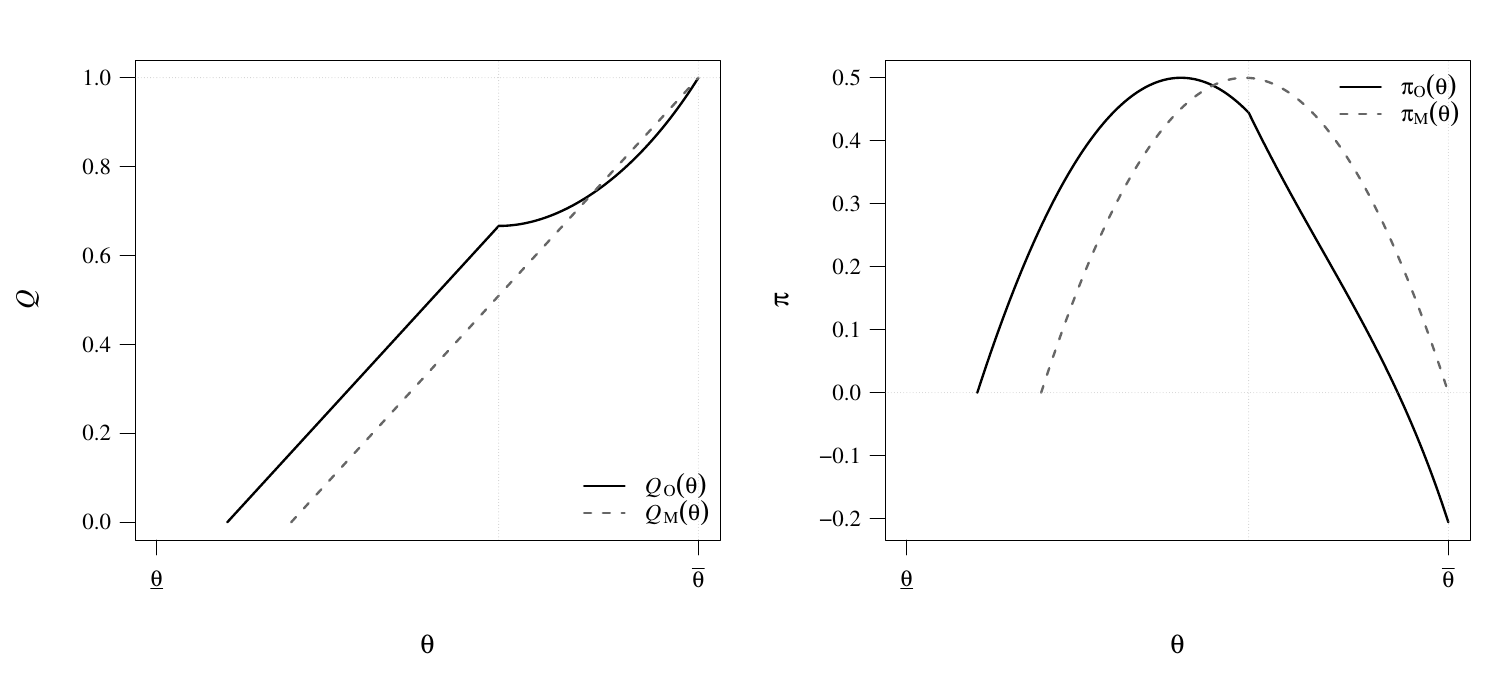}
\caption{Hotelling: Monopoly versus Oligopoly.}
\end{figure}
\end{center}

\subsection{Competition exacerbates distortions near the top}

We now turn to the key finding driving our analysis: When insurers compete over the same set of buyers, they necessarily incur losses on comprehensive coverage policies bought by the riskiest buyer types. Local market power allows insurers to cross-subsidize these losses with profit earned on partial coverage policies that are purchased by lower-risk buyers. 

As shown in the preceding characterization of coverage slopes, cross-subsidization interacts with competition by changing business stealing incentives. Negative margins at the top give competing firms an incentive to increase premia and lemon-drop loss-making buyers onto rivals. For a monopolist, repelling buyers is not an option, by contrast, as losses at both insurer branches enter profit equally. The steeper duopoly tariffs then translate into steeper coverage slopes and greater distortions for risky customers under duopoly than monopoly. 

\begin{proposition}\label{prop:hotel-profit}
Suppose $\tau<\frac{1}{2}\gamma L^2$. There exists $\theta^{**}<\bar \theta$ such that, for each $\theta \in (\theta^{**},\bar\theta)$,
\[
\pi_O(\theta)<0,\qquad  \dot q_O(\theta)>\dot q_M(\theta),\qquad q_O(\theta)<q_M(\theta).
\]
\end{proposition}

The welfare implication is that adverse selection reverses the standard welfare ranking between duopoly and monopoly near the top: total surplus for high risk types is strictly lower under duopoly.\footnote{This insight reverses the standard insight in the private-values model of \cite{YangYe2008} where moving from monopoly to duopoly uniformly reduces quality distortions and raises surplus.} For low risk types, the standard welfare ranking between monopoly and duopoly prevails as duopoly improves coverage at the bottom:

\begin{proposition}\label{hotelling:oli}
The inclusion thresholds satisfy  $\theta_O^\star\leq\theta_M^\star$, with strict
inequality if and only if $\tau<\frac{1}{2} \gamma L^2$.
\end{proposition}
Read together, our results establish that the overall welfare comparison between oligopoly and monopoly is ambiguous and depends on the welfare weights placed on different buyer types.

\subsection{Public intervention}

The preceding analysis shows that cross-subsidization of loss-making high-risk buyers leads to steep coverage distortions. How can public intervention alleviate the resulting underinsurance? We study two interventions.

\paragraph{Public coverage in the uniform Hotelling model.}
\label{sec:hotelling-public-coverage}

First, we examine how greater provision of public insurance affects equilibrium coverage in the private insurance market. Across both competitive regimes, public coverage crowds out private market coverage. 

Monopoly with uniform types gives an exact benchmark: crowding out is one-for-one among types who purchase supplementary coverage. Total coverage equals
\[
Q_M(\theta)=\max\left\{\baseQ,
1-\frac{\overline\theta-\theta}{\gamma}\right\}.
\]
Under duopoly public coverage equally crowds out private coverage. Assuming that the competition region is non-empty, the extent varies. We show that the intervention backfires for lesser-risk types who purchase supplementary private insurance; their total coverage falls as crowding out is more than one-for-one. For higher-risk types total coverage rises instead.
\begin{proposition}[Public coverage]
\label{prop:hotelling-public-coverage}
If $\tau<\gamma L^2/2$, then
\begin{equation}\label{eq:hotelling-public-total-coverage}
\frac{\partial Q_O(\theta)}{\partial\baseQ}
\begin{cases}
<0,&\theta_O^\star<\theta<\widehat\theta_O,\\
\in(0,1),&\widehat\theta_O<\theta<\overline\theta.
\end{cases}
\end{equation}
\end{proposition}
Total coverage falls due to selection as public coverage draws low-risk buyers out of private markets. Prices also show this: Let $t_k(q;\baseQ)$ denote the tariff for private coverage $q$ and $p_k(\theta;\baseQ)=t_k(q_k(\theta;\baseQ);\baseQ)$ the premium paid by type $\theta$. Although the tariff for each fixed level of coverage rises, the equilibrium premium that each type pays falls, because each type purchases less private coverage.
\begin{corollary}[Tariffs and paid premia]
\label{cor:hotelling-public-tariffs}
 If $\tau<\gamma L^2/2$, then
\[
\frac{\partial t_O(q;\baseQ)}{\partial\baseQ}>0\quad(0<q<L),
\qquad
\frac{\partial p_k(\theta;\baseQ)}{\partial\baseQ}<0
\quad(q_k(\theta)>0),\quad k\in\{M,O\}.
\]
\end{corollary}

\begin{figure}
    \centering
    \includegraphics[width=1\linewidth]{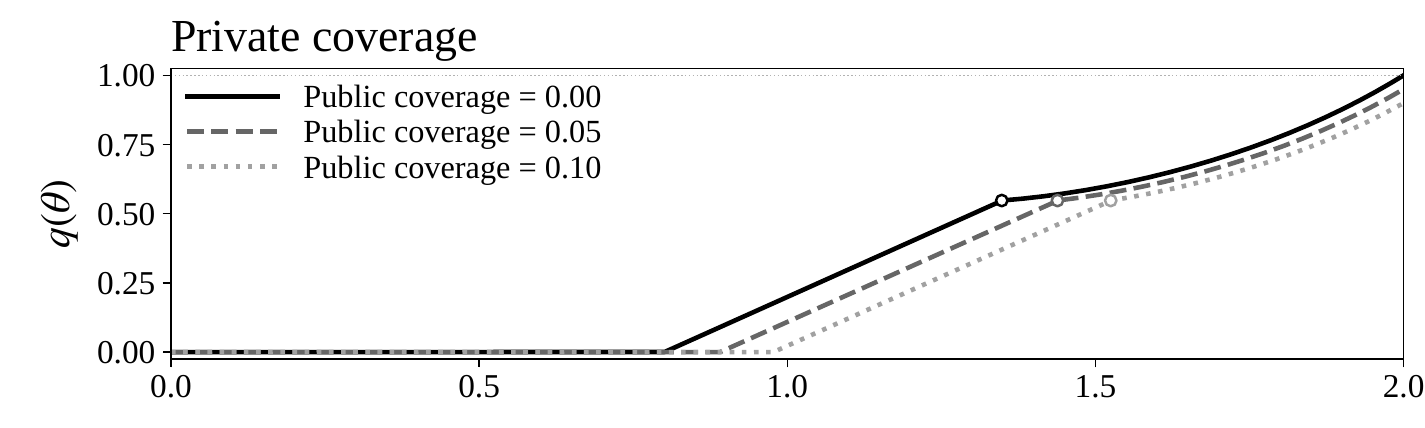}
    \caption{Public coverage crowding out private coverage}
    \label{fig:hotelling-public-q}
\end{figure}

\paragraph{Subsidies in the uniform Hotelling model.}\label{sec:hotelling-subsidies}

To counter lemon-dropping incentives, we now consider a subsidy that pays an insurer a constant amount $r\geq0$ for each percent of coverage provided. The firm's profit rises to $\pi+rq$. The pass-through at a fixed contract is defined as
$-\partial_r t_k(q;r)/q$, for $k\in\{M,O\}$ and $q>0$.
Under monopoly, provided some types are excluded, the tariff is
$t_M(q;r)=(\overline\theta-r)q$, so the pass-through equals one.

Under duopoly, we must first update the equilibrium existence sufficiency condition:
\begin{equation}\label{eq:ri-hotelling-bounds}
 \frac38\gamma\left(L+\frac r\gamma\right)^2\leq\tau
 <\frac12\gamma L^2,
 \qquad
 \overline\theta-\underline\theta\geq\frac65(\gamma L+r).
\end{equation}
When this holds, pass-through exceeds one. The amplification reflects the cost externality from adverse selection: as coverage expands, each fixed contract attracts lower-risk buyers, reducing the cost of serving that contract. Competing insurers do not internalize how their menus affect rivals' costs, whereas a common owner does.\footnote{This cost externality also exists under perfect competition: in the separating assignment of Example~\ref{example:competition}, pass-through is $1+\log(L/q)>1$ for contracts with partial coverage and equals one at full coverage.}
\begin{proposition}[Pass-through]
\label{prop:ri-hotelling}
An increase in the subsidy weakly increases coverage for every type
in both regimes, strictly for types purchasing positive but
incomplete coverage. Moreover, under~\eqref{eq:ri-hotelling-bounds},
\[
-\frac{\partial_r t_O(q;r)}q>1
=-\frac{\partial_r t_M(q;r)}q
\qquad \forall q\in(0, L].
\]
\end{proposition}
Appendix~\ref{app:subsidies} derives the pass-through decomposition. The proof of the proposition is in Online Appendix~\ref{app:online-subsidies}.
Since the total surplus of each type is increasing in $q<L$, the subsidy weakly increases total surplus for every type.\footnote{Total surplus at a vertical type is buyer surplus net of
transport costs plus insurer profit; the subsidy is a transfer. In the
local-monopoly region, $w=\gamma q^2/2$ in either regime and for every
$r$, so total surplus equals
$\frac{\gamma^2}{2\tau}\bigl(Lq^3-\frac34q^4\bigr)$. In the competition
region, all buyers participate and it equals
$\gamma(Lq-q^2/2)-\tau/2$. Both expressions depend only on coverage and
increase in $q<L$, and the subsidy weakly raises every type's coverage.} The subsidy can also reverse the coverage ranking between regimes. If the subsidy is high enough that the full-coverage contract earns nonnegative expected profit, then oligopoly provides weakly more coverage than monopoly for every type.

\section{Random Utility} 

We now extend the uniform-Hotelling results to the random utility models described in Example~\ref{example:MNL}. This shows that our insights apply in the very models commonly used by empirical researchers for counterfactual analysis.

Along a symmetric profile $(w,w)$, define the participation $\mu$, own-demand $\eta$, and business-stealing $\kappa$ semi-elasticities 
\begin{equation}\label{eq:semi-elasticities}
\mu(w)
\equiv\frac{d_1M(w,w)+d_2M(w,w)}{M(w,w)},
\qquad
\eta(w)
\equiv\frac{d_1M(w,w)}{M(w,w)},
\qquad
\kappa(w)
\equiv-\frac{d_2M(w,w)}{M(w,w)}.
\end{equation}
Participation $\mu$ measures the expansion of total demand for insurance when all insurers lower premia, and $\kappa$ the demand diverted from competitors. Own demand rises through both market expansion and business stealing, $\eta=\mu+\kappa$.

In the Hotelling model only one semi-elasticity is non-zero for each type: in the monopoly region ($w<\tau$), there is no
business stealing: $\kappa=0$ and $\mu=\eta=1/w$. In the competition region
($w>\tau$), there is no further expansion of demand as the market is already covered: $\mu=0$ and $\kappa=\eta=1/(2\tau)$.
Random utility models allow both semi-elasticities to be non-zero at the same time. In random utility models, $M(w,w)$, $\mu$, $\eta$ and $\kappa$ are all positive.

\begin{excont}{example:MNL}[Multinomial logit]
Under multinomial logit,
\begin{align}
\mu(w)&=\frac{1}{\delta(1+Ne^{w/\delta})}, \qquad
\eta(w)=\frac{1+(N-1)e^{w/\delta}}
{\delta(1+Ne^{w/\delta})}, \qquad
\kappa(w)=\frac{(N-1)e^{w/\delta}}
{\delta(1+Ne^{w/\delta})}.
\label{eq:MNL}
\end{align}
As $\delta \to 0$, the own-demand $\eta$ and business-stealing $\kappa$ semi-elasticities become infinite, and the market approaches perfect competition.
\end{excont}

\subsection{Equilibrium Candidate Coverage}

Intermediate participation $\mu$ and business-stealing $\kappa$ elasticities distinguish horizontal insurer differentiation from the pure monopoly benchmark. To account for their effects on equilibrium coverage, we study the slope of coverage: no distortions at the top mean that distortions rise with the slope, whereas flatter slopes move coverage closer to the first-best. Signing the impact of differentiation is tractable because, as we now show, in any separating equilibrium elasticities enter slopes additively:

Monopoly coverage satisfies
\begin{equation}\label{eq:mono-reduced-q}
\dot q_M=
\underbrace{
\vphantom{\left(\frac{q_M^2}{2}-\frac{w_M}{\gamma}\right)}
(L-q_M)\frac{f'}f+\frac1\gamma
}_{\substack{\text{Pure}\\\text{monopoly}}}
\; - \;
\underbrace{
\mu(w_M)\left(\frac{q_M^2}{2}-\frac{w_M}{\gamma}\right)
}_{\substack{\text{Participation}\\\text{margin}}}.
\end{equation}
The first term is the pure-monopoly coverage slope in \eqref{eq:monopoly}. The second reflects how changes in prices affect participation. 

Under oligopoly, changes in an insurer's prices also induce buyers
to switch between insurers. The coverage equation therefore includes
an additional business-stealing term:
\begin{equation}\label{eq:oli-reduced-q}
\dot q_O=
\underbrace{
\vphantom{\left(\frac{q_O^2}{2}-\frac{w_O}{\gamma}\right)}
(L-q_O)\frac{f'}f+\frac1\gamma
}_{\substack{\text{Pure}\\\text{monopoly}}}
\; - \;
\underbrace{
\mu(w_O)\left(\frac{q_O^2}{2}-\frac{w_O}{\gamma}\right)
}_{\substack{\text{Participation}\\\text{margin}}}
\; - \;
\underbrace{
\vphantom{\left(\frac{q_O^2}{2}-\frac{w_O}{\gamma}\right)}
\kappa(w_O)\frac{\pi_O}{\gamma}
}_{\substack{\text{Business}\\\text{stealing}}}.
\end{equation}
The additional term reflects the incentive to attract profitable and shed loss-making buyers.

\subsection{Equilibrium Existence}

In general, slope characterizations \eqref{eq:mono-reduced-q} and \eqref{eq:oli-reduced-q} are only necessary separating equilibrium conditions when coverage is separating. Within the empirically relevant class of random utility models we can show more: Assuming sufficient insurer differentiation and heterogeneity over buyer types, a separating equilibrium satisfying these necessary conditions exists. Moreover, the equilibrium is unique.

Consider the support-width condition
\begin{equation}\label{eq:wide-support}
\overline\theta-\underline\theta>
\frac{2\gamma L}
{1+\gamma L\,\min_{\theta\in\Theta}\frac{f'(\theta)}{f(\theta)}},
\end{equation}
whose denominator is strictly positive by Assumption~\ref{assmpt:1}.

\begin{theorem}[Random utility: existence, uniqueness, and exclusion]
\label{thm:random-utility-unified}
Suppose Assumption~\ref{assmpt:1} and \eqref{eq:wide-support} hold. There exists $\overline\delta\in\mathbb R$ such that,
for every $\delta>\overline\delta$, the model has a unique
symmetric oligopolistic equilibrium and a unique symmetric
monopoly optimum. Both regimes exclude a nondegenerate
interval of lowest-risk types. Coverage is increasing thereafter as characterized by \eqref{eq:mono-reduced-q} and \eqref{eq:oli-reduced-q}, respectively, and satisfies no distortion at the top, $q_k(\overline\theta)=L$.
\end{theorem}
In the multinomial logit model, we provide an explicit differentiation bound:

\begin{proposition}[MNL existence]
\label{prop:MNL-wide-support-existence}

Suppose Assumption~\ref{assmpt:1} and \eqref{eq:wide-support} hold under MNL demand and $f'/f$ is non-decreasing.\footnote{Monotonicity of $f'/f$ is used only to show that oligopoly
coverage is strictly increasing when $N\geq3$. For $N=2$, MNL gives
$\kappa<1/(2\delta)\leq1/(\gamma L^2)$, and \eqref{eq:mnl-duopoly-slope} in Online Appendix~\ref{app:mnl-existence} gives
$\gamma\dot q_O\geq3(1-\alpha)/4>0$ directly where $\alpha\equiv-\gamma L\min_{\theta\in\Theta}f'(\theta)/f(\theta)\in[0,1)$. Monopoly coverage never
needs it, since $\gamma\dot q_M\geq1-\alpha$.} If
\begin{align}\label{eq:MNL-eq-suff}
\delta\geq\frac{\gamma L^2}{2},
\end{align}
then a unique pure-strategy symmetric oligopoly equilibrium exists. Both the oligopoly equilibrium and the symmetric-tariff monopoly optimum exclude an interval of lowest-risk types.
\end{proposition}
The proof is in Online Appendix~\ref{app:mnl-existence}.

\subsection{Cross-subsidization and the participation margin}

A key distinction between insurance and private-values markets is that an insurer's profit is not increasing in the buyer's willingness to pay. Instead, as we show below, the profits from lower-risk buyers cross-subsidize losses on high-risk buyers.\footnote{\cite{ChadeSchlee2020} raise the possibility of losses at the top in the binary-risk pure monopoly model.} To understand why cross-subsidization of high-risk buyers can be optimal, consider the alternative: raising prices to eliminate losses on comprehensive coverage would, through incentive compatibility, also raise prices on intermediate contracts and repel more profitable intermediate-risk buyers. When lower-risk buyers are more numerous ($f'<0$), preserving these profits can outweigh the losses at the top.

\begin{proposition}[Losses on comprehensive coverage]
\label{prop:negative-profit}
Under the conditions of Theorem~\ref{thm:random-utility-unified},
\[
\pi_M(\overline\theta)\leq0,
\qquad
\pi_O(\overline\theta)\leq0.
\]
Under monopoly, equality holds exactly when $f'=0$ on the
interval of participating types. Under oligopoly, equality holds
exactly when $f'=0$ and $\kappa(w_O(\theta))=0$ almost everywhere
on that interval. 
Whenever $\pi_k(\overline\theta)<0$, there exists $\varepsilon_k>0$
such that
\[
\pi_k(\theta)<0
\qquad
\text{for all }\theta\in
(\overline\theta-\varepsilon_k,\overline\theta],
\qquad k\in\{M,O\}.
\]
\end{proposition}
Therefore, under monopoly, comprehensive coverage generates strict losses unless the density is constant over the participation interval. Under oligopoly, comprehensive coverage generates strict losses whenever business stealing is present, even with a constant density. This empirical prediction is examined in Section \ref{sec:california-evidence}.
By raising premia on near-comprehensive coverage, an insurer 
reduces demand from loss-making buyers. This incentive exacerbates
coverage distortions relative to pure monopoly:
\begin{corollary}\label{cor:1}
Under the conditions of Theorem~\ref{thm:random-utility-unified},
\[
q_M(\theta)\leq q_{PM}(\theta)=\max\left\{0,L-\frac{1-F(\theta)}{\gamma f(\theta)}\right\}\leq q_{fb}(\theta)=L
\qquad
\text{for all }\theta\in
[\underline\theta,\overline\theta].
\]
The monopoly and pure-monopoly coverage schedules coincide for all types if and only if \(f'=0\) on the interval of participating types.
\end{corollary}
Ignoring the extensive margin can therefore understate underinsurance even without competition between insurers. Unlike the private-values participation effect in \cite{RochetStole2002}, the extensive margin aggravates distortions.\footnote{The bounded uniform Hotelling example is a special case where $q_M=q_{PM}$. This is because $g=0$ in the local-monopoly region due to uniform risk types, and $\mu=0$ because participation is complete in the competition region.}

\begin{figure}[h]
    \centering
    \includegraphics[width=0.61\linewidth]{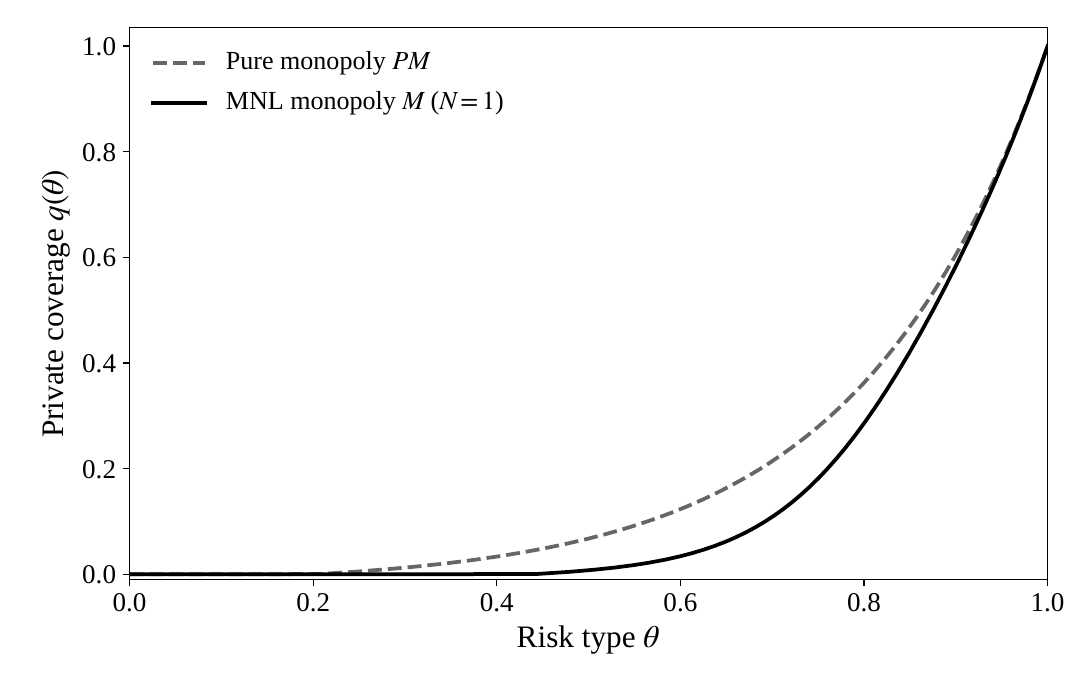}
    \caption{The extensive margin exacerbates pure monopoly coverage distortions.
    }
    \label{fig:placeholder}
\end{figure}

\subsection{Main result: competition exacerbates top coverage distortions}

Competition adds another way to shed loss-making buyers: diverting them to rivals. Assuming an additional restriction on participation that holds under equilibrium sufficiency conditions in the random utility models of Example \ref{example:MNL},
this additional incentive means that where competing insurers provide higher consumer rents to high-risk buyers, they also leave high-risk buyers with less coverage than under monopoly.

\begin{assumption}\label{assmpt:4}
The product $\mu(w)(w-\gamma L^2/2)$ is non-decreasing
on the interval with endpoints $w_M(\overline\theta)$ and
$w_O(\overline\theta)$.
\end{assumption}

At full coverage, $w-\gamma L^2/2$ is the insurer's loss
per buyer. As prices fall, these losses increase while the
participation semi-elasticity weakly decreases.
The assumption requires the increase in losses to at least
offset the decline in participation responsiveness.
Assumption~\ref{assmpt:4} is stated in terms of the highest type's rent in each regime, which is an endogenous object. A sufficient condition on primitives is that $\mu(w)(w-\gamma L^2/2)$ is non-decreasing on $[\gamma L^2/2,\overline\theta L+\gamma L^2/2]$.\footnote{Since highest-risk buyers receive full coverage at non-negative premium and insurer profit is non-positive, rents at the top lie in $[\gamma L^2/2,\overline\theta L+\gamma L^2/2]$.}

In the random utility model of Example~\ref{example:MNL}, 
Assumption~\ref{assmpt:4} is implied by the sufficient 
conditions for equilibrium existence (Appendix~\ref{app:coverage-comparisons}).
Thus, when competing insurers provide higher rents at the
top, business stealing also leads to less coverage
just below the highest risk.

\begin{theorem}[More rent, less coverage]
\label{thm:oli-distortion}
Posit the conditions of Theorem~\ref{thm:random-utility-unified}, Assumption \ref{assmpt:4}, and 
$\kappa(w_O(\overline\theta))>0$. If the highest-risk buyer receives weakly more rent under oligopoly,
then buyers sufficiently close to, but below, the highest risk receive
strictly more rent but strictly less coverage under oligopoly.
\end{theorem}
The comparison follows from full coverage at the top. Evaluating the coverage equations at the highest type $\theta=\overline\theta$ gives
\begin{equation}\label{eq:top-distortion-identity}
\gamma(\dot q_O-\dot q_M)
=\mu(w_M)\pi_M-\eta(w_O)\pi_O.
\end{equation}
Thus losses steepen coverage in proportion to demand responsiveness:
participation under monopoly, and participation plus business
stealing under oligopoly. The theorem establishes that the latter
force dominates when oligopoly leaves buyers with more rent.

The rent comparison is sufficient, not necessary. An example in Appendix~\ref{app:top-rents-monopoly} has lower top rents and nonetheless less coverage near the top under oligopoly. With uniform risk types, the top-rent comparison is automatic and the participation-elasticity restriction is unnecessary.

\begin{corollary}[Uniform risk types]
\label{cor:oli-distortion-uniform} 
Posit uniform risk types and the conditions of Theorem~\ref{thm:random-utility-unified}. If
$\kappa(w_O(\overline\theta))>0$, monopoly breaks even on full
coverage whereas oligopoly makes a loss, and
\[
\theta_O^\star<\theta_M^\star,
\qquad t_O(q)<t_M(q)\quad(0<q\leq L).
\]
Every type above $\theta_O^\star$ receives strictly more utility from private coverage
under oligopoly, but types just below the highest risk receive less coverage.
\end{corollary}
The inclusion and coverage comparisons of Propositions~\ref{hotelling:oli}
and~\ref{prop:hotel-profit} therefore extend beyond Hotelling. Competition
lowers premia at every fixed coverage and expands inclusion, yet its
additional incentive to shed loss-making buyers leaves high-risk types
less insured.

\begin{figure}[h]
    \centering
    \includegraphics[width=1\linewidth]{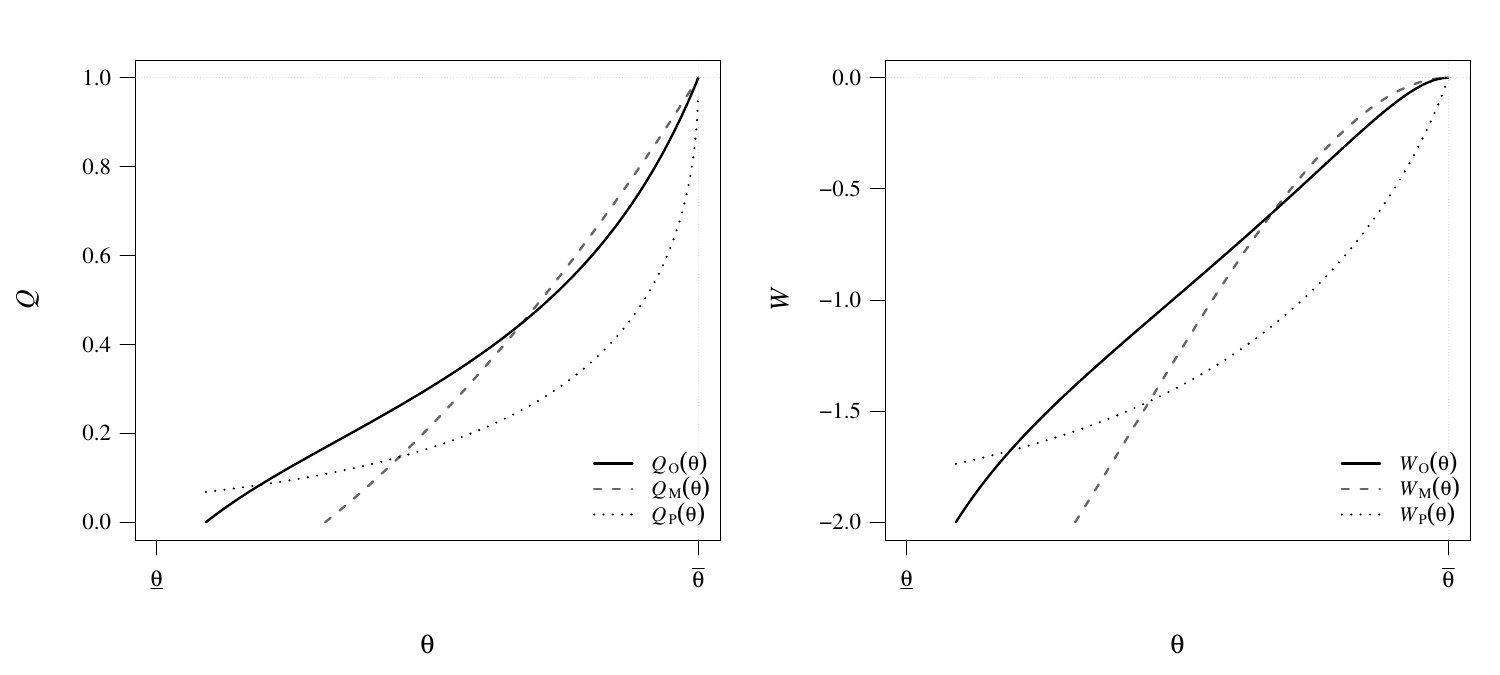}
    \caption{Monopoly versus oligopoly under MNL demand. Left: private
coverage by risk type under pure monopoly, monopoly and oligopoly.
Right: total surplus by risk type in the same three cases.
}
    \label{fig:mnl-regimes}
\end{figure}

\subsection{Public coverage}

In the Hotelling model, expanding public coverage lowers total coverage
for buyers purchasing small amounts of private insurance and raises it
for buyers purchasing large amounts. The same pattern arises under
multinomial logit demand. As before, $t_O(q;\baseQ)$ denotes the tariff
at fixed private coverage and $p_O(\theta;\baseQ)$ the premium paid by a
fixed type.

\begin{proposition}[Public coverage]
\label{prop:pc-mnl}
Suppose risk types are uniformly distributed, demand is multinomial
logit, and \eqref{eq:wide-support} and \eqref{eq:MNL-eq-suff} hold,
the latter with $\delta>\gamma L^2/2$. 
There exists $\varepsilon>0$ such that
\begin{equation}\label{eq:two-margins-total-coverage}
\frac{\partial Q_O(\theta)}{\partial\baseQ}
\begin{cases}
<0,&\theta\in(\theta_O^\star,\theta_O^\star+\varepsilon),\\
\in(0,1),&\theta\in(\overline\theta-\varepsilon,\overline\theta).
\end{cases}
\end{equation}
Moreover, the tariff rises at every fixed private coverage, whereas the
premium paid falls on both intervals:
\begin{equation}\label{eq:two-margins-prices}
\frac{\partial t_O(q;\baseQ)}{\partial\baseQ}>0\quad(0<q<L),
\qquad
\frac{\partial p_O(\theta;\baseQ)}{\partial\baseQ}<0
\quad\bigl(\theta\in(\theta_O^\star,\theta_O^\star+\varepsilon)
\cup(\overline\theta-\varepsilon,\overline\theta)\bigr).
\end{equation}
\end{proposition}

Two forces drive these comparisons. Just above the exclusion threshold,
the threshold rises so quickly that private coverage falls by more than
the public expansion. At the top, public coverage reduces the insurer's
loss on comprehensive coverage, weighted by own-demand responsiveness,
which weakens the incentive to shed high-risk buyers. Although tariffs
rise at fixed private coverage, buyers on both intervals purchase less
private coverage and pay lower premia.

\subsection{Subsidies with MNL demand}\label{sec:mnl-subsidies}

We now consider the subsidy introduced in Subsection~\ref{sec:hotelling-subsidies} under MNL demand and uniform
risk types. To ensure a unique symmetric equilibrium with exclusion, suppose
\begin{equation}\label{eq:ri-mnl-bounds}
  \delta\geq\frac\gamma2\left(L+\frac r\gamma\right)^2
 \quad\text{and} \quad
 \overline\theta-\underline\theta>2(\gamma L+r).
\end{equation}

\begin{proposition}[Pass-through with MNL demand]
\label{prop:ri-mnl}
Suppose risk types are uniformly distributed and demand is MNL.
An increase in the subsidy weakly increases coverage for every type
in both regimes, strictly for types purchasing positive but
incomplete coverage. Moreover, under~\eqref{eq:ri-mnl-bounds},
\[
-\frac{\partial_r t_O(q;r)}q>1
=-\frac{\partial_r t_M(q;r)}q
\qquad(0<q\leq L).
\]
\end{proposition}
Appendix~\ref{app:subsidies} derives the pass-through decomposition. The proof of the proposition is in Online Appendix~\ref{app:online-subsidies}.

\section{Evidence from California's Health Insurance Market}
\label{sec:california-evidence}

A central prediction of our model is that insurers sell their most
comprehensive coverage at a loss, financed by profits on less comprehensive contracts. We examine this prediction using financial data for California individual-market health insurance plans from 2016 to 2024. The data is consistent with this prediction: platinum, the highest standard coverage tier, has negative average profits in every year, whereas Bronze, Silver, and Gold each have positive average profits.

We use the Centers for Medicare \& Medicaid Services' Unified Rate Review files. These regulatory filings report earned premiums, incurred claims, risk-adjustment transfers, and enrollment. We match financial records to contemporaneous Covered California plan lists by plan identifier and metal tier. The resulting sample contains 1,398 plan-year observations, including 372 Platinum observations. Bronze, Silver, Gold, and Platinum have target actuarial values of 60, 70, 80, and 90 percent, respectively.\footnote{These
actuarial values refer to a standard population, not the realized share of
spending paid for each plan's enrollees. Income-eligible buyers can receive
cost-sharing reductions through Silver plans, some of which provide more
generous coverage than Platinum. Platinum is therefore the highest
\emph{standard} metal tier. Financial records for exchange-offered plan
identifiers may also include off-exchange purchasers.}
Appendix~\ref{app:california-data} describes the sources, sample construction,
and accounting adjustments.

For a plan $j$ in year $t$, let $P_{jt}$ denote earned premiums,
$R_{jt}$ signed risk-adjustment receipts, and $C_{jt}$ incurred claims net
of reinsurance and reported third-party reimbursements. We measure profit as
\begin{equation}
    D_{jt}=P_{jt}+R_{jt}-C_{jt}.
    \label{eq:california-profit}
\end{equation}
This is profit before administrative expenses, taxes, fees, and rebate
adjustments. Including risk adjustment is essential: transfers to plans
with higher-risk enrollees can offset the difference between premiums and
claims. We report dollar amounts per member-year and margins as profit
divided by premium revenue.

Table~\ref{tab:california-platinum} reports the components of Platinum
profitability. Risk-adjustment receipts are substantial, but premiums and
transfers together fall short of claims in every year. Annual losses range
from \$186 to \$1,936 per member-year, or approximately 2 to 19 percent of
premium revenue. In 2024, for example, premiums of \$10,163 and transfers of
\$8,576 per member-year finance claims of \$20,675, leaving a loss of
\$1,936. Thus, the negative margins persist after accounting for the
transfers intended to compensate insurers for differences in enrollee risk. \footnote{Although health insurance companies experienced an increase in profitability in 2020 due to pandemic-related lockdowns and a drop in routine care utilization, average profits on platinum plans remained negative.}

\begin{table}[t]
\centering
\caption{Platinum plan finances in California}
\label{tab:california-platinum}
\small
\begin{tabular}{lrrrrr}
\hline\hline
Year & $P$ & $R$ & $C$ & $D=P+R-C$ & $D/P$ \\
\hline
2016 & 6,133 & 4,379 & 10,768 & -255 & -4.2\% \\
2017 & 7,096 & 6,222 & 14,461 & -1,144 & -16.1\% \\
2018 & 8,449 & 6,018 & 15,906 & -1,440 & -17.0\% \\
2019 & 9,126 & 7,567 & 17,234 & -542 & -5.9\% \\
2020 & 9,153 & 7,676 & 17,014 & -186 & -2.0\% \\
2021 & 8,868 & 7,356 & 17,420 & -1,195 & -13.5\% \\
2022 & 8,586 & 6,637 & 16,863 & -1,641 & -19.1\% \\
2023 & 9,280 & 6,621 & 17,676 & -1,775 & -19.1\% \\
2024 & 10,163 & 8,576 & 20,675 & -1,936 & -19.0\% \\
\hline\hline
\end{tabular}

\medskip
\begin{minipage}{0.98\linewidth}
\footnotesize
\textit{Notes:} Dollar entries are nominal dollars per member-year.
$P$ is reported earned premium before MLR rebates; $R$ is the signed risk-adjustment receipt
before user fees (negative for a payment); $C$ is incurred claims net of
reinsurance and reported third-party reimbursements.
$D$ is profit before administrative costs, taxes, fees and rebate adjustments.
Dollar entries equal the corresponding totals divided
by total member-years; $D/P$ is the profit margin (profit as a share of premium). The sample comprises plan IDs matched to contemporaneous Covered California
plan lists; their financial records may include off-exchange purchasers.
Appendix~\ref{app:california-data} describes the accounting adjustments and sample exclusions. Figures are rounded.
Source: CMS Unified Rate Review files and Covered California.
\end{minipage}
\end{table}

\begin{figure}[t]
\centering
\begingroup
\pgfplotsset{compat=1.18}
\definecolor{caBronze}{HTML}{AC5726}
\definecolor{caSilver}{HTML}{456E93}
\definecolor{caGold}{HTML}{B68B05}
\definecolor{caPlatinum}{HTML}{992B66}
\begin{subfigure}[t]{0.485\textwidth}
\centering
\begin{tikzpicture}
\begin{axis}[
width=0.92\linewidth, height=5.8cm,
xmin=2015.7, xmax=2024.3, xtick={2016,2018,2020,2022,2024},
xticklabel style={/pgf/number format/1000 sep={}},
scaled ticks=false,
tick label style={font=\scriptsize},
label style={font=\scriptsize},
xlabel={Experience year},
axis lines=left, tick align=outside,
ymajorgrids=true, grid style={gray!20},
every axis plot/.append style={line width=0.9pt, mark size=1.6pt},
ylabel={Dollars}, ymin=-2250, ymax=2250, ytick={-2000,-1000,0,1000,2000},
legend to name=leg:california-tiers,
legend columns=4,
legend style={draw=none, font=\footnotesize, /tikz/every even column/.append style={column sep=0.5em}},
]
\addplot[color=caBronze,solid,mark=*] coordinates {(2016,1142.29380808) (2017,1065.45482225) (2018,1313.40495848) (2019,1432.85413473) (2020,1644.41713275) (2021,1305.22464345) (2022,1223.20543448) (2023,1404.50930385) (2024,1713.01636298)};
\addlegendentry{Bronze}
\addplot[color=caSilver,dashed,mark=square*] coordinates {(2016,806.21019083) (2017,680.40549652) (2018,1774.67891013) (2019,1780.27134181) (2020,1409.35596369) (2021,662.89616925) (2022,345.43148974) (2023,410.37581148) (2024,577.97471097)};
\addlegendentry{Silver}
\addplot[color=caGold,dashdotted,mark=triangle*] coordinates {(2016,544.29748807) (2017,481.98560460) (2018,1225.51638074) (2019,1537.65591882) (2020,1759.32610225) (2021,891.60170229) (2022,410.20574952) (2023,390.44721942) (2024,840.65767747)};
\addlegendentry{Gold}
\addplot[color=caPlatinum,solid,mark=diamond*] coordinates {(2016,-255.42466727) (2017,-1143.71346484) (2018,-1439.61605189) (2019,-541.94809336) (2020,-186.18662515) (2021,-1194.95583356) (2022,-1640.58263574) (2023,-1775.13928409) (2024,-1935.90908114)};
\addlegendentry{Platinum}
\addplot[gray, thin, no markers, forget plot] coordinates {(2015.7,0) (2024.3,0)};
\end{axis}
\end{tikzpicture}
\caption{Profit per member-year}
\label{fig:california-profit-levels}
\end{subfigure}
\hfill
\begin{subfigure}[t]{0.485\textwidth}
\centering
\begin{tikzpicture}
\begin{axis}[
width=0.92\linewidth, height=5.8cm,
xmin=2015.7, xmax=2024.3, xtick={2016,2018,2020,2022,2024},
xticklabel style={/pgf/number format/1000 sep={}},
scaled ticks=false,
tick label style={font=\scriptsize},
label style={font=\scriptsize},
xlabel={Experience year},
axis lines=left, tick align=outside,
ymajorgrids=true, grid style={gray!20},
every axis plot/.append style={line width=0.9pt, mark size=1.6pt},
ylabel={Profit margin}, ymin=-23, ymax=36, ytick={-20,-10,0,10,20,30},
]
\addplot[color=caBronze,solid,mark=*] coordinates {(2016,28.95382671) (2017,25.10084001) (2018,27.15151591) (2019,26.60014389) (2020,28.86838764) (2021,22.31355166) (2022,20.74577365) (2023,22.37581170) (2024,25.10764075)};
\addplot[color=caSilver,dashed,mark=square*] coordinates {(2016,16.46072060) (2017,11.99870203) (2018,24.46428668) (2019,23.21040874) (2020,19.22744189) (2021,9.06503433) (2022,4.75347639) (2023,5.45774419) (2024,7.27687355)};
\addplot[color=caGold,dashdotted,mark=triangle*] coordinates {(2016,10.60504734) (2017,8.22503729) (2018,17.57493014) (2019,20.35499374) (2020,22.69945714) (2021,11.55785411) (2022,5.44617253) (2023,4.85827671) (2024,9.48532214)};
\addplot[color=caPlatinum,solid,mark=diamond*] coordinates {(2016,-4.16446876) (2017,-16.11870459) (2018,-17.03908225) (2019,-5.93868576) (2020,-2.03424349) (2021,-13.47456192) (2022,-19.10719679) (2023,-19.12906954) (2024,-19.04911328)};
\addplot[gray, thin, no markers, forget plot] coordinates {(2015.7,0) (2024.3,0)};
\end{axis}
\end{tikzpicture}
\caption{Profit margin}
\label{fig:california-profit-margins}
\end{subfigure}

\par\smallskip
\ref{leg:california-tiers}
\endgroup
\caption{Profit by coverage tier in California, 2016--2024}
\label{fig:california-profits}
\begin{minipage}{0.98\linewidth}
\footnotesize
\textit{Notes:} Profit equals earned premiums plus risk-adjustment
receipts minus net claims, before administrative expenses, taxes,
fees, and rebate adjustments. Panel (a) depicts total profit in each
tier-year by member-years; Panel (b) depicts  total profit as a share of premium revenue. Dollar values are nominal.
\end{minipage}
\end{figure}
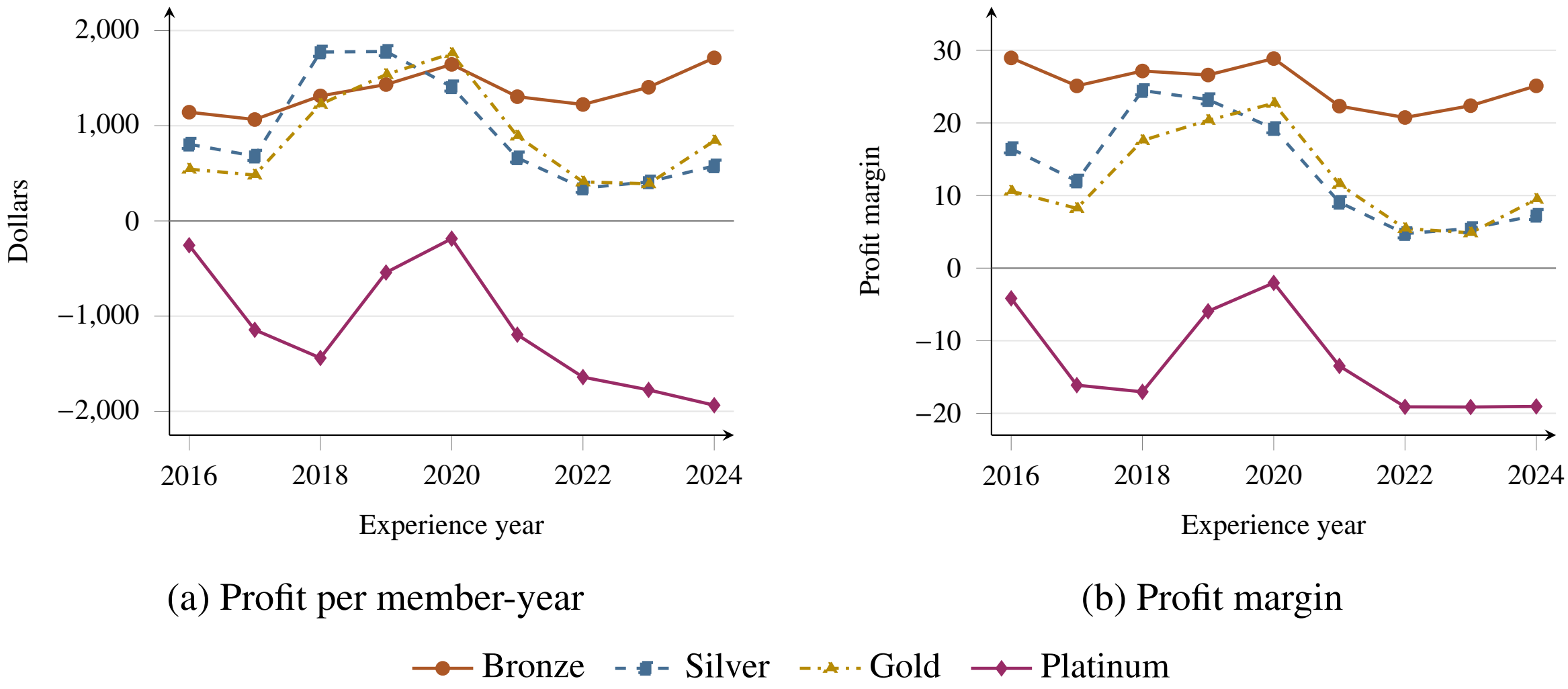

Figure~\ref{fig:california-profits} compares the four coverage tiers.
Panel~(\subref{fig:california-profit-levels}) reports profit per member-year;
Panel~(\subref{fig:california-profit-margins}) expresses profit as a share of
premium revenue. Both panels show a persistent contrast between Platinum
and the other tiers. In 2024, Bronze, Silver, and Gold generate profits of
\$1,713, \$578, and \$841 per member-year, respectively, corresponding to
margins of 25.1, 7.3, and 9.5 percent. Platinum's margin is $-19.0$ percent.
Therefore, consistently with the model, losses on comprehensive coverage
 are financed by profits elsewhere in the insurer's offering.

\section{Conclusion}

We study equilibrium in markets with adverse selection when firms are horizontally differentiated. With sufficient horizontal differentiation, a symmetric pure-strategy equilibrium exists, is unique, and features exclusion at the bottom and
full coverage at the top. Insurers optimally sell comprehensive coverage
at a loss, financed by profits on intermediate contracts, a pattern
consistent with plan-level data from California. Cross-subsidization
reverses the familiar effects of competition in markets with private values: it expands inclusion at the bottom but worsens coverage distortions for
high-risk buyers due to lemon dropping. The extensive margin increases distortions even under monopoly, unlike in private values, where the extensive margin alleviates screening distortions. With imperfect competition, public coverage can crowd out private coverage by more than one for one, and subsidies can be passed through more than one for one.

Our results caution against assuming uniform markups or evaluating policies solely by their average effects. Policies that differentially affect margins across contracts, such as risk adjustment, alter insurers’ incentives to engage in lemon-dropping and can thereby affect the entire coverage schedule.

\newpage

\appendix 
\section{Appendix: Hotelling}

Throughout the appendices, we write
\[
g_k:=\frac{q_k^2}{2}-\frac{w_k}{\gamma},
\qquad k\in\{M,O\},
\]
omitting the regime subscript when there is no ambiguity.

\subsection{Hotelling equilibrium analysis}

Throughout the proofs, we refer to phase~I as the local monopoly region and phase~II as the symmetric competition region. 
\begin{lemma}\label{lem:mon-hotel}
In the Hotelling model, \eqref{eq:Hotelling-ODE} characterizes equilibrium coverage in any pure-strategy symmetric equilibrium.
\end{lemma}

\begin{proof}[Proof of Lemma~\ref{lem:mon-hotel}]
In phase~II, results readily follow from the Euler equation. In phase~I, said equation is
\[
-2w(\theta)+\frac\gamma2q(\theta)^2
=-\gamma\dot q(\theta)w(\theta).
\]
The solution $\dot q=1/\gamma$, initialized at $q(\theta^*)=w(\theta^*)=0$, satisfies
\[
q(\theta)=\frac{\theta-\theta^*}{\gamma},
\qquad
w(\theta)=\int_{\theta^*}^{\theta}q(s)ds
=\frac{(\theta-\theta^*)^2}{2\gamma}
=\frac\gamma2q(\theta)^2,
\]
and therefore solves the Euler equation.
\end{proof}

\begin{proof}[Proof of Proposition~\ref{prop:hotel-profit}]
\noindent\emph{Step 1: Full coverage is strictly loss-making.}
In the local-monopoly region, $\dot q_O=1/\gamma$ and
$\dot w_O=q_O$. Since coverage and utility from private coverage vanish at inclusion,
\[
w_O(\theta)=\frac{\gamma}{2}q_O(\theta)^2
\qquad(\theta_O^\star\leq\theta\leq\widehat\theta).
\]
At the phase switch, $w_O(\widehat\theta)=\tau$, so
$q_O(\widehat\theta)=\sqrt{2\tau/\gamma}\in(0,L)$.

In the competitive region, the Hotelling coverage equation and
per-type profit are
\[
\dot q_O=\frac1\gamma-\frac{\pi_O}{2\tau\gamma},
\qquad
\pi_O=\gamma\left(Lq_O-\frac{q_O^2}{2}\right)-w_O.
\]
Together with $\dot w_O=q_O$, these give
\begin{align*}
\frac{d}{d\theta}
\left(w_O-\frac{\gamma q_O^2}{2}\right)
&=q_O(1-\gamma\dot q_O)
=\frac{q_O\pi_O}{2\tau}\\
&=\frac{\gamma q_O^2(L-q_O)}{2\tau}
-\frac{q_O}{2\tau}
 \left(w_O-\frac{\gamma q_O^2}{2}\right).
\end{align*}
Since the derivative of $e^{w_O/(2\tau)}$ is
$e^{w_O/(2\tau)}q_O/(2\tau)$, multiplication by this factor yields
\[
\frac{d}{d\theta}
\left[
e^{w_O/(2\tau)}
\left(w_O-\frac{\gamma q_O^2}{2}\right)
\right]
=
\frac{\gamma}{2\tau}
e^{w_O/(2\tau)}q_O^2(L-q_O)>0
\qquad(\widehat\theta<\theta<\overline\theta).
\]
The expression in brackets is zero at $\widehat\theta$.
Integrating over the positive-length competitive interval therefore
makes it strictly positive at $\overline\theta$. Since
$q_O(\overline\theta)=L$,
\[
\pi_O(\overline\theta)
=\frac{\gamma L^2}{2}-w_O(\overline\theta)<0.
\]
By continuity, choose $\theta^{**}\in(\widehat\theta,\overline\theta)$
sufficiently close to the top that profit is negative and both
regimes provide positive private coverage on
$(\theta^{**},\overline\theta)$. This proves~(i).

\medskip
\noindent\emph{Step 2: Oligopoly provides less coverage near the top.}
The monopoly schedule satisfies $\dot q_M=1/\gamma$ wherever
private coverage is positive. Hence, on
$(\theta^{**},\overline\theta)$,
\[
\dot q_O-\dot q_M=-\frac{\pi_O}{2\tau\gamma}>0.
\]
Both schedules end at full private coverage,
$q_M(\overline\theta)=q_O(\overline\theta)=L$.
Integrating backward from that endpoint gives
\[
q_M(\theta)-q_O(\theta)
=
\int_\theta^{\overline\theta}
[\dot q_O(t)-\dot q_M(t)]\,dt
=
-\frac1{2\tau\gamma}
\int_\theta^{\overline\theta}\pi_O(t)\,dt>0.
\]
This proves~(ii).
\end{proof}

Since Lemma~\ref{lem:mon-hotel} gives $\dot q=1/\gamma$ in phase~I of
either regime, coverage there is $q(\theta)=(\theta-\theta^\star)/\gamma$
and, by incentive compatibility, $w(\theta)=\tfrac\gamma2 q(\theta)^2$.
Writing $s\equiv\sqrt{2\tau/\gamma}$, the transition therefore occurs at
\begin{equation}\label{eq:hotelling-switch-constants}
q(\widehat\theta)=s,
\qquad
\widehat\theta=\theta^\star+\gamma s,
\qquad
\pi(\widehat\theta)=\gamma s(L-s),
\end{equation}
in both the monopoly and the oligopoly regime. Phase~II is non-empty
precisely when $s<L$; otherwise the assignment reaches full coverage
before utility from private coverage attains $\tau$, the two insurers never compete for
the same buyer, and the regimes coincide.

\begin{proof}[Proof of Proposition~\ref{hotelling:oli}]
Throughout, write $s=\sqrt{2\tau/\gamma}$ and
$\Delta\equiv\overline\theta-\widehat\theta_O$.
If $s\geq L$, the regimes coincide, as established above, so their
inclusion thresholds are equal. Henceforth $s<L$, so $\Delta>0$.

\medskip
\noindent\emph{Step 1: Monopoly closed form.}
In symmetric phase~II of the Hotelling model, $\mu=0$. With $f$ uniform,
equation~\eqref{eq:mono-reduced-q} therefore reduces to
$\dot q_M=1/\gamma$, which by Lemma~\ref{lem:mon-hotel} also describes
phase~I. Coverage is thus linear in type throughout, and the terminal
condition $q_M(\overline\theta)=L$ pins down
\begin{equation}\label{eq:hotelling-mono-cutoff}
\theta^\star_M=\overline\theta-\gamma L,
\qquad
\widehat\theta_M=\overline\theta-\gamma(L-s).
\end{equation}
Since $g_M\equiv0$ and $\mu=0$ above
the transition, $g_M$ remains zero in phase~II; hence
$\pi_M(\overline\theta)=\gamma g_M(\overline\theta)=0$.

\medskip
\noindent\emph{Step 2: The oligopoly assignment is non-decreasing.}
By~\eqref{eq:hotelling-switch-constants} and~\eqref{eq:Hotelling-ODE},
using $\tau=\gamma s^2/2$,
\[
\dot q_O(\widehat\theta_O^{+})
=\frac1\gamma-\frac{\gamma s(L-s)}{2\gamma\tau}
=\frac{2s-L}{\gamma s}\geq0
\]
under the maintained condition $s\geq L/2$. Suppose $\dot q_O$ were
negative somewhere above $\widehat\theta_O$. Then there is a first type
$\widetilde\theta$ at which $\dot q_O(\widetilde\theta)=0$ and
$\ddot q_O(\widetilde\theta)\leq0$. Differentiating
\eqref{eq:Hotelling-ODE} and using
$\dot\pi_O=\gamma(L-q_O)\dot q_O-q_O$ gives
\[
\ddot q_O(\widetilde\theta)
=-\frac{\dot\pi_O(\widetilde\theta)}{2\gamma\tau}
=\frac{q_O(\widetilde\theta)}{2\gamma\tau}>0,
\]
a contradiction. Hence $\dot q_O\geq0$, and together with
$q_O(\overline\theta)=L$ also $q_O\leq L$, throughout.

\medskip
\noindent\emph{Step 3: A threshold identity.}
Integrating $\dot q_O$ from $\theta^\star_O$, where $q_O=0$, and using
$\dot q_O=1/\gamma$ on $[\theta^\star_O,\widehat\theta_O]$ together
with~\eqref{eq:Hotelling-ODE} above the transition,
\[
L=q_O(\overline\theta)
=\frac{\overline\theta-\theta^\star_O}{\gamma}
-\frac{1}{2\gamma\tau}\int_{\widehat\theta_O}^{\overline\theta}
\pi_O(\theta)\,d\theta.
\]
Substituting~\eqref{eq:hotelling-mono-cutoff} yields
\begin{equation}\label{eq:hotelling-threshold-identity}
\theta^\star_M-\theta^\star_O
=\frac{1}{2\tau}
\int_{\widehat\theta_O}^{\overline\theta}\pi_O(\theta)\,d\theta.
\end{equation}
It therefore suffices to show that integrated phase-II profit is
strictly positive.

\medskip
\noindent\emph{Step 4: Integrated profit is positive.}
Suppose, by contradiction, that $\theta^\star_O\geq\theta^\star_M$. By~\eqref{eq:hotelling-switch-constants}, $\widehat\theta_k=\theta^\star_k+\gamma s$ 
in either regime, so this supposition is equivalent to
$\widehat\theta_O\geq\widehat\theta_M$ and hence, by
\eqref{eq:hotelling-mono-cutoff},
\begin{equation}\label{eq:hotelling-Delta-bound}
\Delta\leq\overline\theta-\widehat\theta_M=\gamma(L-s).
\end{equation}
By Step 2, $\dot q_O\geq0$ and $q_O\leq L$, so for $\theta<\overline\theta$
\[
\dot\pi_O(\theta)=-q_O(\theta)+\gamma\bigl(L-q_O(\theta)\bigr)
\dot q_O(\theta)\geq-q_O(\theta)>-L.
\]
Integrating from $\widehat\theta_O$, where
$\pi_O(\widehat\theta_O)=\gamma s(L-s)$ by~\eqref{eq:hotelling-switch-constants},
\[
\pi_O(\theta)>\gamma s(L-s)-L\bigl(\theta-\widehat\theta_O\bigr),
\]
and therefore
\[
\int_{\widehat\theta_O}^{\overline\theta}\pi_O(\theta)\,d\theta
>\Delta\,\gamma s(L-s)-\frac{L\Delta^2}{2}
\geq s\Delta^2-\frac{L\Delta^2}{2}
=\Delta^2\left(s-\frac{L}{2}\right)\geq0,
\]
where the second inequality uses~\eqref{eq:hotelling-Delta-bound} and the
last uses $s\geq L/2$. By~\eqref{eq:hotelling-threshold-identity} this
gives $\theta^\star_M>\theta^\star_O$, contradicting the supposition.
\end{proof}

\subsection{Hotelling public coverage}

\label{app:hotelling-public-coverage}

\begin{proof}[Proof of Proposition~\ref{prop:hotelling-public-coverage}]
Throughout, increasing $\underline Q$ is equivalent to decreasing
$L=1-\underline Q$, with $\gamma$, $\tau$, and the physical type support
fixed. In particular,
\begin{equation}\label{eq:hotelling-public-conversion}
\frac{\partial q_k}{\partial\underline Q}=-\partial_Lq_k,
\qquad
\frac{\partial Q_k}{\partial\underline Q}=1-\partial_Lq_k.
\end{equation}
The proof first handles monopoly directly, then differentiates the
coverage-indexed duopoly equations. This keeps the inclusion cutoffs
endogenous rather than comparing trajectories with a common initial type.

\medskip
\noindent\emph{Step 1: Monopoly and duopoly without a competitive interval.}
The verified monopoly allocation is
\[
q_M(\theta;L)
=\max\left\{0,L-\frac{\overline\theta-\theta}{\gamma}\right\},
\qquad
w_M(\theta;L)=\frac{\gamma}{2}q_M(\theta;L)^2.
\]
Thus $\theta_M^\star=\overline\theta-\gamma L$, so
$d\theta_M^\star/d\underline Q=\gamma$. At a type that participates, $\partial_Lq_M=1$ and $\partial_Lw_M=\gamma q_M>0.$


\medskip
\noindent\emph{Step 2: Fixed units and the competitive duopoly equations.}
For the remainder, suppose $\tau<\gamma L^2/2$. To simplify the sensitivity
calculations, change units using only the fixed primitives $\gamma$ and
$\tau$:
\[
\widehat q=\frac{q}{\sqrt{2\tau/\gamma}},\qquad
\widehat L=\frac{L}{\sqrt{2\tau/\gamma}},\qquad
\widehat\theta=\frac{\theta}{\sqrt{2\gamma\tau}},\qquad
(\widehat w,\widehat\pi)=\frac{(w,\pi)}{2\tau}.
\]
Then $d\widehat w/d\widehat\theta=\widehat q$ and
$\widehat\pi=\widehat L\widehat q-\widehat q^2/2-\widehat w$.
These units set $\gamma=1$ and $\tau=1/2$, without holding normalized $L$
fixed. In particular,
\begin{equation}\label{eq:hotelling-public-fixed-units}
\partial_{\widehat L}\widehat q=\partial_Lq.
\end{equation}
For either cutoff, the ratio of the type unit $\sqrt{2\gamma\tau}$ to
the coverage unit $\sqrt{2\tau/\gamma}$ is $\gamma$. Restoring units
therefore multiplies its derivative with respect to $L$ by $\gamma$.
Rent and profit derivatives change only by a positive constant. The
normalized coverage units need not have $\widehat L\leq1$.

Drop hats until the units are restored in Step 6. The competitive
parameter range becomes
\begin{equation}\label{eq:hotelling-public-normalized-range}
1<L\leq\frac2{\sqrt3}<\frac76,
\qquad
\overline\theta-\underline\theta\geq\frac65L.
\end{equation}
Phase I ends at $q=1$, $w=1/2$, while full coverage is $q=L$.
Let $\Theta_O(q,L)$ be the inverse assignment on the competitive segment,
and define
\[
\Pi_O(q,L):=\pi_O(\Theta_O(q,L);L).
\]
This distinguishes profit derivatives at fixed \emph{coverage} from those at
fixed \emph{type}. Since $\dot q_O=1-\pi_O>0$ and
$\dot\pi_O=(L-q_O)\dot q_O-q_O$, the inverse profit equation is
\begin{equation}\label{eq:hotelling-public-inverse-profit}
\partial_q\Pi_O(q,L)
=L-q-\frac{q}{1-\Pi_O(q,L)},
\qquad
\Pi_O(1,L)=L-1.
\end{equation}
All following denominators are strictly positive on the verified branch.
The initial value and right-hand side are smooth in $L$ there, so the
solution and its first hitting quantities are differentiable in $L$.

\medskip
\noindent\emph{Step 3: Profit derivatives at fixed coverage and at the top.}
Differentiating~\eqref{eq:hotelling-public-inverse-profit} with respect to
$L$ gives
\begin{equation}\label{eq:hotelling-public-profit-L}
\partial_q\partial_L\Pi_O
+\frac{q}{(1-\Pi_O)^2}\partial_L\Pi_O=1,
\qquad
\partial_L\Pi_O(1,L)=1.
\end{equation}
The integrating factor is positive, as are the initial value and forcing
term. Hence
\begin{equation}\label{eq:hotelling-public-profit-L-positive}
\partial_L\Pi_O(q,L)>0.
\end{equation}
Differentiating~\eqref{eq:hotelling-public-inverse-profit} with respect to
$q$ instead gives
\[
\partial_q^2\Pi_O
=-1-\frac1{1-\Pi_O}
-\frac{q}{(1-\Pi_O)^2}\partial_q\Pi_O.
\]
Adding this equation to~\eqref{eq:hotelling-public-profit-L},
\begin{equation}\label{eq:hotelling-public-diagonal-profit}
\partial_q(\partial_L\Pi_O+\partial_q\Pi_O)
+\frac{q}{(1-\Pi_O)^2}
 (\partial_L\Pi_O+\partial_q\Pi_O)
=-\frac1{1-\Pi_O}<0.
\end{equation}
Its initial value is
\begin{align*}
(\partial_L\Pi_O+\partial_q\Pi_O)(1,L)
&=1+(L-1)-\frac1{2-L}=L-\frac1{2-L}
=-\frac{(L-1)^2}{2-L}<0.
\end{align*}
The same integrating-factor argument therefore yields
\begin{equation}\label{eq:hotelling-public-diagonal-negative}
\partial_L\Pi_O+\partial_q\Pi_O<0.
\end{equation}
At the fixed highest type, coverage is $q=L$. The chain rule consequently
implies
\begin{equation}\label{eq:hotelling-public-top-profit-L}
\frac{d}{dL}\pi_O(\overline\theta;L)
=\frac{d}{dL}\Pi_O(L,L)
=(\partial_L\Pi_O+\partial_q\Pi_O)(L,L)<0.
\end{equation}
The distinction between this derivative and
\eqref{eq:hotelling-public-profit-L-positive} is essential: top coverage
changes when $L$ changes.

\medskip
\noindent\emph{Step 4: Coverage at a fixed competitive-region type.}
Imposing full coverage at the fixed upper type gives
\begin{equation}\label{eq:hotelling-public-inverse-assignment}
\Theta_O(q,L)
=\overline\theta-\int_q^L\frac{dt}{1-\Pi_O(t,L)}.
\end{equation}
Differentiating, and using
\eqref{eq:hotelling-public-profit-L-positive},
\begin{align}
\partial_q\Theta_O(q,L)&=\frac1{1-\Pi_O(q,L)}>0,
\label{eq:hotelling-public-inverse-q}\\
\partial_L\Theta_O(q,L)
&=-\frac1{1-\Pi_O(L,L)}
-\int_q^L\frac{\partial_L\Pi_O(t,L)}{(1-\Pi_O(t,L))^2}\,dt<0.
\label{eq:hotelling-public-inverse-L}
\end{align}
The derivative of $1/(1-\Pi_O(t,L))$ with respect to $t$ is
$\partial_q\Pi_O(t,L)/(1-\Pi_O(t,L))^2$. Hence the endpoint terms in the
sum of the preceding equations can be written as an integral:
\begin{align}
\partial_L\Theta_O+\partial_q\Theta_O
&=-\int_q^L
\frac{\partial_L\Pi_O(t,L)+\partial_q\Pi_O(t,L)}
     {(1-\Pi_O(t,L))^2}\,dt>0,
\qquad q<L.
\label{eq:hotelling-public-inverse-sum}
\end{align}
The sign follows from~\eqref{eq:hotelling-public-diagonal-negative}.
Implicitly differentiating
$\Theta_O(q_O(\theta;L),L)=\theta$ at a fixed type now gives
\begin{equation}\label{eq:hotelling-public-competitive-crowdout}
0<\partial_Lq_O(\theta;L)
=-\frac{\partial_L\Theta_O}{\partial_q\Theta_O}<1,
\qquad \widehat\theta_O<\theta<\overline\theta.
\end{equation}
At $\overline\theta$, $q_O=L$ instead gives $\partial_Lq_O=1$.
Equation~\eqref{eq:hotelling-public-conversion} proves the competitive-region
and top coverage comparisons.

\medskip
\noindent\emph{Step 5: Moving cutoffs and more than one-for-one crowd-out in phase I.}
Write the length of the competitive segment as
\[
\ell_O(L):=\overline\theta-\widehat\theta_O(L)
=\int_1^L\frac{dq}{1-\Pi_O(q,L)}.
\]
The preceding differentiation gives
\begin{equation}\label{eq:hotelling-public-length-derivative}
\ell_O'(L)
=\frac1{1-\Pi_O(L,L)}
+\int_1^L\frac{\partial_L\Pi_O(q,L)}{(1-\Pi_O(q,L))^2}\,dq>0.
\end{equation}
This already establishes that both cutoffs rise with public coverage. To
sign total coverage in phase I, we need the stronger conclusion
$\ell_O'(L)>1$. We establish the requisite bounds explicitly.

Profit cannot exceed its transition value $L-1$. At the initial point,
\eqref{eq:hotelling-public-inverse-profit} gives a negative derivative.
At a putative first return to $\Pi_O=L-1$, with $1\leq q\leq L$, it gives
\[
\partial_q\Pi_O
=L-q-\frac{q}{2-L}
\leq L-1-\frac1{2-L}<0,
\]
contradicting a return from below. Thus
\begin{equation}\label{eq:hotelling-public-profit-upper-bound}
\Pi_O(q,L)\leq L-1,
\qquad
1-\Pi_O(q,L)\geq2-L>\frac56.
\end{equation}
Substitute this denominator bound into
\eqref{eq:hotelling-public-inverse-profit} and integrate from $1$ to $q$:
\begin{align*}
\Pi_O(q,L)
&\geq (L-1)+\int_1^q\left(L-t-\frac{t}{2-L}\right)dt=(L-1)+L(q-1)
-\frac{q^2-1}{2}\left(1+\frac1{2-L}\right).
\end{align*}
The last expression is concave in $q$, so its minimum over $[1,L]$ is
attained at an endpoint. At $q=1$ it is $L-1>0$; at $q=L$ it is
\[
-\frac{(L-1)^2[1+(L-1)/2]}{2-L}
\geq-\frac{13}{10}(L-1)^2,
\]
since $L-1<1/6$. Consequently,
\begin{equation}\label{eq:hotelling-public-profit-lower-bound}
\Pi_O(q,L)\geq-\frac{13}{10}(L-1)^2,
\qquad
1-\Pi_O(q,L)
\leq1+\frac{13}{360}<\frac65.
\end{equation}
Equation~\eqref{eq:hotelling-public-profit-L}, its positive forcing term,
and its integrating factor give
\begin{align*}
\partial_L\Pi_O(q,L)
&\geq
\exp\left\{-\int_1^q
\frac{t}{(1-\Pi_O(t,L))^2}\,dt\right\}\geq
\exp\left\{-\frac{L(L-1)}{(2-L)^2}\right\}
\geq e^{-7/25}\geq\frac{18}{25}.
\end{align*}
Combining this with~\eqref{eq:hotelling-public-profit-lower-bound} yields
\[
\frac{\partial_L\Pi_O(q,L)}{(1-\Pi_O(q,L))^2}\geq\frac12,
\qquad
\frac1{1-\Pi_O(L,L)}
\geq1-\frac{13}{10}(L-1)^2.
\]
Substitution into~\eqref{eq:hotelling-public-length-derivative} therefore
proves
\begin{align}
\ell_O'(L)-1
&\geq\frac{L-1}{2}-\frac{13}{10}(L-1)^2
\geq\frac{17}{60}(L-1)>0.
\label{eq:hotelling-public-length-strict}
\end{align}

Phase I has fixed length one in these units, because its coverage grows at
unit speed from $0$ to $1$. Thus
\begin{align*}
\widehat\theta_O(L)&=\overline\theta-\ell_O(L),\\
\theta_O^\star(L)&=\overline\theta-\ell_O(L)-1,\\
q_O(\theta;L)&=\theta-\theta_O^\star(L)
\quad(\theta_O^\star<\theta<\widehat\theta_O).
\end{align*}
Both cutoff derivatives with respect to $L$ equal $-\ell_O'(L)$, while
phase-I coverage satisfies
\[
\partial_Lq_O(\theta;L)=\ell_O'(L)>1.
\]
Equation~\eqref{eq:hotelling-public-conversion} gives the negative effect
on total contractual coverage in phase I. Excluded types have $q_O=0$
and $Q_O=\underline Q$ locally, giving the remaining case.

\medskip
\noindent\emph{Step 6: Rents, losses at the top, and restoration of units.}
The zero-premium baseline and the envelope condition give
\[
w_O(\theta;L)
=\int_{\underline\theta}^{\theta}q_O(t;L)\,dt.
\]
Coverage is continuous at both moving cutoffs. Splitting this integral at
the cutoffs and differentiating introduces no net boundary term: coverage
is zero at inclusion and agrees on the two sides of the competition
threshold. By Steps 4--5, $\partial_Lq_O$ is strictly positive on each participation segment and zero on the excluded segment. Hence
$\partial_Lw_O(\theta;L)>0$ at every type who participates, so utility from private coverage strictly
decreases as public coverage increases. Step 1 established the same claim
for monopoly.

The coverage derivatives in~\eqref{eq:hotelling-public-conversion} are
unchanged by our fixed normalization. By
\eqref{eq:hotelling-public-fixed-units}, restoring units multiplies cutoff
sensitivities by $\gamma$. Thus~\eqref{eq:hotelling-public-length-strict}
yields
\[
\frac{d\theta_O^\star}{d\underline Q}
=\frac{d\widehat\theta_O}{d\underline Q}>\gamma.
\]
The sign in~\eqref{eq:hotelling-public-top-profit-L} is also preserved,
so $d\pi_O(\overline\theta)/d\underline Q>0$ in original units.
Finally, the original top coverage equation is
\[
\dot q_O(\overline\theta)
=\frac1\gamma-\frac{\pi_O(\overline\theta)}{2\tau\gamma}.
\]
Differentiation at fixed $\gamma$ and $\tau$ proves the top-slope claim.
The boundary $\tau=\gamma L^2/2$ separates this case from the coincident
monopoly--duopoly allocation already treated in Step 1. All local claims
are along the verified equilibrium branch; at a moving type cutoff only
one-sided comparisons are asserted.
\end{proof}

\begin{proof}[Proof of Corollary~\ref{cor:hotelling-public-tariffs}]
Under monopoly, $w_M=\gamma q_M^2/2$ and
$\theta=\overline\theta-\gamma(L-q_M)$, so
\[
p_M(\theta)
=\theta q_M+\gamma q_M(L-q_M)=\overline\theta q_M.
\]
Thus the tariff does not depend on public coverage, while the premium of a type who participates has derivative $-\overline\theta<0$ because
$\partial_{\underline Q}q_M=-1$. This also handles duopoly without a
competitive segment.

For competitive duopoly, use the fixed normalization from the proof of
Proposition~\ref{prop:hotelling-public-coverage}. Thus $\gamma=1$,
$\tau=1/2$, and the competitive segment starts at private coverage $q=1$.
All signs below are preserved on returning to original units.
In phase I,
\[
t_O(q,L)=[\theta_O^\star(L)+L]q
=[\overline\theta-\ell_O(L)-1+L]q.
\]
At fixed $q>0$,
\[
\partial_Lt_O(q,L)=[1-\ell_O'(L)]q<0
\]
by~\eqref{eq:hotelling-public-length-strict}. In phase II,
\[
t_O(q,L)=q\Theta_O(q,L)+\Pi_O(q,L),
\qquad
\partial_Lt_O=q\partial_L\Theta_O+\partial_L\Pi_O.
\]
Equations~\eqref{eq:hotelling-public-inverse-profit} and
\eqref{eq:hotelling-public-inverse-q} imply
$\partial_qt_O=\Theta_O+L-q$. Therefore
\[
\partial_q\partial_Lt_O=\partial_L\Theta_O+1,
\qquad
\partial_q^2\partial_Lt_O
=\frac{\partial_L\Pi_O}{(1-\Pi_O)^2}>0.
\]
So $q\mapsto\partial_Lt_O(q,L)$ is convex on $[1,L]$. Its endpoint values
are both negative:
\[
\partial_Lt_O(1,L)=1-\ell_O'(L)<0,
\]
\[
\partial_Lt_O(L,L)
=\partial_L\Pi_O(L,L)-\frac{L}{1-\Pi_O(L,L)}
=(\partial_L\Pi_O+\partial_q\Pi_O)(L,L)<0.
\]
A convex function on $[1,L]$ is bounded above by the larger endpoint value. Thus $\partial_Lt_O<0$ throughout the competitive segment, proving the fixed-contract comparison.

For a fixed phase-I type, $\partial_Lq_O=\ell_O'(L)$ gives
\begin{align*}
\partial_Lp_O(\theta;L)
&=[1-\ell_O'(L)]q_O
+[\theta_O^\star(L)+L]\ell_O'(L)\\
&=q_O+\ell_O'(L)[\theta_O^\star(L)+L-q_O]>0,
\end{align*}
since $\theta_O^\star\geq0$. For a fixed competitive-region type,
\begin{equation}\label{eq:hotelling-public-paid-premium}
\partial_Lp_O
=\partial_L\Pi_O
+[\theta+\partial_q\Pi_O]\partial_Lq_O.
\end{equation}
By~\eqref{eq:hotelling-public-profit-upper-bound},
$1/(1-\Pi_O)\leq6/5$. Using the fixed-top inverse assignment and
$\overline\theta\geq6L/5$,
\begin{align*}
\theta+\partial_q\Pi_O
&=\theta+L-q-\frac{q}{1-\Pi_O(q,L)}\geq\overline\theta-\frac65(L-q)+L-q-\frac65q \geq L-q\geq0.
\end{align*}
Because $\partial_L\Pi_O>0$ and $\partial_Lq_O>0$,
\eqref{eq:hotelling-public-paid-premium} is strictly positive, including at
the top.
\end{proof}

\section{Appendix: Random Utility}

\subsection{Equilibrium Candidate Coverage}

We first derive the differential equations characterizing the equilibrium allocation, assuming an equilibrium exists. This helps build intuition towards the proof of Theorem \ref{thm:random-utility-unified}.

Recall the seller's objective: Integrated profit $\pi(q,w)=\gamma\left(Lq-\frac{q^2}{2}\right)-w$ weighted by $f M$. If coverage is separating and differentiable, it
satisfies the Euler--Lagrange condition:
\begin{equation}\label{eq:ru-euler}
\frac{\partial}{\partial w}(fM\pi)
=\frac{d}{d\theta}\bigl[\gamma fM(L-q)\bigr].
\end{equation}
Under monopoly, a tariff change moves both arguments of $M$;
under oligopoly, it moves only the first. Evaluating the
derivatives at a symmetric profile gives
\[
\frac{1}{fM}\frac{\partial}{\partial w}(fM\pi)
=\begin{cases}
\mu(w)\pi-1,&\text{monopoly},\\
\eta(w)\pi-1,&\text{oligopoly},
\end{cases}
\]
whereas
\[
\frac{1}{\gamma fM}
\frac{d}{d\theta}\bigl[\gamma fM(L-q)\bigr]
=(L-q)\left(\frac{f'}f+\mu(w)q\right)-\dot q.
\]
Here the total derivative is
$\dot M(w,w)=M(w,w)\mu(w)q$ in both regimes.
Equating the two expressions yields
\[
\dot q=(L-q)\frac{f'}f+\frac1\gamma
+\mu(w)q(L-q)
-\begin{cases}
\mu(w)\pi/\gamma,&\text{monopoly},\\
\eta(w)\pi/\gamma,&\text{oligopoly}.
\end{cases}
\]
Using
\(
\frac\pi\gamma
=q(L-q)+\frac{q^2}{2}-\frac w\gamma\) and \(\eta=\mu+\kappa\)
gives the claimed coverage equations.

\subsection{Tariffs and verification}
\label{app:existence-verification}

In each model we construct a symmetric tariff and compare its profit
with the profit from an arbitrary deviation. Let $q$ denote private
coverage, $L\in(0,1]$ the coverage available above public insurance,
and $w$ the buyer's utility from private coverage. In the baseline model, the insurer's profit and the premium paid by a buyer of type $\theta$ are
\[
 \pi(q,w)=\gamma(Lq-q^2/2)-w,\qquad p=\theta q+\pi(q,w).
\]
Fix a candidate $(q^\star,w^\star)$ and write
$\pi^\star(\theta)=\pi(q^\star(\theta),w^\star(\theta))$.
Under oligopoly the rivals retain their candidate tariffs, so the
deviator's share of type $\theta$ at utility $w$ is
$D_\theta(w)=M(w,w^\star(\theta))$. Under symmetric-tariff monopoly all
tariffs move together, so $D_\theta(w)=M(w,w)$. In the latter case we
work with profit per insurer, which differs from joint profit by a
positive constant.

\paragraph{Feasibility.}
An incentive-compatible tariff gives nondecreasing coverage and
absolutely continuous utility with $\dot w=q$ almost everywhere. Relaxing coverage monotonicity and the premium constraint gives the larger class of absolutely
continuous $w\geq0$ with $0\leq q=\dot w\leq L$ almost everywhere.
This class contains every incentive-compatible tariff, including those with
pooling or jumps in coverage. In both classes the deviator may choose its
bottom utility and top coverage. It suffices to verify the profit bound
on the states reached by feasible tariffs. When the bound holds on the
larger class, it verifies optimality there as well.

Each candidate constructed below starts at $q^\star=w^\star=0$,
has absolutely continuous, nondecreasing coverage, and satisfies
$q^\star(\overline\theta)=L$. To see that it gives a feasible tariff, define its premium
$p^\star=\theta q^\star+\gamma[Lq^\star-(q^\star)^2/2]-w^\star$.
Since $\dot w^\star=q^\star$,
\begin{equation}\label{eq:oa-premium}
 \dot p^\star=[\theta+\gamma(L-q^\star)]\dot q^\star\geq0
 \qquad\text{almost everywhere}.
\end{equation}
Since $q^\star(\underline\theta)=w^\star(\underline\theta)=0$,
$p^\star(\underline\theta)=0$. Together with \eqref{eq:oa-premium}, this makes premia nonnegative
and constant on each interval of constant coverage. The assignment
$t(q^\star(\theta))=p^\star(\theta)$ defines a continuous tariff on
$[0,L]$, with $t(0)=0$. Indeed, $q^\star$ and $p^\star$ are continuous and
$p^\star$ takes the same value at any two types assigned the same
coverage. A type $\theta$ choosing the contract of $\vartheta$ obtains
$w^\star(\vartheta)+(\theta-\vartheta)q^\star(\vartheta)$. This is at
most $w^\star(\theta)$ because $w^\star$ is the integral of the
nondecreasing function $q^\star$. Hence each type optimally takes its
assigned contract.

\paragraph{Bounding deviations.}
Write $R_\theta(q,w)=D_\theta(w)\pi(q,w)$ and let $C(\theta)$ be the
candidate's accumulated profit through type $\theta$, so
$C(\underline\theta)=0$ and $C'=fD_\theta(w^\star)\pi^\star$.
Suppose $B(\theta,w)$ satisfies
\begin{equation}\label{eq:verification-inequality}
 f(\theta)R_\theta(q,w)
 \leq \partial_\theta B(\theta,w)+q\,\partial_w B(\theta,w).
\end{equation}
Along a deviation, $\dot w=q$, so the right side is the derivative of
$B(\theta,w(\theta))$. If $B(\underline\theta,w(\underline\theta))\geq0$
for every deviation, integration up to $\theta$ shows that $B(\theta,w)$
bounds the profit that a deviation ending at utility $w$ can earn from
types up to $\theta$. If also
$B(\overline\theta,w(\overline\theta))\leq C(\overline\theta)$ for every
deviation, none earns more than the candidate. In the constructions below
$B(\theta,w^\star(\theta))=C(\theta)$, so the bound is attained all along
the candidate. For a deviation on which \eqref{eq:verification-inequality}
is strict on a set of positive measure, total profit is strictly lower.

The bound may change along a deviation. Integrate on each side of the
switch, on which the respective bounds are absolutely continuous along
the path. If the new bound is at least the old bound at the switch,
their two increments sum to at most the terminal value minus the initial
value. Under Hotelling demand the bound on the local-monopoly interval
is nonlinear in $w$ and is attained on that interval. A different bound
applies once the deviator competes for its rival's buyers.

\paragraph{Smooth demand and bottom exclusion.}
An affine bound through accumulated candidate profit has the form
$B(\theta,w)=C(\theta)-\lambda_w(\theta)[w-w^\star(\theta)]$.
Its utility slope is the negative of the utility costate $\lambda_w$.
For absolutely continuous $\lambda_w$,
\begin{equation}\label{eq:verification-affine}
 \partial_\theta B+q\,\partial_w B
 = C'-\lambda_w(q-q^\star)-\dot\lambda_w(w-w^\star).
\end{equation}
Suppose the tangent plane of $R_\theta$ at the candidate supports
$R_\theta$ at every deviation state under consideration. For a baseline
candidate that separates above an exclusion cutoff $s$ and ends at
$q^\star(\overline\theta)=L$, set on separation
\[
 \lambda_w=-\gamma(L-q^\star)fM(w^\star,w^\star)
           =-fR_{\theta,q}(q^\star,w^\star).
\]
The Euler equation \eqref{eq:ru-euler} gives
$\dot\lambda_w=-fR_{\theta,w}(q^\star,w^\star)$.
Thus \eqref{eq:verification-affine} is exactly $f$ times the tangent
plane there. This uses the own-utility derivative of demand under
oligopoly and the diagonal derivative under monopoly.

On the excluded interval $q^\star=w^\star=\pi^\star=0$. Extend
$\lambda_w$ backwards continuously from $s$ using the same utility
equation, $\dot\lambda_w=fM(0,0)$. At $s$ we have
$\lambda_w+\gamma LfM(0,0)=0$, whereas below $s$
\[
 \frac{d}{d\theta}[\lambda_w+\gamma LfM(0,0)]
 =M(0,0)(f+\gamma L f')>0
\]
by Assumption~\ref{assmpt:1} and positive demand at zero.
Hence $-\lambda_w>fR_{\theta,q}(0,0)=\gamma LfM(0,0)$ below $s$.
As $q\geq0$, the right side of \eqref{eq:verification-affine} dominates
the tangent plane multiplied by $f$ there. The endpoint bounds follow
from $B(\underline\theta,w)=-\lambda_w(\underline\theta)w\geq0$
and $\lambda_w(\overline\theta)=0$. This proves global optimality
whenever the stated tangent support holds. Strict support identifies the
maximizing allocation up to equality almost everywhere.

\subsection{Equilibrium Existence in Random Utility Models}

\begin{proof}[Proof of Theorem \ref{thm:random-utility-unified}]
We allow all feasible monotone coverage schedules, including jumps.
Allocations are identified up to equality almost everywhere, with
coverage at the endpoints given by its one-sided traces.

\noindent\emph{Step 1: Large dispersion gives concavity.}
Nonnegative premiums imply
$0\le w\le w_{\max}=\overline\theta L+\gamma L^2/2$;
also $|\pi|\le w_{\max}$ on $[0,L]\times[0,w_{\max}]$.
The taste-density conditions give $C^2$ demand with positive own and
common-utility responses and negative rival-utility responses.
Indeed, translating the density over a fixed choice region justifies
differentiation, and its strict positivity gives positive probability
flows across indifference boundaries.
Scaling the fixed taste distribution gives, uniformly on the utility
square $[0,w_{\max}]^2$,
\[
\begin{gathered}
\partial_1M=O(\delta^{-1}),\qquad
\partial_{ij}M=O(\delta^{-2}),\\
\mu,\eta,\kappa=O(\delta^{-1}),\qquad
\mu',\eta'=O(\delta^{-2}).
\end{gathered}
\]
Shares are bounded away from zero. Both $\partial_1M$ and the
diagonal derivative $(\partial_1+\partial_2)M(w,w)$ are bounded
below by positive constants times $\delta^{-1}$.

For fixed rivals' utility, the Hessian of per-buyer expected profit is
\[
\nabla^2_{q,w}\left[\pi(q,w)M(w,\overline w)\right]
=
\begin{pmatrix}
-\gamma M & \gamma(L-q)\partial_1M\\
\gamma(L-q)\partial_1M & \pi\partial_{11}M-2\partial_1M
\end{pmatrix}.
\]
It is negative definite for all sufficiently large $\delta$:
its upper-left entry is bounded strictly below zero, its lower-right
entry is negative of order $\delta^{-1}$, and the squared
off-diagonal entry is of order $\delta^{-2}$.
For monopoly, replace the share derivatives by derivatives of
$M(w,w)$; the same argument applies. These concavity statements hold
on the entire coverage--utility rectangle, including infeasible pairs.
We also choose $\delta$ large enough that
$\gamma L^2\kappa(w)<1$ throughout $[0,w_{\max}]$.

\medskip
\noindent\emph{Step 2: Construct the separating allocation.}
Assumption~\ref{assmpt:1} gives
$-\alpha/(\gamma L)\le f'/f\le0$, where
$\alpha=-\gamma L\,\min_{\theta\in\Theta}(f'/f)\in[0,1)$.
For this construction only, extend $f'/f$ constantly beyond
$\overline\theta$.
Starting at a provisional cutoff $\theta^*\in
[\underline\theta,\overline\theta]$, solve
\eqref{eq:oli-reduced-q} and $\dot w=q$ with
$q(\theta^*)=w(\theta^*)=0$.
The right-hand sides are continuous in type and locally Lipschitz
in $(q,w)$, and initially
$\dot q(\theta^*)\ge(1-\alpha)/\gamma>0$.

Until coverage reaches $L$, the solution remains in
\begin{equation}\label{eq:ru-allocation-bounds}
0\le q\le L,\qquad
\frac{\gamma q^2}{2}\le w\le\gamma Lq.
\end{equation}
For the lower utility bound, the coverage equation implies
\[
\dot g+\eta(w)qg
=q(L-q)\left[\frac{f'}f-\kappa(w)q\right]\le0.
\]
An integrating factor and $g(\theta^*)=0$ give $g\le0$.
At the upper boundary $w=\gamma Lq$,
\[
\frac{d}{d\theta}(\gamma Lq-w)
=(L-q)\left(1+\gamma L\frac{f'}f\right)
+\gamma L\mu(w)(Lq-q^2/2)
+\frac{\gamma L\kappa(w)q^2}{2}>0.
\]
At $q=0$ in this region, $w=0$ and $\dot q>0$.
These boundary conditions establish \eqref{eq:ru-allocation-bounds}.
In particular, $w\le\gamma L^2<w_{\max}$, so Step 1 applies.
Moreover, $g\le0$ and $\gamma L^2\kappa<1$ imply
\[
\gamma\dot q
\ge(1-\alpha)(1-q/L)+(q/L)^2
\ge\frac{3(1-\alpha)}4>0.
\]
Thus coverage reaches $L$ within
$4\gamma L/[3(1-\alpha)]$ units of risk, less than the support width.
The first hitting type varies continuously with the provisional cutoff,
since $\dot q\ge1/\gamma$ at $q=L$.
It lies below $\overline\theta$ when the cutoff is
$\underline\theta$, and above it when the cutoff is
$\overline\theta$. An interior cutoff therefore gives
$q(\overline\theta)=L$.
Set $q=w=0$ below this cutoff.
The monopoly construction is identical, with $\eta$ replaced by
$\mu$ and the business-stealing terms omitted.

\medskip
\noindent\emph{Step 3: Verify all feasible deviations.}
The candidate from Step~2 satisfies the feasibility conditions of
Appendix~\ref{app:existence-verification}. By Step~1, $R_\theta$ is
strictly concave on $[0,L]\times[0,w_{\max}]$ in each regime.
Nonnegative premia put every feasible deviation in this rectangle.
The tangent plane therefore strictly supports profit throughout the
required domain. Applying \eqref{eq:verification-affine} as above
gives global optimality in both regimes and uniqueness of the
symmetric-tariff monopoly allocation.

\medskip
\noindent\emph{Step 4: Establish equilibrium uniqueness and regularity.}
At symmetry, the vector of unilateral marginal profits is
\[
M(w,w)
\begin{pmatrix}
\gamma(L-q)\\
\eta(w)\pi(q,w)-1
\end{pmatrix}.
\]
Its Jacobian with respect to $(q,w)$, divided by $M(w,w)$, is
\[
\begin{pmatrix}
-\gamma & \gamma(L-q)\mu\\
\gamma(L-q)\eta & \pi(\eta'+\mu\eta)-(\eta+\mu)
\end{pmatrix}.
\]
The estimates in Step 1 make its symmetric part negative definite
uniformly on the rectangle for all sufficiently large $\delta$.
Integration along a line segment therefore shows that the difference
of two marginal-profit vectors has a strictly negative inner product
with the difference in their arguments whenever those arguments differ.

The feasible set is convex. Convex combinations preserve monotonicity,
participation, and the envelope condition, and the premium constraint
$w\leq\theta q+\gamma(Lq-q^2/2)$ is a concave upper bound on utility.
If two symmetric equilibria existed, each allocation would be a feasible
direction of deviation from the other. Adding their directional
optimality inequalities and integrating with weight $f$ would give the
opposite weak inequality. Hence the allocations coincide almost
everywhere, and their absolutely continuous utilities coincide
everywhere. Choose $\overline\delta$ large enough for this argument
and Step 1 to apply.

The constructed coverage schedule is continuous, zero below its cutoff,
and continuously differentiable with bounded derivative above it.
It is therefore globally Lipschitz, hence absolutely continuous.
Uniqueness gives these properties to every equilibrium allocation,
using its continuous representative; regularity was not imposed on
competing allocations.
Finally, the candidate implements a continuous tariff $t^\star$ on $[0,L]$,
as shown in Appendix~\ref{app:existence-verification}.
Every coverage is assigned to some candidate type. A lower price at any
coverage would raise that type's indirect utility. Thus any symmetric
equilibrium tariff $t$ satisfies $t\geq t^\star$. It agrees with $t^\star$
on the coverages chosen by types for whom the allocations coincide. These
coverages are dense in $[0,L]$ by continuity and surjectivity of $q^\star$.
Lower semicontinuity of $t$ and continuity of $t^\star$ then give
$t\leq t^\star$ everywhere, including at $L$.
\end{proof}

\section{Appendix: cross-subsidization and regime comparison}

\label{app:coverage-comparisons}

\subsection{Cross-subsidization and the participation margin}

The common starting point is $g_k=q_k^2/2-w_k/\gamma$.
Bottom exclusion gives $g_k=0$ at inclusion; declining risk density and,
under oligopoly, business stealing make it nonpositive thereafter.
At full coverage, $\pi_k=\gamma g_k$, so the same argument identifies
exactly when the top contract makes a loss.

\begin{lemma}[Sign of the participation term]
\label{lem:g-nonpositive-mon}
\label{lem:g-nonpositive-oligopoly}
Posit Assumption~\ref{assmpt:1} and bottom exclusion.
In each regime $k\in\{M,O\}$, $g_k(\theta)\leq0$ on
$[\theta_k^\star,\overline\theta]$. For $\theta>\theta_k^\star$,
$g_M(\theta)=0$ exactly when $f'=0$ on $(\theta_M^\star,\theta)$;
$g_O(\theta)=0$ exactly when both $f'=0$ and $\kappa(w_O)=0$
on $(\theta_O^\star,\theta)$.
\end{lemma}

\begin{proof}
At inclusion, $q_k=w_k=0$, hence $g_k(\theta_k^\star)=0$.
Since $\dot w_k=q_k$, differentiation gives
$\dot g_k=q_k(\dot q_k-1/\gamma)$. Substitute the coverage equations
\eqref{eq:mono-reduced-q}--\eqref{eq:oli-reduced-q} and use
$\pi_k/\gamma=g_k+q_k(L-q_k)$:
\begin{align}
\dot g_M+\mu(w_M)q_Mg_M
&=q_M(L-q_M)\frac{f'}f,
\label{eq:mono-reduced-gdot}\\
\dot g_O+\eta(w_O)q_Og_O
&=q_O(L-q_O)\left[\frac{f'}f-\kappa(w_O)q_O\right].
\label{eq:oli-reduced-gdot}
\end{align}
Both equations have a nonnegative coefficient on $g_k$ and a
nonpositive right-hand side due to Assumption~\ref{assmpt:1}. The variation-of-constants formula therefore
gives $g_k\leq0$. It gives a strict inequality at $\theta$ exactly when
the right-hand side is negative somewhere between inclusion and $\theta$:
the integrating factor is positive, and the right-hand side is continuous
on the participation interval. As $0<q_k<L$ below the top, these are precisely
the stated conditions.
\end{proof}

\begin{proof}[Proof of Proposition~\ref{prop:negative-profit}]
The coverage characterization gives $q_k(\overline\theta)=L$ in
both regimes. Therefore
\[
\pi_k(\overline\theta)
=\frac{\gamma L^2}{2}-w_k(\overline\theta)
=\gamma g_k(\overline\theta)\leq0.
\]
The equality conditions follow from
Lemma~\ref{lem:g-nonpositive-oligopoly}, applied at $\overline\theta$.
\end{proof}

\begin{proof}[Proof of Corollary~\ref{cor:1}]
The pure-monopoly allocation is
\[
q_{PM}(\theta)
=\max\left\{0,L-\frac{1-F(\theta)}{\gamma f(\theta)}\right\}.
\]
Multiply~\eqref{eq:mono-reduced-q} by $f$ and rearrange:
\[
\frac{d}{d\theta}\{f(\theta)[L-q_M(\theta)]\}
=-\frac{f(\theta)}\gamma
 +f(\theta)\mu(w_M(\theta))g_M(\theta).
\]
Integrating from a participating type $\theta$ to $\overline\theta$, where
$q_M=L$, gives
\[
L-\frac{1-F(\theta)}{\gamma f(\theta)}-q_M(\theta)
=\frac1{f(\theta)}\int_\theta^{\overline\theta}
 f(t)\mu(w_M(t))[-g_M(t)]\,dt\geq0.
\]
The untruncated pure-monopoly expression is therefore nonnegative there,
and hence
\begin{equation}\label{eq:participation-coverage-gap}
q_{PM}(\theta)-q_M(\theta)
=\frac1{f(\theta)}\int_\theta^{\overline\theta}
 f(t)\mu(w_M(t))[-g_M(t)]\,dt\geq0.
\end{equation}
Below $\theta_M^\star$, $q_M=0\leq q_{PM}$; also $q_{PM}\leq L$.
This proves the coverage ordering on the whole support.

Equation~\eqref{eq:participation-coverage-gap} gives the exact equality
condition: at a participating type $\theta$, equality holds if and only if
$\mu(w_M(t))g_M(t)=0$ for all $t\in(\theta,\overline\theta)$.
In particular, if $f'=0$ on the monopoly participation interval, the sign lemma
gives $g_M\equiv0$, and the two schedules coincide. If $\mu(w_M)>0$
throughout that interval and $f$ is nonconstant there, then
$g_M(\overline\theta)<0$. Continuity makes the integral strictly
positive for every $\theta\in(\theta_M^\star,\overline\theta)$.
This proves the stated qualification on equality.
\end{proof}

\subsection{Competition and top coverage distortions}

The top comparison has two steps. First, the rent ordering and participation
elasticity restriction order the participation-weighted losses;
business stealing makes the oligopoly slope strictly greater.
Second, integrate backward from full coverage to obtain lower coverage,
and apply the envelope condition to obtain strictly higher utility from private coverage.

\begin{proof}[Proof of Theorem~\ref{thm:oli-distortion}]
\noindent\emph{Step 1: Oligopoly has the steeper coverage schedule at the top.}
Since $\kappa(w_O(\overline\theta))>0$, continuity makes business stealing
strictly positive on a left neighborhood of the top.
Proposition~\ref{prop:negative-profit} therefore gives
$\pi_O(\overline\theta)<0$.
At full coverage, $g_k=\pi_k/\gamma$, so the coverage equations yield
\[
\gamma\dot q_M(\overline\theta)
=1-\mu(w_M(\overline\theta))\pi_M(\overline\theta),
\qquad
\gamma\dot q_O(\overline\theta)
=1-\eta(w_O(\overline\theta))\pi_O(\overline\theta).
\]
Their difference is~\eqref{eq:top-distortion-identity}.
In the next display, all rents, profits and demand coefficients are
evaluated at the top. Using $\eta=\mu+\kappa$ and
$-\pi_k=w_k-\gamma L^2/2$, we obtain
\begin{align*}
\mu(w_M)\pi_M-\eta(w_O)\pi_O
={}&
\mu(w_O)\left(w_O-\frac{\gamma L^2}{2}\right)
-\mu(w_M)\left(w_M-\frac{\gamma L^2}{2}\right)\\
&-\kappa(w_O)\pi_O>0.
\end{align*}
The first difference is nonnegative by Assumption~\ref{assmpt:4}
and $w_O(\overline\theta)\ge w_M(\overline\theta)$.
The last term is strictly positive because
$\kappa(w_O)>0$ and $\pi_O<0$.
Hence $\dot q_O(\overline\theta)>\dot q_M(\overline\theta)$.

\begin{samepage}
\medskip
\noindent\emph{Step 2: Buyers just below the top receive less coverage
and strictly more utility from private coverage.}
Continuity of the coverage equations for participating types gives an $\varepsilon>0$
such that $\dot q_O>\dot q_M$ on
$[\overline\theta-\varepsilon,\overline\theta]$, inside both participation
intervals. The common endpoint $q_M(\overline\theta)=q_O(\overline\theta)=L$
then gives, for $\theta\in(\overline\theta-\varepsilon,\overline\theta)$,
\begin{equation}\label{eq:top-coverage-integral-comparison}
q_M(\theta)-q_O(\theta)
=\int_\theta^{\overline\theta}
 [\dot q_O(t)-\dot q_M(t)]\,dt>0.
\end{equation}
\end{samepage}
Finally, $\dot w_k=q_k$ gives
\begin{equation}\label{eq:top-rent-integral-comparison}
\begin{aligned}
w_O(\theta)-w_M(\theta)
={}&w_O(\overline\theta)-w_M(\overline\theta)\\
&+\int_\theta^{\overline\theta}[q_M(t)-q_O(t)]\,dt>0.
\end{aligned}
\end{equation}
The integral is strictly positive even when top rents are equal.
\end{proof}

\begin{proof}[Proof of Corollary~\ref{cor:oli-distortion-uniform}]
\noindent\emph{Step 1: Every positive-coverage contract is cheaper under oligopoly.}
Uniformity and Lemma~\ref{lem:g-nonpositive-mon} give $g_M\equiv0$.
Equation~\eqref{eq:mono-reduced-q} then gives $\dot q_M=1/\gamma$;
using bottom exclusion and $q_M(\overline\theta)=L$ yields
\[
\theta_M^\star=\overline\theta-\gamma L,
\qquad t_M(q)=\overline\theta q.
\]
Proposition~\ref{prop:negative-profit} gives $\pi_M(\overline\theta)=0$
and $\pi_O(\overline\theta)<0$, while
Lemma~\ref{lem:g-nonpositive-oligopoly} gives $g_O\leq0$.
Theorem~\ref{thm:random-utility-unified} provides a strictly increasing assignment
above exclusion. Specializing the shared tariff identity
\eqref{eq:ri-tariff-identity} to $r=0$ therefore gives
\[
\frac{t_M(q)-t_O(q)}q
\geq-\frac{\pi_O(\overline\theta)}L>0
\qquad(0<q\leq L).
\]
The tariff identity applies to the separating allocation here without a model-specific subsidy bound.

\medskip
\noindent\emph{Step 2: Inclusion and utility are greater under oligopoly.}
Let $\Theta_O(q)$ denote the inverse assignment. The envelope condition
and monotonicity give
\[
0\leq\frac{w_O(\Theta_O(q))}{q}
=\frac1q\int_{\theta_O^\star}^{\Theta_O(q)}q_O(t)\,dt
\leq\Theta_O(q)-\theta_O^\star\longrightarrow0
\quad\text{as }q\downarrow0.
\]
Hence the premium identity implies
$t_O(q)/q\to\theta_O^\star+\gamma L$.
Taking limits in Step~1 yields
\[
\theta_M^\star-\theta_O^\star
\geq-\frac{\pi_O(\overline\theta)}L>0.
\]
This argument requires no entry expansion of the demand coefficients.
If $\theta>\theta_M^\star$, the buyer can purchase its positive monopoly
coverage at a strictly lower oligopoly premium, so $w_O(\theta)>w_M(\theta)$.
For $\theta_O^\star<\theta\leq\theta_M^\star$,
$w_O(\theta)>0=w_M(\theta)$ by inclusion. Below $\theta_O^\star$ both
utilities are zero.

\medskip
\noindent\emph{Step 3: Coverage remains lower just below the highest risk.}
Monopoly's zero top margin and \eqref{eq:top-distortion-identity} give
\[
\gamma[\dot q_O(\overline\theta)-\dot q_M(\overline\theta)]
=-\eta(w_O(\overline\theta))\pi_O(\overline\theta)>0.
\]
Continuity and \eqref{eq:top-coverage-integral-comparison} imply
$q_O<q_M$ on an interval just below $\overline\theta$.
Step~2 already supplies the strict added-utility comparison there.
No participation-elasticity restriction is used.
\end{proof}

\paragraph{Participation under random utility.}
Write $a=\gamma L^2/2$. The existence proofs give
$w_k(\overline\theta)\in[a,2a]$. Under MNL,
$\mu'=-\mu(1/\delta-\mu)$, so for $w\in[a,2a]$
\[
\frac{d}{dw}\bigl[\mu(w)(w-a)\bigr]
=\mu(w)\Bigl[1-\Bigl(\frac1\delta-\mu(w)\Bigr)(w-a)\Bigr]>0,
\]
because $0\leq w-a\leq a\leq\delta$. For general random utility models,
$\mu\geq c/\delta$ and $|\mu'|\leq C/\delta^2$ on $[a,2a]$, so the
derivative is positive once $\delta>Ca/c$. Hence
Assumption~\ref{assmpt:4} holds under the sufficient conditions for
existence, after enlarging $\overline\delta$ if necessary.

\subsection{An MNL example with higher top rents under monopoly}
\label{app:top-rents-monopoly}

\begin{example}[High-risk buyers can prefer monopoly]
\label{ex:top-rents-monopoly}
Consider MNL demand with $N=5$, $\underline Q=0$, $\gamma=1/5$,
$\delta=1/10$, and $f(\theta)\propto e^{-4.9\theta}$ on $[0,1]$.
Here monopoly gives the highest-risk buyer $9.9\%$ more consumer rent and
incurs $27.0\%$ larger losses on that buyer's contract than oligopoly.
Nevertheless, the oligopoly coverage schedule is $43.2\%$ steeper at the
 top, as implied by~\eqref{eq:top-distortion-identity}. Thus near the top, monopoly provides both more rent and more coverage.
\end{example}

In each regime, integrate
$\dot w_k=q_k$ and its coverage equation from $q_k=w_k=0$ to the
first hit of $q_k=1$. The system is autonomous, so translate this hit to
$\theta=1$. Each inclusion cutoff is determined separately. This gives
\[
\begin{array}{lrr}
 & M & O\\ \hline
\theta_k^\star & 0.26581239 & 0.16464592\\
w_k(1)        & 0.17345740 & 0.15785404\\
\pi_k(1)      &-0.07345740 &-0.05785404\\
\dot q_k(1)   & 5.12521475 & 7.33708359
\end{array}
\]
Consequently, the monopoly rent advantage, monopoly loss difference and
oligopoly slope difference, respectively, are
\begin{gather*}
100\left[\frac{w_M(1)}{w_O(1)}-1\right]=9.8847\%,\qquad
100\left[\frac{|\pi_M(1)|}{|\pi_O(1)|}-1\right]=26.9702\%,\\
100\left[\frac{\dot q_O(1)}{\dot q_M(1)}-1\right]=43.1566\%.
\end{gather*}
The weighted losses at the top are
$-\mu(w_M(1))\pi_M(1)=0.025043$ and
$-\eta(w_O(1))\pi_O(1)=0.467417$.
Thus~\eqref{eq:top-distortion-identity} gives greater top distortions
under oligopoly despite lower top rent. The strict rent difference
persists just below the top by continuity, so monopoly gives these types
both more coverage and more utility from private coverage.

For verification, $f'/f=-4.9>-1/(\gamma L)=-5$, both computed cutoffs
lie inside the support, and $\delta=\gamma L^2/2$.
The excluded-bottom candidate bound $w_k\leq\gamma Lq_k$ gives
$\pi_k\geq-\gamma q_k^2/2\geq-\delta$.
The supporting plane \eqref{eq:mnl-global-plane} and the
verification along the candidate in Online Appendix~\ref{app:mnl-existence}
therefore apply in both regimes. Premia start at zero and satisfy
$\dot p_k=[\theta+\gamma(L-q_k)]\dot q_k\geq0$.
The example uses the exact top identity, not Assumption~\ref{assmpt:4}.

\section{Appendix: public coverage}

\begin{proof}[Proof of Proposition~\ref{prop:pc-mnl}]
\noindent\emph{Step 1: Units and notation.}
Use fixed coverage, type and utility units $L_0$, $\gamma L_0$ and
$\gamma L_0^2$ at the policy value $L_0$. The baseline is $\gamma=L=1$,
and \eqref{eq:MNL-eq-suff} gives $\delta>1/2$; these units remain fixed
as $L$ varies, and $\partial/\partial\baseQ=-\partial/\partial L$.
Suppress oligopoly subscripts on $q,w,\pi$, write $g=q^2/2-w$, and set
$y(\theta)=\partial_Lw(\theta;L)$, so $\dot y=\partial_Lq$. Primes on
semi-elasticities denote utility derivatives. MNL gives
$0<\kappa,\eta<2$, $0\leq\mu\leq\kappa$, $\kappa'=\mu\kappa$ and
$\eta'\leq0$. With uniform types, the equilibrium satisfies
\[
\dot q=1-\eta g-\kappa q(L-q),
\qquad \dot w=q,
\qquad \pi=g+q(L-q).
\]

\medskip
\noindent\emph{Step 2: The equilibrium is differentiable in $L$.}
This system is autonomous in $\theta$ and smooth in $(q,w,L)$. Let
$(q^\circ,w^\circ)(s;L)$ solve it from $q^\circ=w^\circ=0$ at $s=0$, and
let $\ell(L)$ be the first $s$ with $q^\circ(s;L)=L$. There
$g=\pi\leq0$ by Lemma~\ref{lem:g-nonpositive-oligopoly}, so
$\dot q=1-\eta g\geq1$, and the implicit function theorem makes $\ell$
continuously differentiable. The strict inequalities in
\eqref{eq:MNL-eq-suff} persist for nearby $L$, so by
Proposition~\ref{prop:MNL-wide-support-existence} the unique equilibrium
is $q(\theta;L)=q^\circ(\theta-\overline\theta+\ell(L);L)$, and likewise
for $w$, with cutoff $\theta_O^\star(L)=\overline\theta-\ell(L)$. Hence
$y$ and $\dot y$ exist. Since $q^\circ(0;L)=w^\circ(0;L)=0$ for all $L$,
the entrance slope is one, and $q(\overline\theta;L)=L$,
\begin{equation}\label{eq:pc-endpoints}
y(\theta_O^\star)=0,\qquad
\dot y(\theta_O^\star+)=\ell'(L),\qquad
\dot y(\overline\theta)=1.
\end{equation}

\medskip
\noindent\emph{Step 3: State and sensitivity equations.}
At $L=1$,
\begin{equation}\label{eq:uniform-pc-states}
\dot q=1-\kappa q(1-q)-\eta g,
\qquad
\dot g=-\kappa q^2(1-q)-\eta qg.
\end{equation}
Differentiating the coverage equation in $\theta$ and in $L$,
multiplying by $y$ and $q$ respectively, and subtracting gives
\begin{equation}\label{eq:uniform-pc-sensitivity}
\frac{d}{d\theta}(y\dot q-q\dot y)
=-[\mu q+\kappa(1-q)](y\dot q-q\dot y)+\kappa q^2,
\end{equation}
because the only direct effect of $L$ on the coverage equation is
$-\kappa q$. At the top, $q=\dot y=1$ and $\dot q=1-\eta g$, so
\[
y(\overline\theta)=\frac{1+(y\dot q-q\dot y)(\overline\theta)}
{1-\eta(w(\overline\theta))g(\overline\theta)}.
\]
The $g$-equation has forcing $-\kappa q^2(1-q)<0$, so $g<0$ above
inclusion; with $\kappa<2$ this gives $\dot q>1-2q(1-q)\geq1/2$.

\medskip
\noindent\emph{Step 4: Loss bound and loss response.}
We first establish
\begin{equation}\label{eq:uniform-pc-loss-bound}
0<-g<\frac{\kappa q^2}{6}
\qquad(\theta>\theta_O^\star).
\end{equation}
Since $g=O(q^3)$ at inclusion, the bound holds initially. At a putative
first contact with $g=-\kappa q^2/6$, differentiation gives
\[
\frac{1}{\kappa q}\frac{d}{d\theta}
\left(g+\frac{\kappa q^2}{6}\right)
=
\frac13-\left(1+\frac\kappa3\right)q
+\frac{(\kappa+6)(\kappa+\mu+3)}{18}q^2>0.
\]
Indeed, replacing $\mu$ by zero lowers the right-hand side to a
quadratic with positive leading coefficient and discriminant
$(\kappa^2-9)/27<0$. This contradicts first contact from above and
proves the bound. Combining~\eqref{eq:uniform-pc-states}
and~\eqref{eq:uniform-pc-sensitivity} gives the identity in the first
two lines below. For the third line, drop $-2\kappa q^2g\geq0$ and bound
$2g-2\eta g^2$ from below by~\eqref{eq:uniform-pc-loss-bound}; the
fourth uses $\eta\kappa<4$.
\begin{align*}
&\frac{d}{d\theta}(y\dot q-q\dot y+2qg)
+[\mu q+\kappa(1-q)](y\dot q-q\dot y+2qg)\\
&\quad=\kappa q^2[1-2q(1-q)]-2g[\kappa q^2-1+\eta g]\\
&\quad\geq\kappa q^2
\left[\frac23-2q+\left(2-\frac{\eta\kappa}{18}\right)q^2\right]\\
&\quad\geq\kappa q^2
\left[\frac{16}{9}\left(q-\frac9{16}\right)^2+\frac5{48}\right]>0.
\end{align*}
The expression starts at zero, so its positive integrating factor yields
\begin{equation}\label{eq:uniform-pc-loss-response}
y\dot q-q\dot y>-2qg>0
\qquad(\theta>\theta_O^\star).
\end{equation}
In particular, $y/q$ is strictly decreasing on the participation
interval.

\medskip
\noindent\emph{Step 5: Coverage.}
Since $Q_O=1-L+q$, we have $\partial Q_O/\partial\baseQ=1-\dot y$.
By~\eqref{eq:uniform-pc-loss-response} and $\eta<2$,
\[
y(\overline\theta)>\frac{1-2g(\overline\theta)}
{1-\eta(w(\overline\theta))g(\overline\theta)}>1.
\]
Because $y/q$ decreases and the entrance slope is one,
\eqref{eq:pc-endpoints} gives
$\dot y(\theta_O^\star+)=\lim_{\theta\downarrow\theta_O^\star}y/q
>y(\overline\theta)>1$, so total coverage falls just above inclusion.

At the top, differentiating the coverage equation in $L$ gives
$\ddot y(\overline\theta)=(\eta-\eta'g)y(\overline\theta)-\eta$, with
all coefficients evaluated at the top. Substituting $y(\overline\theta)$,
\begin{align*}
(1-\eta g)\,\ddot y(\overline\theta)
&=(\eta-\eta'g)(y\dot q-q\dot y)+g(\eta^2-\eta')\\
&>-g\,[2(\eta-\eta'g)-(\eta^2-\eta')]\geq0.
\end{align*}
The strict inequality uses~\eqref{eq:uniform-pc-loss-response}. The
last uses $1/\delta<2$ and the MNL identity
\[
\frac{\eta-\eta'g}{\delta}-(\eta^2-\eta')
=\frac{\kappa}{N-1}\left(\kappa+\frac{\mu g}{\delta}\right)\geq0,
\]
whose sign follows from $\mu\leq\kappa$ and $-g<1/3<\delta$; it also
gives $\eta-\eta'g>0$. Hence $\ddot y>0$ just below the top, and since
$\dot y(\overline\theta)=1$, we have $0<\dot y<1$ there.
This proves~\eqref{eq:two-margins-total-coverage}.

\medskip
\noindent\emph{Step 6: Tariffs.}
On the separating menu,
$t_O(q;\baseQ)=Lq-q^2/2+\max_\vartheta\{\vartheta q-w(\vartheta;L)\}$,
with a unique maximizing type $\Theta_O(q)$ for $0<q<L$. The envelope
theorem gives $\partial_qt_O=\Theta_O(q)+L-q$ and
\[
\frac{\partial t_O(q;\baseQ)}{\partial\baseQ}
=y(\Theta_O(q))-q
\geq q\,[y(\overline\theta)-1]>0,
\]
because $y/q$ decreases to $y(\overline\theta)$ at the top, where $q=1$.

\medskip
\noindent\emph{Step 7: Paid premia.}
Since $p_O(\theta)=t_O(q(\theta);\baseQ)$ and
$\partial_{\baseQ}q=-\dot y$,
\[
\frac{\partial p_O(\theta)}{\partial\baseQ}
=y-q-[\theta+1-q]\,\dot y.
\]
As $\theta\downarrow\theta_O^\star$, $y,q\to0$ and
$\dot y\to\ell'(L)>1$, so the right-hand side tends to
$-(\theta_O^\star+1)\ell'(L)<0$. At the top, $q=\dot y=1$, and it equals
$y(\overline\theta)-1-\overline\theta$. By~\eqref{eq:uniform-pc-sensitivity},
$y\dot q-q\dot y\geq0$, $\kappa<2$ and $\dot q>1-2q(1-q)$,
\[
(y\dot q-q\dot y)(\overline\theta)
\leq\int_{\theta_O^\star}^{\overline\theta}\kappa q^2\,d\theta
<\int_0^1\frac{2q^2}{1-2q(1-q)}\,dq=1,
\]
where the last equality follows by averaging the integrand with its
reflection under $q\mapsto1-q$. Thus $y(\overline\theta)<2$. Moreover,
$1=\dot q-\dot g/q$; integrating over the participation interval and
integrating $\dot g/q$ by parts gives
\[
\ell(1)=1-g(\overline\theta)
-\int_{\theta_O^\star}^{\overline\theta}\frac{g\dot q}{q^2}\,d\theta>1,
\]
where the entry term vanishes because $g=O(q^3)$. Nonnegative types give
$\overline\theta\geq\ell(1)>1$, so the premium derivative is negative at
the top. Continuity extends both signs to intervals, which proves
\eqref{eq:two-margins-prices}. Restoring the fixed units preserves all
comparisons.
\end{proof}

\section{Appendix: subsidies}\label{app:subsidies}

Risk types are uniform. A subsidy $r\geq0$ per unit of coverage gives
the insurer retained profit $\pi=\gamma(Aq-q^2/2)-w$, where
$A=L+r/\gamma$. The buyer's utility and premium continue to depend on $L$.

\paragraph{The monopoly benchmark.}
If $\overline\theta-\underline\theta>\gamma A$, a symmetric-tariff
monopoly optimum has
\begin{equation}\label{eq:ri-monopoly}
 t_M(q;r)=(\overline\theta-r)q,\qquad
 q_M(\theta;r)=\min\{L,[A-(\overline\theta-\theta)/\gamma]_+\},
 \qquad \Delta_M=r,
\end{equation}
where $\Delta_M$ is the length of the top pool. To verify optimality,
suppress the constant type density and put $m(w)=M(w,w)$. For $w>0$,
$\pi(q,w)/q$ is maximized over $0<q\leq L$ by
$q^\dagger(w)=\min\{L,\sqrt{2w/\gamma}\}$. Let $B(0)=0$ and
\[
 B'(w)=m(w)\left[\frac{\pi(q^\dagger(w),w)}{q^\dagger(w)}\right]_+.
\]
Define $B'(0)$ by the right limit. Then $m(w)\pi(q,w)\leq B'(w)q$ on
$[0,L]\times[0,\infty)$, including at $q=0$. Since $\dot w=q$ and
$B$ is constant above $\gamma(AL-L^2/2)$, every mechanism earns at
most $B(\gamma(AL-L^2/2))$. Under \eqref{eq:ri-monopoly}, the buyer
maximizes $(\theta-\overline\theta+\gamma A)q-\gamma q^2/2$.
Thus utility is zero below inclusion, equals $\gamma q^2/2$ on
separation and increases at rate $L$ on the top pool of length $r$.
It reaches $\gamma L^2/2+rL=\gamma(AL-L^2/2)$ at the top. This path
attains the pointwise bound and both endpoint bounds. The width condition
puts the cutoff $\theta_M^\star=\overline\theta-\gamma A$ in the interior
and gives $\overline\theta-r>0$.

\paragraph{An identity for tariffs.}
In either regime $k\in\{M,O\}$, consider an allocation that excludes
the bottom, strictly separates up to $L$, and may pool there. Let
$\Theta_k(q,r)$ denote the inverse separating assignment and
$W_k(q,r)=w_k(\Theta_k(q,r);r)$. Use the left limit at $L$, so
$W_k(L,r)$ is utility at the start of the top pool. At full coverage the premium paid by type $\overline\theta$ satisfies
$t_k(L;r)=(\overline\theta-r)L+\pi_k(\overline\theta;r)$, where
$\pi_k(\overline\theta;r)$ denotes retained profit on that type.
Incentive compatibility gives
$t_k'(q;r)=\Theta_k(q,r)+\gamma(L-q)$ on separation. Substituting
$t_k(q;r)=\Theta_k(q,r)q+\gamma(Lq-q^2/2)-W_k(q,r)$ gives
$\partial_q[t_k(q;r)/q]=(W_k(q,r)-\gamma q^2/2)/q^2$. Integrating,
\begin{equation}\label{eq:ri-tariff-identity}
 \frac{t_k(q;r)}q
 =\overline\theta-r+\frac{\pi_k(\overline\theta;r)}L-
 \int_q^L\frac{W_k(u,r)-\gamma u^2/2}{u^2}\,du,
 \qquad 0<q\leq L.
\end{equation}
In the monopoly benchmark, $\pi_M(\overline\theta;r)=0$ and $W_M(q,r)=\gamma q^2/2$.

At $r=0$, the top profit is strictly negative under oligopoly when
business stealing acts on the separating interval, and
$W_O(u,0)-\gamma u^2/2=-\gamma g_O(\Theta_O(u,0))\geq0$.
These are the two signs used in the proof of
Corollary~\ref{cor:oli-distortion-uniform} to order tariffs and
inclusion cutoffs.

\paragraph{Pass-through.}
Along a differentiable family of these allocations, differentiation of
\eqref{eq:ri-tariff-identity} at fixed coverage gives
\begin{equation}\label{eq:ri-pass-through}
 -\frac{\partial_r t_k(q;r)}q
 =1-\frac{\partial_r\pi_k(\overline\theta;r)}L+
 \int_q^L\frac{\partial_r W_k(u,r)}{u^2}\,du,
 \qquad 0<q\leq L.
\end{equation}
The derivative of $W_k$ holds coverage fixed, allowing the risk of its
buyer to change. The identity also holds for one-sided derivatives along
the family, including a right derivative at $r=0$ when the family extends
to positive subsidies. Monopoly pass-through equals one. At full coverage,
oligopoly pass-through exceeds one exactly when the highest-risk buyer's
retained loss deepens. For a partial contract there is a further price
reduction when $\partial_rW_O$ is nonnegative above that coverage and
strictly positive on a subinterval. Under these signs the full-coverage
response carries through even to contracts in a Hotelling local-monopoly
region, where $W_O(q,r)=\gamma q^2/2$.

\section{Appendix: Data and Measurement}
\label{app:california-data}

\paragraph{Setting and data sources.}
We study individual-market health insurance plans offered through Covered California, the largest state-based ACA marketplace. 
Within each coverage tier, Covered California prescribes deductibles, copayments, and other cost-sharing terms, making coverage more comparable across insurers. 
The financial data contain observations for all four tiers---Bronze, Silver, Gold, and Platinum---in every year of our sample. 
These features allow us to examine the profitability of the most comprehensive coverage over time and relative to lower coverage levels.

We obtain financial data on California's individual-market Bronze,
Silver, Gold, and Platinum plans from the public rate-review filings
released by the Centers for Medicare \& Medicaid Services (CMS).
Insurers submit these filings as part of the premium rate-review
process. The filings report plan-level earned premiums, incurred claims,
risk-adjustment transfers, and enrollment. Enrollment is measured in
member-months, with each month of coverage for one person counted as
one member-month.

Our sample covers financial outcomes for 2016--2024, reported in the
2018--2026 filings. We date each observation by the year in which
coverage was provided, which we call the experience year. For example,
the 2018 filings report historical outcomes for 2016. To identify plans
offered through the exchange in each experience year, we use Covered
California's annual rate workbooks, which list available plans and
their premiums by geographic rating area. We use CMS reporting
instructions and available insurer actuarial memoranda to interpret
the financial variables.

\paragraph{Sample construction.}
The unit of observation is a plan in a calendar year. We identify plans
using the 14-character identifier assigned through CMS's Health Insurance
Oversight System (HIOS). To identify plans offered through Covered
California, we match the financial records to the exchange's rate
workbook for the same year, using the plan identifier and metal tier.
The workbook may list the same plan in several geographic rating areas.
Each matched plan enters our sample only once per year, regardless of
the number of areas in which it is offered.

We exclude observations with non-positive enrollment or premium revenue,
missing financial fields, or no exact match to a plan identifier and
metal tier in the corresponding Covered California workbook.
High-deductible Bronze plans are included in Bronze; Silver variants
are grouped under Silver.

Before the accounting-quality exclusions described below, the matched
sample contains 1,456 plan-year observations. The final sample contains
1,398 observations, including 372 Platinum observations. 
The financial records may include enrollment and financial outcomes
from purchases made both through Covered California and outside the
exchange.

\paragraph{Accounting definitions and corrections.}
Premium revenue is the amount earned from coverage provided during the
year, before any rebates to policyholders. These rebates are required
when an insurer spends less than a prescribed share of premium revenue
on medical care and activities that improve care quality. Risk adjustment
redistributes funds across insurers according to the health risks of
their enrollees; we record payments received as positive and payments
made as negative. Claims measure the cost of medical care covered by
the insurer, after subtracting reimbursements from reinsurance and
other third parties. Reinsurance covers part of the insurer's claims
costs, so these reimbursements reduce the costs borne by the insurer.
To check the financial records, we compare the sum of the amounts
reported for individual plans in Worksheet~2 with the totals reported
for the insurer in Worksheet~1. When the two worksheets include
different revenue or cost components, we account for those differences
using amounts reported separately in the filing. 

Three adjustments are required. First, the separate risk-adjustment field
for 2016 and 2017 is defined net of the program's user fee. We add back
\$0.15 and \$0.13 per member-month, respectively, to measure transfers
before user fees consistently with later years. Second, Kaiser's reported
claims in those two years already incorporate an allocated risk-adjustment
charge. We remove that charge from claims before adding the separately
reported transfer, avoiding double counting. Third, Blue Shield and Sharp report 2016 claims before deducting
reinsurance reimbursements, which they list separately. We subtract
these reimbursements from claims. Because the reported reinsurance
amount is net of the program's contribution fee, we first add back
the fee of \$2.25 per member-month to recover the full reimbursement.

These corrections ensure that claims and transfers are measured
consistently across insurers and years. They affect the magnitudes
of the estimated margins but leave the main qualitative finding
unchanged: enrollment-weighted Platinum margins are negative in
every year, while those of Bronze, Silver, and Gold are positive.

\paragraph{Exclusions and their quantitative effects.}
For four insurer-year filings, we cannot reconcile the sum of plan-level
claims with the insurer-level total or reliably attribute the difference
to particular plans. We exclude the matched plans in these filings:
Anthem Blue Cross, Chinese Community Health Plan, and L.A. Care in 2016,
and Health Net of California in 2017.

These exclusions remove 36 plan-year observations in 2016 and 22 in 2017,
representing 3.73 and 10.43 percent of matched enrollment across all
tiers, respectively. Within Platinum, the corresponding shares are
2.09 and 5.79 percent. Together, the corrections and
exclusions change average Platinum profit per member-year from
$-\$751$ to $-\$255$ in 2016 and from $-\$1,107$ to $-\$1,144$ in 2017.
The adjustments reduce the estimated loss in 2016,
but average Platinum profit remains negative in both years.
No such accounting corrections or exclusions are needed in 2018--2024.

\paragraph{Aggregation.}
Let $E_{jt}=M_{jt}/12$ denote member-years and let $\mathcal J_{kt}$ be the
set of plans in tier $k$ and year $t$. We calculate
\begin{equation}
 \overline D_{kt}
 =\frac{\sum_{j\in\mathcal J_{kt}}D_{jt}}
        {\sum_{j\in\mathcal J_{kt}}E_{jt}},
 \qquad
 m_{kt}
 =\frac{\sum_{j\in\mathcal J_{kt}}D_{jt}}
        {\sum_{j\in\mathcal J_{kt}}P_{jt}}.
 \label{eq:california-aggregation}
\end{equation}
The first measure is the member-year-weighted average of plan profits per
member-year. The second is the premium-weighted average of plan margins. The premium,
transfer, and claims entries in Table~\ref{tab:california-platinum} use the
same member-year denominator. All dollar amounts are nominal.
The measure of profit in equation~\eqref{eq:california-profit} excludes
administrative expenses, taxes, regulatory fees,
transitional-reinsurance contributions, medical-loss-ratio rebate
adjustments, and risk-corridor settlements.

\newpage
\bibliographystyle{apalike}
\bibliography{a}

\newpage

\section{Online Appendix: Equilibrium existence and subsidies}
\label{app:online-existence}

\subsection{Equilibrium existence under MNL demand}
\label{app:mnl-existence}

\begin{proof}[Proof of Proposition~\ref{prop:MNL-wide-support-existence}]
\noindent\emph{Step 1: Construct the candidate.}
Write $\alpha=-\gamma L\min_{\theta\in\Theta}(f'/f)\in[0,1)$, so
\eqref{eq:wide-support} becomes
$\overline\theta-\underline\theta>2\gamma L/(1-\alpha)$.
An insurer's MNL share when its rivals offer common utility $v$ is
\[
 M(w,v)=\frac{e^{w/\delta}}
 {1+e^{w/\delta}+(N-1)e^{v/\delta}}.
\]
Writing $m(w)=M(w,w)$, the semi-elasticities on the diagonal are
\[
 \mu(w)=\frac{1-Nm(w)}{\delta},\qquad
 \eta(w)=\frac{1-m(w)}{\delta},\qquad
 \kappa(w)=\eta(w)-\mu(w)=\frac{(N-1)m(w)}{\delta}.
\]
Set $\kappa_M(w)=0$ and $\kappa_O(w)=\kappa(w)$. With
$g=q^2/2-w/\gamma$ we have $\pi/\gamma=g+q(L-q)$.
For $k\in\{M,O\}$ and a provisional inclusion cutoff
$s\in[\underline\theta,\overline\theta]$, solve the coverage and
utility equations
\begin{equation}\label{eq:app-mnl-candidate}
 \dot q=b_k(\theta,q,w)
 :=(L-q)\frac{f'}f+\frac1\gamma-\mu(w)g
        -\kappa_k(w)\frac{\pi(q,w)}\gamma,
 \qquad \dot w=q,\qquad q(s)=w(s)=0 .
\end{equation}
Extend $f'/f$ constantly beyond $\overline\theta$ for this construction.
The right-hand side is continuous in $\theta$ and locally Lipschitz in
$(q,w)$, so the initial value problem has a unique local solution.
Its initial coverage slope is at least $(1-\alpha)/\gamma>0$.

The integrating-factor and boundary arguments in Step~2 of the proof of
Theorem~\ref{thm:random-utility-unified} use only $f'\leq0$,
$f+\gamma Lf'>0$ and nonnegative demand semi-elasticities. Hence the
same invariant bounds \eqref{eq:ru-allocation-bounds} apply here in
both regimes. In particular, $\gamma q^2/2\leq w\leq\gamma Lq$ until
coverage first reaches $L$. The path can be continued up to that hit, and
along it per-type profit satisfies
\begin{equation}\label{eq:MNL-loss-bound-new}
 -\delta\leq-\frac{\gamma q^2}{2}
 \leq\pi(q,w)\leq\frac{\gamma L^2}{2}\leq\delta .
\end{equation}

\medskip
\noindent\emph{Increasing coverage.}
Under monopoly $g\leq0$ gives $\gamma b_M\geq1-\alpha>0$.
For oligopoly, first observe that
$\mu'=-\mu(1/\delta-\mu)$ and $\kappa'=\mu\kappa$.
Throughout the region just established,
$0\leq w-\gamma q^2/2\leq\gamma L^2/2\leq\delta$. Consequently,
\[
 \partial_w b_M
 =\frac{\mu}{\gamma}
 \left[1-(1/\delta-\mu)(w-\gamma q^2/2)\right]
 \geq\frac{\delta\mu^2}{\gamma}>0,\qquad
 \partial_w b_O=\partial_w b_M+\frac{\kappa}{\gamma}(1-\mu\pi)>0 ,
\]
where $\mu\pi\leq1/(N+1)$ follows from $w\geq0$ and
\eqref{eq:MNL-loss-bound-new}. Suppose $t>s$ were the first zero of
$\dot q$ before $q=L$. Then $q(t)>0$,
$q(t-h)=q(t)+o(h)$ and $w(t-h)=w(t)-hq(t)+o(h)$ as $h\downarrow0$.
Since $f'/f$ is nondecreasing and $q(t-h)<L$,
\[
 \dot q(t-h)\leq b_O(t,q(t-h),w(t-h))
 =-h q(t)\,\partial_w b_O(t,q(t),w(t))+o(h)<0
\]
for small $h>0$, contradicting the first zero.

For $N=2$, MNL gives $\kappa<1/(2\delta)\leq1/(\gamma L^2)$.
Writing $u=q/L$, equation~\eqref{eq:app-mnl-candidate} and $g\leq0$
give, on $0<u<1$,
\begin{equation}\label{eq:mnl-duopoly-slope}
 \gamma b_O>1-\alpha(1-u)-u(1-u)
 =(1-\alpha)(1-u)+u^2\geq 3(1-\alpha)/4 .
\end{equation}
The first inequality is strict since $u(1-u)>0$ and
$\gamma L^2\kappa<1$. The last follows from $1-u+u^2\geq3/4$.
At $u=0$ the entrance slope satisfies $\gamma b_O\geq1-\alpha$,
and at $u=1$ it satisfies $\gamma b_O\geq1$. This proves strict
increase for two firms without monotonicity of $f'/f$.

\medskip
\noindent\emph{An interior inclusion cutoff.}
In either regime, $g\leq0$ and $\kappa_k\leq1/\delta\leq2/(\gamma L^2)$
give
\[
 \dot q\geq\frac{1-\alpha}{\gamma}
 -\frac{2-\alpha}{\gamma L}q+\frac{2}{\gamma L^2}q^2.
\]
If $q$ had not reached $L$ before $t=s+2\gamma L/(1-\alpha)$, the bounds
above would hold through $t$. Strict Cauchy--Schwarz gives
$\int_s^t q^2\,d\theta>w(t)^2/(t-s)$ because $q$ is nonconstant and
$\int_s^t q\,d\theta=w(t)$. Integrating the slope inequality and
putting $x=w(t)/(\gamma L^2)\in[0,1]$ yields
\[
 \frac{q(t)}{L}
 >2-(2-\alpha)x+(1-\alpha)x^2
 =1+(1-x)\bigl[1-(1-\alpha)x\bigr]\geq1 ,
\]
a contradiction. Thus the first hitting type $T_k(s)$ is strictly less
than $s+2\gamma L/(1-\alpha)$. At $q=L$, $\pi/\gamma=g\leq0$, so
$\dot q\geq1/\gamma$. The crossing is transverse, and continuous
dependence on the initial type implies continuity of $T_k$. Since
$T_k(\underline\theta)<\overline\theta<T_k(\overline\theta)$, there
exists $\theta_k^*\in(\underline\theta,\overline\theta)$ such that
$T_k(\theta_k^*)=\overline\theta$.

Take this path for $(q^\star,w^\star)$ above $\theta_k^*$ and set
$q^\star=w^\star=0$ below it. This continuous, piecewise continuously differentiable coverage
schedule meets the feasibility conditions in
Section~\ref{app:existence-verification}. It excludes types through
$\theta_k^*$, strictly separates above that cutoff, and gives full
coverage at the top.

\medskip
\noindent\emph{Step 2: Verify all tariff deviations.}
Fix a type and suppress its index. Write $D(w)=c\,d(w)$, where
$d'=d(1-d)/\delta$ and $0<d<1$. Under oligopoly, fix rivals at the
candidate and take $c=1$, $d(w)=M(w,w^\star)$. Under symmetric-tariff
monopoly, take $c=1/N$, $d(w)=NM(w,w)$.
Set $S_A(q)=\gamma(Aq-q^2/2)$ and $R(q,w)=D(w)[S_A(q)-w]$.
Taking $A=L$ gives the baseline model and $A=L+r/\gamma$ gives retained profit under the subsidy.
Suppose $0\leq q\leq L\leq A$ and $\gamma A^2/2\leq\delta$, so
$0\leq S_A(q)\leq\delta$. We show that the tangent plane at any
$x^\star=(q^\star,w^\star)$ with $S_A(q^\star)-w^\star\geq-\delta$
supports $R$ globally, with equality only at $x^\star$.

On $0\leq w\leq2\delta$, $R$ is strictly concave in $(q,w)$.
Indeed, $R_{qq}=-\gamma D<0$, and the other condition for a negative
definite Hessian follows from
\begin{align*}
\frac{\delta^2}{D(1-d)}
\left(R_{ww}-\frac{R_{qw}^2}{R_{qq}}\right)
&=(1-2d)[S_A(q)-w]-2\delta+\gamma(A-q)^2(1-d)\\
&=\gamma A^2(1-d)-2\delta-S_A(q)+(2d-1)w\\
&\leq -d(2\delta-w)-(1-d)w<0.
\end{align*}
The second line uses $\gamma(A-q)^2=\gamma A^2-2S_A(q)$, and
the inequality uses $\gamma A^2\leq2\delta$ and $S_A(q)\geq0$.
The candidate lies in this strip since $w^\star\leq S_A(q^\star)+\delta\leq2\delta$.
For $y\geq2\delta$, $S_A(q)-y\leq-\delta$. Hence, writing $d^\star=d(w^\star)$,
\[
R_w(q,y)=c\,d(y)\left[\frac{1-d(y)}{\delta}(S_A(q)-y)-1\right]
\leq -c\,d(y)(2-d(y))
\leq -c\,d^\star(2-d^\star)\leq R_w(x^\star).
\]
The middle inequality uses $y\geq w^\star$ and the fact that $d(2-d)$
increases with $d$. The last uses $S_A(q^\star)-w^\star\geq-\delta$.
The first inequality is strict for $y>2\delta$. Apply the tangent bound at $(q,2\delta)$
and integrate this derivative bound from $2\delta$ to $w>2\delta$.
Together with strict concavity on the strip, this proves, for every
$x=(q,w)\in[0,L]\times[0,\infty)$,
\begin{equation}\label{eq:mnl-global-plane}
 R(x)\leq R(x^\star)+\nabla R(x^\star)\cdot(x-x^\star),
 \qquad\text{with equality exactly when }x=x^\star.
\end{equation}

\medskip
Return to $A=L$. By \eqref{eq:MNL-loss-bound-new}, the candidate in
each regime satisfies $\pi^\star\geq-\delta$. Hence
\eqref{eq:mnl-global-plane} supplies the strict tangent support required
in Appendix~\ref{app:existence-verification}, here for every $w\geq0$.
The affine bound \eqref{eq:verification-affine} therefore verifies every
feasible deviation, including those with pooling and jumps. The monopoly
allocation is unique up to equality almost everywhere. Under oligopoly
the verified candidate is a best response to the identical rival tariffs,
so it is a symmetric pure-strategy equilibrium.

\medskip
\noindent\emph{Step 3: Show that the symmetric oligopoly equilibrium is unique.}
At a symmetric profile, the marginal profits from a unilateral change
of $(q,w)$, before multiplication by $f$, are
\[
\mathcal A(q,w)=m(w)\begin{pmatrix}\gamma(A-q)\\ \eta(w)\pi-1\end{pmatrix},
\qquad \pi=S_A(q)-w.
\]
Again the calculation allows $A\geq L$ with $\gamma A^2/2\leq\delta$.
Since $1/(N+1)\leq m<1/N$, $m'=m\mu$, $\delta\mu=1-Nm$, and
$\delta\eta=1-m$, we have $\mu+\eta\leq1/\delta$ and $\eta>\mu$.
Differentiating across symmetric profiles gives
\[
D\mathcal A=m\begin{pmatrix}
-\gamma&\gamma(A-q)\mu\\
\gamma(A-q)\eta&\mu(1-2m)\pi/\delta-\mu-\eta
\end{pmatrix}.
\]
Here $\eta'=-m\mu/\delta$. The last entry inside the matrix is at
most $-\eta$ since
$0\leq1-2m\leq1$ and $\pi\leq\delta$. As a quadratic form the symmetric part of $D\mathcal A$ is
therefore bounded above by
\[
 m\begin{pmatrix}
 -\gamma & \gamma(A-q)(\mu+\eta)/2\\
 \gamma(A-q)(\mu+\eta)/2 & -\eta
 \end{pmatrix}.
\]
This bounding matrix has negative diagonal entries and a positive
determinant, since
\[
 \frac{\gamma(A-q)^2(\mu+\eta)^2}{4}
 \leq\frac{\delta(\mu+\eta)^2}{2}\leq\frac{\mu+\eta}{2}<\eta.
\]
The symmetric part of $D\mathcal A$ is thus negative definite.
Integrating along the segment between any two distinct states gives
\begin{equation}\label{eq:MNL-strict-marginal-comparison}
 (x_1-x_2)\cdot[\mathcal A(x_1)-\mathcal A(x_2)]<0.
\end{equation}
Take $A=L$. By the convexity and directional-derivative argument in
Step~4 of the proof of Theorem~\ref{thm:random-utility-unified}, two
symmetric equilibria would require the integral of the left side of
\eqref{eq:MNL-strict-marginal-comparison} against $f$ to be nonnegative.
Thus the allocations coincide almost everywhere. Utility then coincides everywhere
by continuity. Monotonicity identifies coverage at every interior type
with the continuous candidate and determines the one-sided endpoint traces.

Since $q^\star$ is continuous and ranges from $0$ to $L$, the tariff
identification argument in Step~4 of the proof of
Theorem~\ref{thm:random-utility-unified} gives a unique symmetric tariff.
\end{proof}

\subsection{Hotelling demand}\label{app:hotelling-existence}

\begin{proof}[Proof of Proposition~\ref{prop:hotelling-competitive-existence}]
Measure coverage in units of $L$, risk in units of $\gamma L$,
and utility, premia, profit and transport costs in units of $\gamma L^2$.
Indeed, differentiating $w/(\gamma L^2)$ with respect to
$\theta/(\gamma L)$ gives $q/L$. Dividing each horizontal payoff
$w-\tau|x-k|$ by $\gamma L^2$ also preserves every buyer's choice.
The original premium and per-type profit are $\gamma L^2$ times
their rescaled values because $p=\theta q+\pi$. Changing variables in
the risk integral gives the rescaled risk density, which is again
constant. We divide the objective and $C$ by that constant below.
In these units $q\in[0,1]$, $\pi(q,w)=q-q^2/2-w$, $\tau\geq3/8$,
and the type interval has length at least $6/5$.

Fix the rival's utility $w^\star(\theta)$. A buyer at $x$ chooses the
insurer at $1$ if $x\geq 1-w/\tau$ and
$x\geq(w^\star(\theta)-w)/(2\tau)$. Its demand is therefore
\begin{equation}\label{eq:hotelling-exact-clipped-demand}
 D_\theta(w)=\max\!\left\{0,\min\!\left\{
 \frac{w}{2\tau},\frac12+\frac{w-w^\star(\theta)}{4\tau},1
 \right\}\right\}.
\end{equation}
At symmetric utilities, demand equals $w^\star/(2\tau)$ until
$w^\star=\tau$ and $1/2$ thereafter. Against the fixed rival, the
deviator's objective is $\int D_\theta(w)\pi(q,w)\,d\theta$.

\medskip
\noindent\emph{Step 1: Construct the candidate.}
Starting from $q^\star=w^\star=0$ at an inclusion cutoff $s$, take
$q^\star(\theta)=\theta-s$ and $w^\star=(q^\star)^2/2$ until either
$q^\star=1$ or $w^\star=\tau$. If $\tau\geq1/2$, set
$s=\overline\theta-1$. The path reaches full coverage at the highest
type, and demand follows the local-monopoly branch throughout, up to a
possible tie at that endpoint.

Suppose $3/8\leq\tau<1/2$. At the transition from local monopoly,
coverage reaches $h=\sqrt{2\tau}$ and utility reaches $\tau$. With
symmetric demand now equal to $1/2$, the competitive coverage equation gives
\begin{equation}\label{eq:hotelling-competitive-candidate}
 \dot w^\star=q^\star,\qquad
 \dot q^\star=1-\frac{\pi^\star}{2\tau},\qquad
 \pi^\star=q^\star-\frac{(q^\star)^2}{2}-w^\star.
\end{equation}
Initially $\pi^\star=h(1-h)$ and $\dot q^\star=2-1/h\in(0,1)$.
Whenever $h\leq q^\star\leq1$ and $\pi^\star=h(1-h)$,
\[
 \dot\pi^\star=(1-q^\star)(2-1/h)-q^\star
 \leq 1-2h<0 .
\]
Thus profit first falls and cannot return to its initial level before
full coverage. Indeed, up to any proposed first return,
$\dot q^\star\geq2-1/h>0$, so $q^\star\geq h$ at the return.
It follows that
\begin{equation}\label{eq:hotelling-slope-lower-bound}
 \pi^\star\leq h(1-h),\qquad
 \dot q^\star\geq2-1/h\geq2-2/\sqrt3>5/6 .
\end{equation}
The smooth ODE extends until the first hit of $q^\star=1$ since before
that hit $q^\star\leq1$ and $0<\dot w^\star\leq1$. By the lower slope
bound this takes at most $6(1-h)/5$ units of type. Translate the
autonomous path so its first hit is at $\overline\theta$, and denote
the transition type by $\widehat\theta$. The total participating
length is at most $h+6(1-h)/5<6/5$.

In both cases $s>\underline\theta$. Set $w^\star=q^\star=0$ below
$s$. The path has nondecreasing coverage and satisfies
$\dot w^\star=q^\star$. This gives a feasible tariff by
Section~\ref{app:existence-verification}.

We record two bounds for the competitive case. Since $dw^\star/dq^\star=q^\star/\dot q^\star\leq6q^\star/5$,
integration from the transition gives
\begin{equation}\label{eq:hotelling-top-rent-upper}
 w^\star(\overline\theta)
 \leq\tau+\frac65\int_h^1 q\,dq=\frac{3-\tau}{5}\leq\frac{21}{40}.
\end{equation}
Since $q^\star\geq h>1/2$ on this segment,
$q^\star-(q^\star)^2/2\geq3/8$ and $\pi^\star\geq-3/20>-1/2$. Hence
\begin{equation}\label{eq:hotelling-loss-slope-bounds}
 \dot q^\star\leq1+\frac{1}{4\tau}\leq\frac53 .
\end{equation}
A deviator first competes for the rival's buyers when its utility equals
$w_{\mathrm c}(\theta):=2\tau-w^\star(\theta)$. For
$\widehat\theta\leq\theta\leq\overline\theta$,
\begin{equation}\label{eq:hotelling-boundary-bounds}
 \frac9{40}\leq\frac{11\tau-3}{5}\leq w_{\mathrm c}(\theta)\leq\tau<\frac12 .
\end{equation}

\medskip
\noindent\emph{Step 2: Verify all tariff deviations.}
We first construct a bound that is exact in local monopoly. When
$q>0$, utility increases by $dw=q\,d\theta$. Thus profit per unit of
utility on the local-monopoly branch is
\[
 \frac{w}{2\tau q}(q-q^2/2-w)
 =\frac{w}{2\tau}(1-q/2-w/q).
\]
Maximize this expression over $0<q\leq1$. For $0<w\leq1/2$ the
maximum occurs at $q=\sqrt{2w}$. Integrating this bound gives
\begin{equation}\label{eq:hotelling-BI}
 B_I(w)=\frac1{2\tau}\int_0^{\min\{w,1/2\}}
 t(1-\sqrt{2t})\,dt .
\end{equation}
This function is continuously differentiable, nondecreasing, and
constant above $1/2$. When $0\leq w\leq1/2$ and $\pi(q,w)\geq0$,
the demand bound $D_\theta(w)\leq w/(2\tau)$ gives
\[
 D_\theta(w)\pi(q,w)-B_I'(w)q
 \leq -\frac{w}{4\tau}(q-\sqrt{2w})^2\leq0 .
\]
For $\pi(q,w)<0$ the same inequality with right side zero follows from
$D_\theta\geq0$ and $B_I'q\geq0$. For $w\geq1/2$, $\pi(q,w)\leq
1/2-w\leq0$. We have proved, against every rival and at every state,
\begin{equation}\label{eq:hotelling-BI-global}
 D_\theta(w)\pi(q,w)\leq B_I'(w)q .
\end{equation}
There is equality on the excluded interval and along the candidate's
local-monopoly segment, where $D_\theta=w^\star/(2\tau)$,
$q^\star=\sqrt{2w^\star}$, and $\pi^\star=q^\star(1-q^\star)\geq0$.
If $\tau\geq1/2$, the initial and terminal values of $B_I$ along any
deviation are respectively at least zero and at most $B_I(1/2)$.
The candidate attains both bounds. Integration proves the claim in
this case.

\medskip
\noindent\emph{A bound for the competitive region.}
Now let $3/8\leq\tau<1/2$. At the competitive candidate, marginal
profit from raising coverage at fixed utility is $(1-q^\star)/2$.
Thus the affine bound \eqref{eq:verification-affine} uses
$\lambda_w=-(1-q^\star)/2$ on this interval.
For $\theta\geq\widehat\theta$ this gives
\begin{align}
 C(\theta)&=B_I(\tau)+\frac12\int_{\widehat\theta}^\theta
             \pi^\star(t)\,dt ,
 \label{eq:hotelling-candidate-accumulated-profit}\\
 B_{II}(\theta,w)&=C(\theta)
       +\frac{1-q^\star(\theta)}2[w-w^\star(\theta)] .
 \label{eq:hotelling-BII}
\end{align}
Fix $\theta$ in this interval and write $\Delta w=w-w^\star$ and
$\Delta q=q-q^\star$. The affine identity~\eqref{eq:verification-affine} and
\eqref{eq:hotelling-competitive-candidate} give
\[
 \partial_\theta B_{II}+q\partial_w B_{II}
 =\frac{\pi^\star}{2}
   +\left(-\frac12+\frac{\pi^\star}{4\tau}\right)\Delta w
   +\frac{1-q^\star}{2}\Delta q .
\]
For $w_{\mathrm c}(\theta)\leq w\leq 2\tau+w^\star(\theta)$,
$D_\theta(w)=1/2+\Delta w/(4\tau)$ and
$\pi(q,w)=\pi^\star+(1-q^\star)\Delta q-(\Delta q)^2/2-\Delta w$. Multiplying and
completing the square yields
\begin{align}
 &D_\theta(w)\pi(q,w)-\partial_\theta B_{II}-q\partial_w B_{II}
 \nonumber\\
 &\quad=-\frac1{4\tau}\left\{
 \left(\Delta w-\frac{1-q^\star}{2}\Delta q\right)^2
 +\left[\frac{w+w_{\mathrm c}(\theta)}2-\frac{(1-q^\star)^2}4\right](\Delta q)^2
 \right\}\leq0 .
 \label{eq:hotelling-BII-square}
\end{align}
Indeed, the coefficient of $(\Delta q)^2$ is at least
$9/40-1/16>0$ by \eqref{eq:hotelling-boundary-bounds} and $q^\star>1/2$.
For $w\geq 2\tau+w^\star(\theta)$ demand is one. At the boundary the
residual in \eqref{eq:hotelling-BII-square} is nonpositive by
continuity. Beyond it the residual has $w$-derivative
$-1+\dot q^\star/2\leq-1/6$ by \eqref{eq:hotelling-loss-slope-bounds}.
Consequently
\begin{equation}\label{eq:hotelling-BII-support}
 D_\theta(w)\pi(q,w)
 \leq\partial_\theta B_{II}(\theta,w)+q\partial_wB_{II}(\theta,w)
 \qquad (w\geq w_{\mathrm c}(\theta),\ 0\leq q\leq1).
\end{equation}
This bound is exact along the competitive candidate.

\medskip
\noindent\emph{Join the two bounds at the deviator's entry into competition.}
Use $B_I$ until $\widehat\theta$. Thereafter use $B_I$ while
$w<w_{\mathrm c}(\theta)$, and $B_{II}$ once $w\geq w_{\mathrm c}(\theta)$. Every relaxed
deviation has nondecreasing utility, whereas $w_{\mathrm c}'=-q^\star<0$. Hence
there is at most one switch. We show that the value of the bound can
only jump upward at that switch.

First, an immediate switch at $\widehat\theta$ requires $w\geq\tau$.
There $B_{II}(\widehat\theta,w)=B_I(\tau)+B_I'(\tau)(w-\tau)$.
For $0<w<1/2$,
$B_I''(w)=(1-3\sqrt{2w}/2)/(2\tau)$, and $B_I$ is constant above
$1/2$. Thus $B_I'$ is nonincreasing on $[2/9,\infty)$, and since
$\tau\geq3/8$, the displayed tangent dominates $B_I(w)$ for $w\geq\tau$.

At a later switch $w=w_{\mathrm c}(\theta)$. By \eqref{eq:hotelling-boundary-bounds},
$2/9<9/40\leq w_{\mathrm c}(\theta)\leq\tau$. It follows that
\begin{equation}\label{eq:hotelling-interface-slope-order}
 B_I'(w_{\mathrm c}(\theta))\geq B_I'(\tau)=\frac{1-h}{2}
 \geq\frac{1-q^\star(\theta)}2=\partial_wB_{II}.
\end{equation}
At this boundary the two demand formulas agree. The test coverage
$q_{\mathrm c}=\sqrt{2w_{\mathrm c}(\theta)}\leq1$ earns exactly $q_{\mathrm c}B_I'(w_{\mathrm c}(\theta))$
by the local-monopoly square bound. Applying \eqref{eq:hotelling-BII-support}
at utility $w_{\mathrm c}(\theta)$ and coverage $q_{\mathrm c}$ gives
$\partial_\theta B_{II}\geq
q_{\mathrm c}[B_I'(w_{\mathrm c})-\partial_w B_{II}]$. Using $w_{\mathrm c}'=-q^\star$, we obtain
\[
\begin{aligned}
 \frac{d}{d\theta}\bigl[B_{II}(\theta,w_{\mathrm c}(\theta))-B_I(w_{\mathrm c}(\theta))\bigr]
 &=\partial_\theta B_{II}+q^\star[B_I'(w_{\mathrm c})-\partial_wB_{II}]\\
 &\geq(q_{\mathrm c}+q^\star)\,[B_I'(w_{\mathrm c})-\partial_w B_{II}]\geq0 .
\end{aligned}
\]
The difference is zero at $\widehat\theta$, proving
\begin{equation}\label{eq:hotelling-boundary-comparison}
 B_{II}(\theta,w_{\mathrm c}(\theta))\geq B_I(w_{\mathrm c}(\theta))
 \qquad (\widehat\theta\leq\theta\leq\overline\theta).
\end{equation}

Every deviation starts with $B_I(w(\underline\theta))\geq0$. If it
switches, it ends with $B_{II}(\overline\theta,w)=C(\overline\theta)$
because $q^\star(\overline\theta)=1$. If it never switches, its
terminal value is at most
\[
 B_I(w_{\mathrm c}(\overline\theta))
 \leq B_{II}(\overline\theta,w_{\mathrm c}(\overline\theta))=C(\overline\theta)
\]
by monotonicity of $B_I$ and the boundary ordering. Integrating
\eqref{eq:hotelling-BI-global} and \eqref{eq:hotelling-BII-support}
on the respective intervals bounds profit by $C(\overline\theta)$.
The candidate starts at zero, joins the bounds with equality at
$(\widehat\theta,\tau)$, and attains equality along each segment.
It is thus a best response to the candidate rival tariff. By symmetry
the two tariffs are an equilibrium. In original units its competitive
interval has positive length precisely when $\tau<\gamma L^2/2$.
\end{proof}

\subsection{Subsidies}
\label{app:online-subsidies}

Throughout, risk types are uniform. As in Appendix~\ref{app:subsidies},
put $A=L+r/\gamma$, write $m(w)=M(w,w)$ and use
$\pi=\gamma(Aq-q^2/2)-w$ for retained profit. The buyer's surplus
from coverage is still $\gamma(Lq-q^2/2)$. The monopoly allocation
and tariff are given by \eqref{eq:ri-monopoly}.

\subsubsection{Top pooling and comparative statics}
\label{app:ri-identities}

\paragraph{Pool identities.}
The candidates constructed below exclude a bottom interval and separate
up to $L$. The top pool may have length zero. Write $\Delta_O$ for its
length under oligopoly. In both oligopoly constructions, business
stealing is strictly positive on a subinterval of separation.
On the separating interval in either regime, the Euler equation and
the envelope condition give
\begin{equation}\label{eq:ri-ode}
 \dot w=q,\qquad
 \dot q=\frac1\gamma-\eta g-\kappa q(A-q),\qquad
 g=\frac{q^2}{2}-\frac w\gamma,
\end{equation}
where under monopoly one uses $\kappa=0$ and $\eta=\mu$.
The identities on separation apply piecewise across the Hotelling switch.
In oligopoly,
\begin{equation}\label{eq:ri-g}
 \dot g+\eta qg=-\kappa q^2(A-q).
\end{equation}
Starting from $g=0$, an integrating factor gives $g\leq0$, strictly
negative after business stealing acts. Let $s=\overline\theta-\Delta_O$,
$z=w(s)$ and $u_T=w(\overline\theta)$. Dividing out the constant density,
the utility costate $\lambda_w$ on separation is $-\gamma(A-q)m(w)$. At $s$ it equals
$-rm(z)$, and on the pool its derivative is $m(1-\eta\pi)$, with terminal
value zero. Hence
\begin{equation}\label{eq:ri-pool}
 r m(z)=\int_s^{\overline\theta}m(w)(1-\eta(w)\pi)\,d\theta.
\end{equation}
Set $h=-\pi(\overline\theta)$ temporarily. On the pool,
$\dot\pi=-L$ and $\dot{(m\pi)}=-Lm(1-\mu\pi)$. Integrating gives
\begin{equation}\label{eq:ri-top-loss}
 m(u_T)h=-\gamma m(z)g(s)
 +\int_z^{u_T}m(u)\kappa(u)[\gamma(AL-L^2/2)-u]\,du.
\end{equation}
If $h\leq0$, every profit in the integral is nonnegative, while its first
term is strictly positive. This contradiction proves $h>0$. At $r=0$, the pool has length zero and $h=-\gamma g(\overline\theta)>0$.

The next lemma concerns a differentiable family of the excluded-bottom
allocations satisfying \eqref{eq:ri-ode}--\eqref{eq:ri-pool}. The
constructions below supply these families for Hotelling and MNL.
An initial local-monopoly interval is allowed. There $w=\gamma q^2/2$,
and its terminal coverage is independent of $r$. The demand restrictions
apply on the competitive separating interval and the top pool.

\begin{lemma}\label{lem:ri-policy}
Suppose that, on an interval of subsidy rates, $\kappa>0$, $\mu\geq0$, and
\begin{equation}\label{eq:ri-policy-conditions}
 \eta'\leq0,\quad\kappa'\geq0,\quad\gamma A^2\eta\leq2,
 \qquad
 \gamma A^2\left(-\frac{\eta'}2+\frac{\kappa'}4\right)\leq\mu.
\end{equation}
Then $-\partial_rt_O/q>1$ at every positive contract, coverage increases
at every separating type, and utility from private coverage increases at every participating type.
\end{lemma}

\begin{proof}
\noindent\emph{Step 1: Differentiate utility at fixed coverage.}
At the parameter value being differentiated, use fixed units making
$\gamma=A=1$, and write $c\leq1$ for the physical cap. Specifically,
coverage, types and utility are measured in units $A_0$, $\gamma A_0$ and
$\gamma A_0^2$, with $A_0$ fixed. The effective coefficient varies during
differentiation; the cap and demand parameters do not.
Write $W(q,A)=w_O(\Theta_O(q,A),A)$,
$g=q^2/2-W$, $b=1-\eta g-\kappa q(A-q)$ and $v=\partial_AW$.
At $A=1$,
\begin{equation}\label{eq:ri-inverse-sensitivity}
 W_q=\frac qb,\qquad
 v_q+\frac{q b_w}{b^2}v=\frac{\kappa q^2}{b^2}.
\end{equation}
The initial value of $v$ is zero, including at a local-monopoly switch.
Thus $v>0$ thereafter. Since $g\leq0$ and $\kappa\leq\eta\leq2$,
$b\geq1-\kappa q(1-q)\geq1/2$, and $0\leq-g\leq q^2/2$.
Moreover,
\[
 b_w-\kappa=\mu-\eta'g-\kappa'q(1-q)
 \geq\mu+\eta'/2-\kappa'/4\geq0.
\]
At a first contact $v=q$, \eqref{eq:ri-inverse-sensitivity} would give
$v_q\leq0<1$. Hence $0<v<q$ on competitive separation; $v=0$ before it.

\medskip
\noindent\emph{Step 2: Two bounds sign the terminal response.}
Set $Z=bv$. Along the type-indexed path,
\[
 \dot g+\eta qg=-\kappa q^2(1-q),\qquad
 \dot Z+[\mu q+\kappa(1-q)]Z=\kappa q^2.
\]
First, $-g<\kappa q^2/6$. At a first contact, the derivative of
$\kappa q^2/6+g$, divided by $\kappa q$, is bounded below by
\[
 \frac13-\left(1+\frac\kappa3\right)q
 +\left(1+\frac\kappa2+\frac{\kappa^2}{18}\right)q^2>0.
\]
The omitted terms are nonnegative; the quadratic's discriminant is
$(\kappa^2-9)/27<0$. Near smooth entry, integrating \eqref{eq:ri-g}
using $b\geq1/2$ and $\kappa'\geq0$ gives $-g\leq2\kappa q^3/3$,
so the inequality starts strictly; at a local-monopoly switch, $g=0$.
Next, setting $D=Z+2qg$ gives
\begin{align*}
 \dot D+[\mu q+\kappa(1-q)]D
 &=\kappa q^2[1-2q(1-q)]+2g[1-\eta g-\kappa q^2]\\
 &\geq\kappa q^2\left[
 \frac{16}{9}\left(q-\frac9{16}\right)^2+\frac5{48}\right]>0.
\end{align*}
Here we used $-g<\kappa q^2/6$ and $\eta,\kappa\leq2$.
Since $D$ starts at zero, an integrating factor gives $Z>-2qg$.

\medskip
\noindent\emph{Step 3: The highest-type loss increases.}
Let $z=W(c,A)$, $u_T=w_O(\overline\theta)$ and
$h=u_T-(Ac-c^2/2)>0$. The pool equation has a positive derivative in
its length: its starting profit is at most $c(1-c)\leq1/4$, while
$\eta\leq2$. It therefore defines a differentiable endpoint.
Differentiating \eqref{eq:ri-top-loss} gives
\begin{equation}\label{eq:ri-loss-sensitivity}
 h_A=
 \frac{m(z)[Z(c)+c\eta(u_T)g(c)]
 +c\int_z^{u_T}m(u)\kappa(u)
       [1-\eta(u_T)(Ac-c^2/2-u)]\,du}
 {m(u_T)[1+\eta(u_T)h]}>0.
\end{equation}
The first term is positive by Step 2 and $\eta\leq2$.
In the integral, $Ac-c^2/2-u\leq c(1-c)\leq1/4$ at $A=1$.

\medskip
\noindent\emph{Step 4: Translate these signs into prices and coverage.}
Write $P(q)=-\partial_A t_O(q)/q$ in the fixed units of Step~1.
Equation~\eqref{eq:ri-pass-through} now reads
$P(q)=1+h_A/c+\int_q^c v(u)/u^2\,du$. Step~3 gives $h_A>0$.
The integral is positive for $q<c$ because competitive separation
extends up to the cap and $v>0$ there. It is zero at $q=c$.
On a Hotelling local-monopoly interval $v=0$ at fixed coverage.
Thus $P(q)>1$ for every $0<q\leq c$, including the cap.
At a fixed separating type, the envelope condition and the inverse
allocation give $w_A=qP$ and $q_A=b(P-v/q)>0$.
Coverage remains fixed within the top pool, whereas utility rises.
The units chosen in Step 1 preserve pass-through and all signs when
restored. One-sided derivatives apply at $r=0$ and region boundaries.
\end{proof}

\subsubsection{Hotelling demand}

\begin{proof}[Proof of Proposition~\ref{prop:ri-hotelling}]
\noindent\emph{Step 1: Construct the separating path and its top pool.}
Use fixed coverage units $\sqrt{2\tau/\gamma}$, type units
$\sqrt{2\tau\gamma}$ and utility units $2\tau$.
Dropping hats gives $\gamma=1$, $\tau=1/2$ and
$1<L\leq A\leq2/\sqrt3<7/6$. Phase I has $w=q^2/2$ and ends at $q=1$.
The inverse-profit equation \eqref{eq:hotelling-public-inverse-profit}
from the Hotelling public-coverage proof in
Appendix~\ref{app:hotelling-public-coverage} now reads
\begin{equation}\label{eq:ri-hotelling-inverse}
 \partial_q\Pi_O(q,A)=A-q-\frac{q}{1-\Pi_O(q,A)},\qquad
 \Pi_O(1,A)=A-1.
\end{equation}
Its solution decreases in $q$: at a first zero of $\partial_q\Pi_O$,
its derivative is $-1-1/(1-\Pi_O)<0$.
Thus $\dot q=1-\Pi_O\geq2-A>5/6$.
The pool equation has the unique nonnegative root
\begin{equation}\label{eq:ri-hotelling-pool}
 r=\Delta_O[1-\Pi_O(L,A)]+\frac L2\Delta_O^2.
\end{equation}
Place the endpoint at $\overline\theta$ and integrate the inverse
assignment backwards; below $q=1$ continue with slope one.

\medskip
\noindent\emph{Step 2: Verify all tariff deviations.}
For this step use the normalization of the proof of
Proposition~\ref{prop:hotelling-competitive-existence}, with effective
$\gamma=A=1$, cap $c=L/A$ and transport parameter
$T=\tau/(\gamma A^2)\geq3/8$. Here $\sqrt{2T}<c\leq1$.

In the units of Step~1, $1-\Pi_O(L,A)>5/6$, so
\eqref{eq:ri-hotelling-pool} gives $\Delta_O\leq6r/5$, with strict
inequality for $r>0$. The change of type units rescales the pool length
and the subsidy by the same factor. In the present units the subsidy is
$1-c$, since $r/(\gamma A)=1-L/A$ in the original units. Thus the pool
has length at most $6(1-c)/5$. Local-monopoly separation has length
$\sqrt{2T}$, and the slope bound $\dot q>5/6$ gives a competitive
separating interval of length at most $6(c-\sqrt{2T})/5$. Adding the
three intervals gives a participation length at most
$(6-\sqrt{2T})/5<6/5$. The same bounds on the separating slope and
the pool length give
\begin{equation}\label{eq:ri-hotelling-verify-bounds}
 w(\overline\theta)\leq\frac{3-T}{5},\qquad
 2T-w(\theta)\geq\frac{11T-3}{5}\geq\frac9{40}.
\end{equation}
Indeed $w(c)\leq(3c^2-T)/5$ and the pool adds at most $6c(1-c)/5$.
The support-width hypothesis therefore ensures bottom exclusion.

Recompute $B_I$, with $B_I(0)=0$, over $q\leq c$. It coincides with
the baseline function for $w\leq c^2/2$, while
\[
 B_I'(w)=\frac{w}{2T}\left(1-\frac c2-\frac wc\right)
 \quad(c^2/2\leq w\leq c-c^2/2),\qquad
 B_I'(w)=0\quad(w\geq c-c^2/2).
\]
The same maximization gives $D_\theta(w)\pi(q,w)\leq qB_I'(w)$ for
$0\leq q\leq c$. Since $\sqrt{2T}<c$, phase I, $B_I(T)$ and $B_I'(T)$
are unchanged. Since $T\geq3/8>2/9$ and $c>2/3$, $B_I'$ is
nonincreasing on $[T,\infty)$, reaching zero at $c-c^2/2$.
Its tangent at $T$ therefore bounds $B_I(w)$ for $w\geq T$,
as in the immediate-switch case of Online Appendix~\ref{app:hotelling-existence}.

Use the same accumulated-profit function $C(\theta)$ and write
$B_{II}=C-\lambda_w(w-w^\star)$ as in \eqref{eq:verification-affine}.
On competitive separation set $\lambda_w=-(1-q^\star)/2$. On the pool set
\[
 \dot\lambda_w=\frac12-\frac{\pi^\star}{4T},\qquad
 \lambda_w(\overline\theta)=0 .
\]
Equation \eqref{eq:ri-pool} gives $\lambda_w(s)=-(1-c)/2$.
Retained profit decreases on the pool from a value below $2T$, so
$\dot\lambda_w>0$ and $0\leq-\lambda_w\leq(1-c)/2$ there.
The square bound \eqref{eq:hotelling-BII-square} gains only
\[
 \left[\frac{1-q^\star}{2}+\lambda_w\right](q-q^\star)\leq0:
\]
it vanishes on separation and is nonpositive on the pool, where every
feasible deviation has $q\leq q^\star=c$.
Above complete market capture the residual derivative is
$-1+\dot\lambda_w=-1/2-\pi^\star/(4T)<0$; the candidate bounds imply
$\pi^\star\geq-1/2$.

Along the moving boundary $w_{\mathrm c}=2T-w^\star$, the inequality
$B_I'(w_{\mathrm c})\geq(1-q^\star)/2\geq-\lambda_w$ gives the same slope ordering as in
\eqref{eq:hotelling-interface-slope-order}. The test coverage $\sqrt{2w_{\mathrm c}}$
is at most $\sqrt{2T}<c$, so the proof of
\eqref{eq:hotelling-boundary-comparison} gives $B_{II}(\theta,w_{\mathrm c})\geq
B_I(w_{\mathrm c})$ on separation and on the pool. The candidate's utility continues
to increase on the pool, so a deviation can cross $w_{\mathrm c}$ at most once.
At an immediate switch the tangent at $T$ bounds $B_I$ as shown above.
At a later switch the boundary comparison applies. Since
$\lambda_w(\overline\theta)=0$, the endpoint argument in
Online Appendix~\ref{app:hotelling-existence} verifies every deviation
and gives equality along the candidate. The candidate premium starts
at zero and satisfies $\dot p=[\theta+\gamma(L-q)]\dot q\geq0$.

\medskip
\noindent\emph{Step 3: Verify the comparative-static conditions.}
After the initial local-monopoly interval, $\mu=0$ and
$\eta=\kappa=1/(2\tau)$. Condition \eqref{eq:ri-hotelling-bounds}
gives $\gamma A^2/(2\tau)\leq4/3<2$. The derivatives of $\eta$ and
$\kappa$ vanish, so \eqref{eq:ri-policy-conditions} holds. The local
switch at coverage $\sqrt{2\tau/\gamma}$ is independent of $r$.
Lemma~\ref{lem:ri-policy} gives the oligopoly coverage and pass-through
comparisons. Under monopoly they follow directly from \eqref{eq:ri-monopoly}.

\medskip
\noindent\emph{Step 4: Coverage ranking and attainment.}
Return to the original units and suppose $r>0$. Let
$s=\overline\theta-\Delta_O$ be the first type to receive full coverage
under duopoly, and let $\Pi_L=\pi_O(s)$ be its retained profit.
On the pool, $\pi_O(s+t)=\Pi_L-Lt$. The pool equation
\eqref{eq:ri-hotelling-pool} in these units is
\[
 r=\Delta_O\left(1-\frac{\Pi_L}{2\tau}\right)
       +\frac{L\Delta_O^2}{4\tau}.
\]
The right-hand side is strictly increasing in $\Delta_O\geq0$, since
the separating slope at $L$ is positive. Evaluating it at $r$ yields
$\Delta_O\geq r$ if and only if $\Pi_L\geq Lr/2$. Moreover,
\[
 \Delta_O-r=\frac{1}{2\tau}\int_s^{\overline\theta}
                 \pi_O(\theta)\,d\theta.
\]
The pool has positive length, constant risk density, and constant
market share. Thus $\Delta_O\geq r$ is also equivalent to nonnegative
average retained profit on the full-coverage contract.

Suppose $\Delta_O\geq r$. By Step~1 retained profit decreases with
coverage on the competitive separating segment. Its value there is
therefore at least $\Pi_L\geq Lr/2>0$. Write $\Theta_k(q)$ for the
separating type receiving $q$ in regime $k$. Under monopoly
$\Theta_M'(q)=\gamma$. Under duopoly $\Theta_O'(q)=\gamma$ in local
monopoly, whereas on the competitive segment
\[
 \Theta_O'(q)=\frac{\gamma}{1-\pi_O(\Theta_O(q))/(2\tau)}>\gamma .
\]
This segment has positive length and ends at $L$. Consequently, for
every $0<q<L$,
\[
 \Theta_O(q)-\Theta_M(q)
 =r-\Delta_O-\int_q^L[\Theta_O'(u)-\gamma]\,du<0 .
\]
The same strict ordering holds at the inclusion cutoffs by taking
$q\downarrow0$, since the integral includes the entire competitive
segment for all sufficiently small $q$. Inverting the allocations gives
$q_O\geq q_M$ everywhere, strictly on
$(\theta_O^\star,\overline\theta-r)$, including when $\Delta_O=r$.
Conversely, if $\Delta_O<r$, monopoly provides full coverage on
$(\overline\theta-r,\overline\theta-\Delta_O)$ while duopoly provides
less. This proves the equivalence.

To show that the reversal is attained, return to Step 1's units and take
$L=1+\varepsilon$, $r=2\varepsilon^2$. Taylor expansion of
\eqref{eq:ri-hotelling-inverse} gives
$\Pi_O(L,A)=r-\varepsilon^2/2+O(\varepsilon^3)$.
Evaluating the increasing pool residual in \eqref{eq:ri-hotelling-pool}
at $\Delta=r$ gives
$r[-\Pi_O(L,A)+Lr/2]=-r\varepsilon^2/2+O(r\varepsilon^3)<0$.
Hence $\Delta_O>r$ for small positive $\varepsilon$.
All parameter bounds hold for such economies with a sufficiently wide
support, and the strict reversal persists under small perturbations.
No claim of universal threshold attainment is needed.
\end{proof}

\subsubsection{MNL demand}

\begin{proof}[Proof of Proposition~\ref{prop:ri-mnl}]
\noindent\emph{Step 1: Construct and bound the capped candidate.}
Integrate \eqref{eq:ri-ode} from $q=w=0$ to $q=L$.
The invariant-strip argument in Step~2 of the proof of Theorem~\ref{thm:random-utility-unified}, with $A$ replacing its
surplus coefficient, gives
\begin{equation}\label{eq:ri-mnl-strip}
 \gamma q^2/2\leq w\leq\gamma A q,\qquad
 \dot q\geq1/\gamma-\kappa q(A-q)\geq1/(2\gamma).
\end{equation}
The separating interval therefore has length at most $2\gamma L$.
Write $z=w(s)$ and $\pi_s=\gamma(AL-L^2/2)-z\leq rL\leq\delta/2$.
Its pool length solves
\begin{equation}\label{eq:ri-mnl-pool}
 r m(z)=\int_0^{\Delta_O}m(z+Lt)
 [1-\eta(z+Lt)(\pi_s-Lt)]\,dt.
\end{equation}
The integrand is at least $m(z)/2$, so there is a unique root
$0\leq\Delta_O\leq2r$. The complete participation interval is at most
$2\gamma A$; shifting its endpoint to $\overline\theta$ leaves an
excluded bottom under \eqref{eq:ri-mnl-bounds}.

Retained profit is at least $-\gamma A^2/2$ on the entire candidate.
On separation this follows from \eqref{eq:ri-mnl-strip}.
On the pool, if $\pi_s\geq0$, its negative-profit portion down to
$-\gamma A^2/2$ alone contributes at least
$m(z)\gamma A^2/(2L)\geq2rm(z)$ to \eqref{eq:ri-mnl-pool}.
If $\pi_s<0$, reaching that loss takes at least
$\gamma(A^2-L^2)/(2L)=r(A+L)/(2L)\geq r$;
the integrand is then at least $m(z)$ throughout.
Thus the root is reached before that profit bound is violated.

\medskip
\noindent\emph{Step 2: Verify global optimality with the smaller cap.}
On separation set $\lambda_w=-\gamma(A-q)m(w)$.
On the pool let $\dot\lambda_w=m(1-\eta\pi)$ with terminal value zero;
\eqref{eq:ri-mnl-pool} matches the separating value.
Below inclusion extend with $\dot\lambda_w=m(0)$.
The candidate maximizes the linearized profit bound over coverage.
Indeed, $R_{\theta,q}^\star+\lambda_w$ equals zero on separation.
Below inclusion it is nonpositive, since it equals zero at entry and
its derivative below entry is $m(0)>0$. On the pool it equals
$rm(w)+\lambda_w$ and increases from zero with derivative
$m[1-\eta\pi+rL\mu]>0$. Consequently
$(R_{\theta,q}^\star+\lambda_w)(q-q^\star)\leq0$ in every region.

By Step~1 and $\gamma A^2/2\leq\delta$, the tangent support
\eqref{eq:mnl-global-plane} applies. Since
$\dot\lambda_w=-R_{\theta,w}^\star$, \eqref{eq:verification-affine}
bounds every deviation's profit. The coefficient is continuous, with
$\lambda_w(\underline\theta)<0$ and $\lambda_w(\overline\theta)=0$,
so the endpoint conditions of Appendix~\ref{app:existence-verification}
hold. The candidate premium is feasible by \eqref{eq:oa-premium},
which uses the buyer's surplus coefficient $L$. The comparison
\eqref{eq:MNL-strict-marginal-comparison}, already proved for $A\geq L$,
gives uniqueness of the symmetric equilibrium as in the baseline MNL proof.

\medskip
\noindent\emph{Step 3: Verify the comparative-static conditions.}
For MNL,
\[
 m=\frac1{N+e^{-w/\delta}},\qquad
 \mu=\frac{1-Nm}{\delta},\qquad
 \eta=\frac{1-m}{\delta},\qquad
 \kappa=\frac{(N-1)m}{\delta}.
\]
Thus $\eta'=-m\mu/\delta\leq0$, $\kappa'=(N-1)m\mu/\delta\geq0$,
and $\gamma A^2\eta\leq2(1-m)<2$. Using $m<1/N$ gives
\[
 \gamma A^2(-\eta'/2+\kappa'/4)
 \leq\frac{N+1}{2N}\mu<\mu .
\]
The separating slope stays bounded away from zero, so the inverse
solution is differentiable in $r$. At fixed $r$, separation determines
$z$ and $\pi_s$. The derivative of the right-hand side of
\eqref{eq:ri-mnl-pool} with respect to $\Delta_O$ is the integrand at
its upper limit, which is at least $m(z)/2>0$. The implicit-function
theorem therefore gives a pool length differentiable in $r$.
Lemma~\ref{lem:ri-policy} now gives the coverage and pass-through
conclusions under oligopoly. Under monopoly they follow from
\eqref{eq:ri-monopoly}.
\end{proof}

\paragraph{One-sided derivatives.}
At the boundary of a separating or pooling interval, take the
corresponding one-sided derivative. At $r=0$ the top pool has length
zero. In each model its defining equation has positive derivative in
pool length and gives a positive root for small $r>0$. We verify this
continuation even when the parameter bound holds with equality at zero.

For MNL, at $r=0$ the separating slope is bounded away from zero,
the top is reached transversely, and the inclusion cutoff is interior.
The inverse coverage equation and the pool equation thus give a
continuously varying candidate for small positive $r$. It remains
feasible. To check optimality it suffices to consider
$0\leq q\leq L$ and $0\leq w\leq w_{\max}=\overline\theta L+\gamma L^2/2$,
since buyers pay nonnegative premia. At $r=0$, the Hessian of
$R_\theta$ is negative definite at every candidate point by the strip
calculation in Online Appendix~\ref{app:mnl-existence}. By continuity
and compactness, its largest eigenvalue stays bounded above by a
strictly negative constant within a fixed distance of the candidate
at each type, uniformly for small $r\geq0$. There Taylor's formula
bounds the gap between the tangent plane and profit below by a positive
constant times $(q-q^\star)^2+(w-w^\star)^2$. At $r=0$, the gap has
a positive minimum on the compact set of feasible type--state pairs
outside that neighborhood, by \eqref{eq:mnl-global-plane}. By continuity
it remains positive there for small $r>0$. On the new top pool,
$rm+\lambda_w$ starts at zero and has strictly positive derivative,
as shown in Step~2 of the MNL subsidy proof. The affine bound therefore
verifies the continued candidate. 
The negative-definiteness comparison for symmetric
uniqueness also persists on the compact rectangle.

For Hotelling the separating and pool equations also give a continuous
candidate. At $r=0$ participation length is strictly below support width 
and $w_{\mathrm c}\geq9/40>2/9$. The coefficient of $(\Delta q)^2$
in \eqref{eq:hotelling-BII-square} is at least $9/40-1/16>0$.
Above full market capture the derivative of the residual with respect
to $w$ is at most $-1/6$. These strict bounds persist for small $r>0$.
The local-monopoly bound still holds. At the switch,
$2/9<w_{\mathrm c}\leq T$ and $-\lambda_w\leq(1-q^\star)/2$ still order
the two slopes. The two bounds therefore verify the continued candidate.

\end{document}